\documentclass{aa}  

\usepackage{graphicx}
\usepackage{txfonts}
\usepackage{lipsum}
\usepackage{subcaption}        
\usepackage{lscape}            
\usepackage{placeins}                       
\usepackage{booktabs}
\usepackage{graphicx}  
\usepackage{makecell}
\usepackage{natbib}
\usepackage[colorlinks=true, urlcolor=green, citecolor=blue, linkcolor=blue, filecolor=red]{hyperref}

\begin{document}

   \title{Barred galaxies in cluster environments:}

   \subtitle{Cluster-centric trends in TNG50 and nearby galaxy clusters}

 \author{Chandan Watts
          \inst{1,2}
           \and
          Ewa L. Łokas\inst{3}
          \and
          Sudhanshu Barway\inst{1,2}
          \and
          Mousumi Das\inst{1}
          }

   \institute{Indian Institute of Astrophysics,
              II Block, Koramangala, Bengaluru 560034, India.\\
              \email{chandan@iiap.res.in} \and Pondicherry University, R.V. Nagar, Kalapet, 605014, Puducherry, India \and Nicolaus Copernicus Astronomical Center, Polish Academy of Sciences, Bartycka 18, 00-716 Warsaw, Poland }

   \date{}

% \abstract{}{}{}{}{}
% 5 {} token are mandatory
 
  \abstract
   {}
   {This study investigates the influence of cluster environments on bar evolution using the most massive cluster from the IllustrisTNG TNG50 simulation, together with observations of the nearby galaxy clusters: Coma, Virgo, and Abell 2199.} 
   {We measure bar lengths using Fourier decomposition of the stellar mass and light distributions in the simulated and observed galaxies, respectively. The bar length is determined at the radius where the amplitude of the $A_2/A_0$ reaches 50\% of its maximum value. Our barred galaxy sample consists of 53 galaxies from TNG50 and 92, 55, and 39 galaxies from Coma, Virgo, and Abell 2199, respectively. We determine bar pattern speeds in TNG50 from the time derivative of the phase angle of the $m=2$ Fourier mode, while for Coma, we use the Tremaine–Weinberg method with SDSS-MaNGA IFU data. We obtain reliable pattern-speed measurements for 53 TNG50 galaxies and 27 Coma galaxies.}
   {We find that barred galaxies generally exhibit larger normalised bar lengths in the inner cluster regions, although the radial trends vary across the simulated and observed clusters. These trends are also evident when considering the bar length alone. The observed clusters further show that early-type spiral (ETS) barred galaxies are more sensitive to this trend than lenticular (S0) barred galaxies in Coma and Abell 2199. Considering the full cluster galaxy population, a transition in the relative fractions of star-forming and quenched galaxies is observed around half the virial radius in both Coma and Abell 2199, suggesting a characteristic environmental scale in dynamically evolving clusters. Within the barred galaxy sample, star-forming galaxies generally host shorter bars than green valley and quenched galaxies. This comparative study of four clusters suggests that the dynamical state of a galaxy cluster plays a role in shaping the evolution of barred galaxies and the radial trends of their bar properties.}
   {}


   \maketitle

\nolinenumbers

\section{Introduction}

Bars play an important role in the evolution of galaxies. They can drive gas inflows toward the central regions, influencing star formation activity and secular evolution \citep{1999ApJ...525..691S, das.etal.2003, 2005ApJ...632..217S, 2022A&A...666A.175Y, 2024ApJ...968...87K, 2025Natur.641..861H}. Several scenarios have been proposed for bar formation. Internal processes, such as disc instabilities and interactions with dark matter haloes, can lead to bar formation in dynamically cold discs \citep{2002ApJ...569L..83A, 2013seg..book..305A, 2008ApJ...687L..13R, 2023MNRAS.518.1002R,2026ApJ...999..173W, 2024ApJ...971...67J, 2024MNRAS.534..313F, 2026MNRAS.547ag363F}. External environmental effects, including tidal interactions and galaxy encounters, can also induce non-axisymmetric distortions in stellar discs, leading to the formation and evolution of bars \citep{2014MNRAS.445.1339L, 2016ApJ...826..227L, 2019MNRAS.483.2721P, 2024A&A...684A.179R, 2025ApJ...979...60Z, 2026MNRAS.546ag015A, 2026MNRAS.547ag428F}.

Galaxy clusters provide an ideal environment to study these processes because environmental interactions are more frequent and stronger than in the field. Cluster galaxies experience tidal interactions, galaxy harassment, ram-pressure stripping, and repeated gravitational encounters, all of which can influence the formation and evolution of bars \citep{  2020A&A...638A.133L, 2020A&A...642L..12L, 2023A&A...678A.147L, 2025A&A...702A...7L, 2026A&A...705A.115C}. These environmental effects may promote bar formation and growth in some cases, while strong interactions can also disturb the disc structure and suppress bar evolution \citep{valluri.1993,2018MNRAS.473.2608Z, 2022ApJ...940....1T}. As galaxies move from the outskirts toward the inner regions of clusters, they undergo significant morphological and physical transformations. Therefore, studying barred galaxies as a function of cluster-centric distance provides important insights into the environmental evolution of galaxies.

\begin{table*}[htb!]
\centering
\caption{Properties of the galaxy clusters used in this work.}
\label{tab:cluster_sample}
\begin{tabular}{lcccccccccc}
\toprule \toprule
Cluster & Cluster centre & Redshift  & kpc/$''$ & $R_{\rm vir}$ (Mpc) &Total sample & Barred sample & S0 & ETS & LTS \\
\midrule
TNG50 &  ID0   & 0     & -- & 1.60 & 133 & 53 & -- & -- & -- \\
Coma &   NGC 4874  &  0.023907 & 0.482  & 2.81 & 1972 & 92 & 65 & 19 & 08 \\

Virgo &  M87  & 0.004283  & 0.088 &1.90 & 1589 & 55 & 10 & 21 & 24 \\

Abell 2199 & NGC 6166 & 0.030354  & 0.608 & 2.28 & 578 & 39 & 21 & 16 & 02 \\

\bottomrule \bottomrule
\end{tabular}
\tablefoot{The table lists the cluster name, centre, redshift, physical scale corresponding to $1''$, virial radius, total number of galaxies, barred galaxy sample, and morphological classifications. Morphological information is not available for the TNG50 cluster sample; therefore, those entries are marked with a dash.}
\end{table*}

Several observational and simulation-based studies have explored barred galaxies in cluster environments. Simulation studies by \citet{2016ApJ...826..227L} and \citet{2020A&A...638A.133L, 2023A&A...678A.147L} demonstrate that tidal interactions in clusters can induce bar formation and also highlight the role of pre-processing in galaxy groups prior to cluster infall. Observational studies have further investigated the barred galaxy fraction and bar properties in both nearby and distant clusters \citep{2009A&A...497..713B, 2014MNRAS.439.1749L, 2017ApJ...839...24K, 2019ApJ...887..139K, 2023A&A...678A..54M, 2023A&A...679A...5A, 2024MNRAS.52711218C, 2026A&A...705A.115C, 2026A&A...711A.273W}.

Cluster–cluster interactions can also trigger bar formation in disk galaxies. Using an SDSS sample of clusters at 0.015 < z < 0.060, \citet{2019NatAs...3..844Y} and \citet{ 2020ApJ...893..117Y} found a higher fraction of barred galaxies in interacting clusters and reported enhanced star formation, partly associated with the increased fraction of barred galaxies. However, \citet{2023MNRAS.525.1520D} found that the enhancement of bar strength associated with interacting clusters was not evident when the sample was extended to higher redshifts (z $\sim$ 0.11). This suggests that the role of tidal interactions in bar formation and evolution may depend on redshift and sample selection. 

The dynamical state of galaxy clusters may also influence the evolution of barred galaxies. Relaxed clusters generally contain virialised galaxy populations and smoother mass distributions, whereas non-relaxed clusters often host substructures, infalling groups, and ongoing interactions \citep{2019MNRAS.483.4354S, 2025A&A...699A.313A, 2025A&A...693A.106V, 2025A&A...702A.251V}. These differences can affect the efficiency of tidal interactions and the overall environmental processing experienced by cluster galaxies. Therefore, comparing barred galaxies in clusters with different dynamical states can provide important constraints on the role of environment in bar evolution. If environmental processes play a significant role in bar growth, we may expect dynamically active clusters to exhibit different cluster-centric trends in bar properties and star-formation activity than comparatively relaxed clusters.

Comparing simulated barred galaxies with observational samples further allows direct tests of whether cosmological simulations can reproduce the observed environmental trends in bar properties. Despite recent progress, detailed comparisons between simulations and observed clusters remain limited, especially for quantities such as the normalised bar length relative to galaxy size, pattern speed, and the star-formation dependence as functions of cluster-centric distance. Recently, \citet{2026A&A...711A.273W} studied barred galaxies in the non-relaxed Abell 2199 cluster and reported a decrease in normalised bar lengths with increasing cluster-centric distance, particularly for early-type spiral (ETS) galaxies. They also identified a transition radius in the star-formation--density relation near half the virial radius. However, it remains unclear whether these trends are common among clusters with different dynamical states and whether similar behaviour is reproduced in cosmological simulations.

In this work, we perform a comparative analysis of barred galaxies in the most massive cluster of the TNG50 simulation and three nearby galaxy clusters: Coma (z$\sim$0.023), Virgo (z$\sim$0.004), and Abell 2199 (z$\sim$0.030). The Coma cluster is dynamically more active than the Virgo cluster \citep{2026ApJ..1000...75G} and the TNG50 simulated cluster. We investigate the variation of normalised bar length, bar strength, pattern speed, barred galaxy fraction, and star-formation properties with cluster-centric distance. By comparing simulated and observational samples, we aim to understand how cluster environment and dynamical state influence the evolution of barred galaxies.

The structure of this paper is as follows. In Section~2, we describe the observational and simulation data along with their sample selection. Section~3 presents the analysis and the methods used to derive galaxies structural and bar properties. Section~4 presents the results and their discussion. Section~5 summarises the main conclusions of this work. For the observational part of this work, we adopt a flat $\Lambda$CDM cosmology with $H_{0} = 70\,\mathrm{km\,s^{-1}\,Mpc^{-1}}$, $\Omega_{\mathrm{m}} = 0.286$, and $\Omega_{\Lambda} = 0.714$.

\section{Data and Sample Description}
In this section, we describe the simulation and observational data used in this work, along with the sample selection for the cluster galaxies.

\subsection{TNG50 simulations}
For this study, we use a subset of the 
IllustrisTNG cosmological simulations of galaxy 
formation \citep{2018MNRAS.475..676S, 2018MNRAS.480.5113M, 
2018MNRAS.477.1206N, 2018MNRAS.475..624N, 2018MNRAS.475..648P}, which 
follow the evolution of dark matter and baryons 
by solving for gravity and magnetohydrodynamics, 
and applying additional subgrid models for star 
formation, stellar feedback, and black hole 
feedback. We select the highest-resolution 
simulation of the IllustrisTNG project, namely 
TNG50 \citep{2019MNRAS.490.3234N, 2019MNRAS.490.3196P}, 
performed in a box of size about 50 Mpc, in which 
the morphological features of galaxies are 
sufficiently resolved to enable reliable 
measurements of bar properties. The data are 
publicly available, very well documented, and 
easily retrievable, as described in 
\citet{2019ComAC...6....2N}. The subhalos corresponding 
to galaxies are found using the Subfind algorithm 
\citep{2001MNRAS.328..726S} and identified by unique ID 
numbers.

The most massive cluster of galaxies formed in 
this simulation has a brightest cluster galaxy 
(BCG) corresponding to the subhalo ID0 at $z=0$. 
The total mass of this object reached at the end 
of the simulation is $2 \times 10^{14}$ 
M$_\odot$. The galaxies used in this study were 
selected among cluster members with a total 
stellar mass above $10^{9}$ M$_\odot$ at the 
final simulation output. The value corresponds to 
about $10^4$ stellar particles per galaxy at 
TNG50 resolution, which makes the morphological 
analysis possible. With the gravitational softening scale of 0.3 kpc, we can resolve bar lengths above 1 kpc. The selected mass threshold yields a
sample of 133 galaxies after removing 
dark-matter-free artefacts. \citet{2026A&A...708A.341L} 
described the 15 strongest bars (or bar-like 
galaxies) in this sample; here we extend the 
analysis to the whole population of barred 
galaxies in the cluster.

\subsection{Observational data}
The imaging data are from the Dark Energy Camera Legacy Survey (DECaLS) data release 10 (DR10) \citep{2019AJ....157..168D}, obtained with the DECam instrument on the Blanco 4\,m telescope. This survey covers $\sim$19\,000\,deg$^{2}$ in the northern and southern Galactic caps using the $g-$, $r-$, and $z-$ bands over the wavelength range 400--1000\,nm. The 5$\sigma$ depths reach 23.72, 23.27, and 22.22\,mag (AB) in the $g-$, $r-$, and $z-$ bands, respectively, for an exponential galaxy profile with a half-light radius of 0.45\arcsec. The co-added DECALS DR10 images have a pixel scale of 0.262\arcsec\,pixel$^{-1}$. 

We have also used the spatially resolved spectroscopy data from the Mapping Nearby Galaxies at Apache Point Observatory (MaNGA) survey \citep{2015ApJ...798....7B}. This is a part of the fourth-generation Sloan Digital Sky Survey (SDSS-IV) and is included in DR17. It covers approximately $10,000$ galaxies over $\sim$2700\,deg$^{2}$, in the wavelength range 360--1000\,nm with a median redshift of $z \sim 0.03$.

\subsection{Sample selection}
Our analysis includes the most massive cluster identified in the TNG50 simulation, along with three observed clusters: Coma, Virgo, and Abell 2199. For a better comparison between the observed clusters, the galaxies are grouped into four broad morphological classes: ellipticals (E), lenticulars (S0: S0 and S0/a), early-type spirals (ETS: Sa, Sab, Sb, and Sbc), and late-type spirals (LTS: Sc, Scd, Sd, Sdm, Sm, Im, and S), following earlier studies \citep{2026ApJ..1004..199W, 2026A&A...711A.273W, 2026ApJ..1011...75W}. We selected barred galaxies from the catalogue (see Sects.~\ref{subsec:tng50}--\ref{subsec:abell2199} for details) and visually classified them using colour composite images of SDSS DR17, DECaLS DR10 and their corresponding residual images, following the same classification scheme. For the TNG50 cluster, morphological classifications comparable to those of the observed galaxies are not available. We therefore examined the stellar orbital circularity parameter ($f$) to characterise the kinematic properties of the barred galaxies in the simulation. Of the 53 barred galaxies, 35 have $f<0.2$, 13 have $0.2\leq f\leq0.4$, and 5 have $f>0.4$, corresponding to weak-, intermediate-, and strong-disk categories, respectively. Although this provides a kinematic characterisation of the simulated sample, it does not constitute a morphological classification and cannot be directly compared with the observed S0, ETS, and LTS categories. Accordingly, the morphology-dependent analysis is restricted to the observed clusters.

\subsubsection{TNG50 cluster} \label{subsec:tng50}
The TNG50 cluster sample comprises 133 galaxies, including 53 barred galaxies. The adopted virial radius of the cluster is $1.6\,\mathrm{Mpc}$ and the corresponding virial mass is $2.2 \times 10^{14}\,M_\odot$. The cluster is relaxed, as evidenced by its smooth gas temperature distribution and the presence of a single BCG, which experienced its last significant merger more than 1 Gyr ago. We identified barred galaxies in the TNG50 cluster using Fourier decomposition, with the bar strength quantified by the ratio $A_{2}/A_{0}$, where $A_2/A_0$ represents the relative amplitude of the $m=2$ Fourier component with respect to the $m=0$ component (see Sect.~\ref{sec:bar_properties_sim} for details). We have included only those galaxies in the barred sample for which the maximum value of $A_{2}/A_{0}$ is greater than 0.2. We also visually inspected the face-on stellar surface density maps to confirm the existence of bars identified through Fourier decomposition. The cluster centre is taken from the BCG corresponding to the subhalo ID0 \citep{2026A&A...708A.341L}. 

\subsubsection{Coma cluster}
The Coma cluster has a redshift of $z = 0.023907$ and is a dynamically active, non-relaxed cluster \citep{2003A&A...400..811N,2007A&A...468..815G}. Coma exhibits substantial substructure, including the NGC 4839 group in its south-west outskirts, whose interaction with the main cluster provides evidence of ongoing or recent merger activity \citep{1996ApJ...458..435C, 2019MNRAS.485.2922L}. The parent sample consists of 2157 spectroscopically confirmed member galaxies identified within a projected radius of $\sim 3.8\,\mathrm{Mpc}$ from the cluster centre \citep{2025A&A...694A.216J}. After removing duplicate entries, the final sample contains 1972 galaxies. Among these, 92 galaxies are identified as barred galaxies through visual inspection, with inclination angles smaller than $60^\circ$ (see Sect.~\ref{sec:bar_properties_obs} for details).

The barred galaxies are further visually classified into three morphological classes: 65 S0, 19 ETS, and 8 LTS. The adopted virial radius is $97'$, corresponding to $2.8\,\mathrm{Mpc}$, and the virial mass is $1.4 \times 10^{15}\,M_\odot$ \citep{2003MNRAS.343..401L}.

\subsubsection{Virgo cluster}
The Virgo cluster has a redshift of $z = 0.004283$ and is dynamically less active than the Coma cluster \citep{2026ApJ..1000...75G}. However, Virgo is not fully dynamically relaxed and is still assembling through the infall of groups \citep{2018ApJ...865...40L}. The parent sample consists of 1589 spectroscopically confirmed member (1028) and possible member (561) galaxies identified within an area of $\sim 725 \,\mathrm{deg^2}$ from the cluster centre \citep{2014ApJS..215...22K}. Among these, 55 galaxies are identified as barred galaxies from the catalogue morphology classification and through visual inspection. This includes 39 confirmed members and 16 possible members. We have included only galaxies with inclination angles smaller than $60^\circ$ (see Sect.~\ref{sec:bar_properties_obs} for details).

The morphology distribution of the barred galaxies is as follows: 10 S0, 21 ETS, and 24 LTS. The adopted virial radius is $6^\circ$, corresponding to $1.9\,\mathrm{Mpc}$, and the virial mass is $6.3 \times 10^{14}\,M_\odot$ \citep{2020A&A...635A.135K}.

\subsubsection{Abell 2199} \label{subsec:abell2199}
The galaxy cluster Abell 2199 is located at a redshift of $ z=0.030354$, and is also a dynamically non-relaxed cluster \citep{2009ChA&A..33....1Y}. It exhibits evidence of substructure and ongoing accretion of galaxies and groups \citep{2015ApJ...807...56B}. Abell 2199 is also part of the larger supercluster complex that includes Abell 2197 \citep{2002AJ....124.1266R}. The parent sample consists of 578 spectroscopically confirmed member galaxies identified within a radius of $\sim 1\,\mathrm{deg}$ from the cluster centre \citep{2017ApJ...842...88S}. The sample includes 39 barred galaxies, with the following morphological distribution: 21 S0, 16 ETS, and 2 LTS galaxies. The barred sample is discussed in detail in \citet{2026A&A...711A.273W}. We adopt a virial radius of $R_{\mathrm{vir}} = 2.3\,\mathrm{Mpc}$, and a virial mass of $7.6 \times 10^{14}\,M_\odot$ \citep{2002AJ....124.1266R, 2006MNRAS.367.1463L}.

\medskip
\noindent
The clusters considered in this work span a range of dynamical states. The TNG50 cluster is relaxed, Virgo is dynamically less active than Coma, whereas Coma and Abell 2199 are dynamically active clusters. This provides additional context for interpreting the observed trends. The radial coverage varies among the clusters depending on the available membership catalogues and survey coverage. Therefore, we have included all available cluster members rather than restricting the analysis to a common maximum cluster-centric distance. The full galaxy samples extend to multiples of $R/R_{\rm vir}$ which correspond to $\sim$ 1.01, 3.33, 2.06, and 1.33 for Abell 2199, Virgo, Coma, and TNG50, respectively.

\section{Analysis}
We obtained master samples of 53, 92, 55, and 39 barred galaxies in TNG50, Coma, Virgo, and Abell 2199, respectively. The details of the samples are listed in Table~\ref{tab:cluster_sample}. We further obtained several physical parameters such as stellar mass, star formation rate (SFR), inclination, galaxy radii ($R_{90}$), position angle, bar length, bar strength, and bar pattern speed. These parameters provide important constraints on the structure, dynamics, and evolution of barred galaxies and are discussed in the following subsections.

\subsection{Simulations}\label{sec:bar_properties_sim}
All galaxies in the simulation were rotated so that the $x$, $y$, and $z$ axes align with the principal axes of the stellar component. The axes are determined from the inertia tensor of the stellar component within a sphere of radius 2 kpc for all galaxies, and the shortest axis is aligned with $z$ and the longest axis (the bar) with $x$. The stellar masses and SFRs of the galaxies are extracted from the merger trees available for each subhalo in the TNG50 data.

For each galaxy, the amplitudes of the azimuthal Fourier modes are calculated in concentric radial bins. The Fourier decomposition of the surface density can be expressed as $A_m(R)=\sum_j m_j e^{im\theta_j}$, where $m_j$ is the stellar particle mass and $\theta_j$ is its azimuthal angle in the disc plane. The relative amplitude $A_{2}/A_{0}$ quantifies the strength of the two-fold structure, with larger values indicating a stronger bar-like feature. Here, $A_{2}$ and $A_{0}$ are the Fourier modes for $m = 2$ and $m = 0$, respectively. We define bar strength as the maximum value of the $A_2/A_0$ ratio. The phase angle of the $m=2$ mode is calculated as $\phi_2(R)=\frac{1}{2}\arg[A_{m=2}(R)]$, where $\arg$ denotes the complex argument.

The bar length ($R_{\rm bar}$) is estimated from the radial profile of the $A_{2}/A_{0}$ amplitude. We adopted the length of the bar at the radius  where the $A_{2}/A_{0}$ value reaches 50\% of its maximum value \citep{2002MNRAS.330...35A}. We also verified that the phase angle  ($\phi_{2}$) remains nearly constant ($\pm$ 10$^{\circ}$) within the bar region. An example of the Fourier decomposition profiles used to measure bar lengths is shown in Fig.~\ref{fig:example}, for a TNG50 galaxy (left) and a Virgo cluster galaxy (right). Galaxies are classified as barred if the maximum value of $A_{2}/A_{0}$ is greater than 0.2 \citep{2020MNRAS.491.2547R, 2022MNRAS.512.5339R}. This approach provides a consistent estimate of the bar length across the simulated galaxy sample.

The structural parameter $R_{90}$ is measured from the cumulative radial profiles of the stellar mass distribution, which correspond to the radii enclosing 90\% of the total stellar mass.

To measure the bar pattern speed, we used the publicly available code developed by \citet{2023MNRAS.518.2712D} for a single simulation snapshot. This method estimates the bar pattern speed from the time derivative of the phase angle of the $m=2$ Fourier mode. Following this procedure, the bar pattern speed and associated uncertainties are measured for all barred galaxies in the TNG50 cluster sample. 

For the cluster-centric analysis of the simulated galaxies, we use the 3D distance from the BCG as the cluster-centric distance. We also examine the cluster-centric distance in different projections ($xy$, $yz$, and $zx$ planes). For a few important parameters, such as normalised bar length and pattern speed, we additionally present the results for different projected distances, which are discussed later in Sect.~\ref{sec:bar_length} and Sect.~\ref{sec:pattern_speed}.

\subsection{Observations} \label{sec:bar_properties_obs}
The stellar mass and SFR  measurements are obtained by cross-matching the sample galaxies with the GALEX--SDSS--WISE Legacy Catalogue (GSWLC-X2; \citealt{2018ApJ...859...11S}). This catalogue provides parameters derived from spectral energy distribution (SED) fitting using ultraviolet, optical, and infrared data from GALEX, SDSS, and WISE. After cross-matching with GSWLC-X2, we obtained SFR and stellar mass information for 881 galaxies in the Coma cluster out of 1972 galaxies, and for 325 galaxies in Abell 2199 \citep{2026A&A...711A.273W}. Within the barred sample, SFR and stellar mass information is available for 81 of the 92 galaxies in Coma and 38 of the 39 galaxies in Abell 2199. 

\begin{figure*}[htb!]
     \centering
     \begin{subfigure}[b]{0.245\textwidth}
         \centering
         \includegraphics[width=\textwidth]{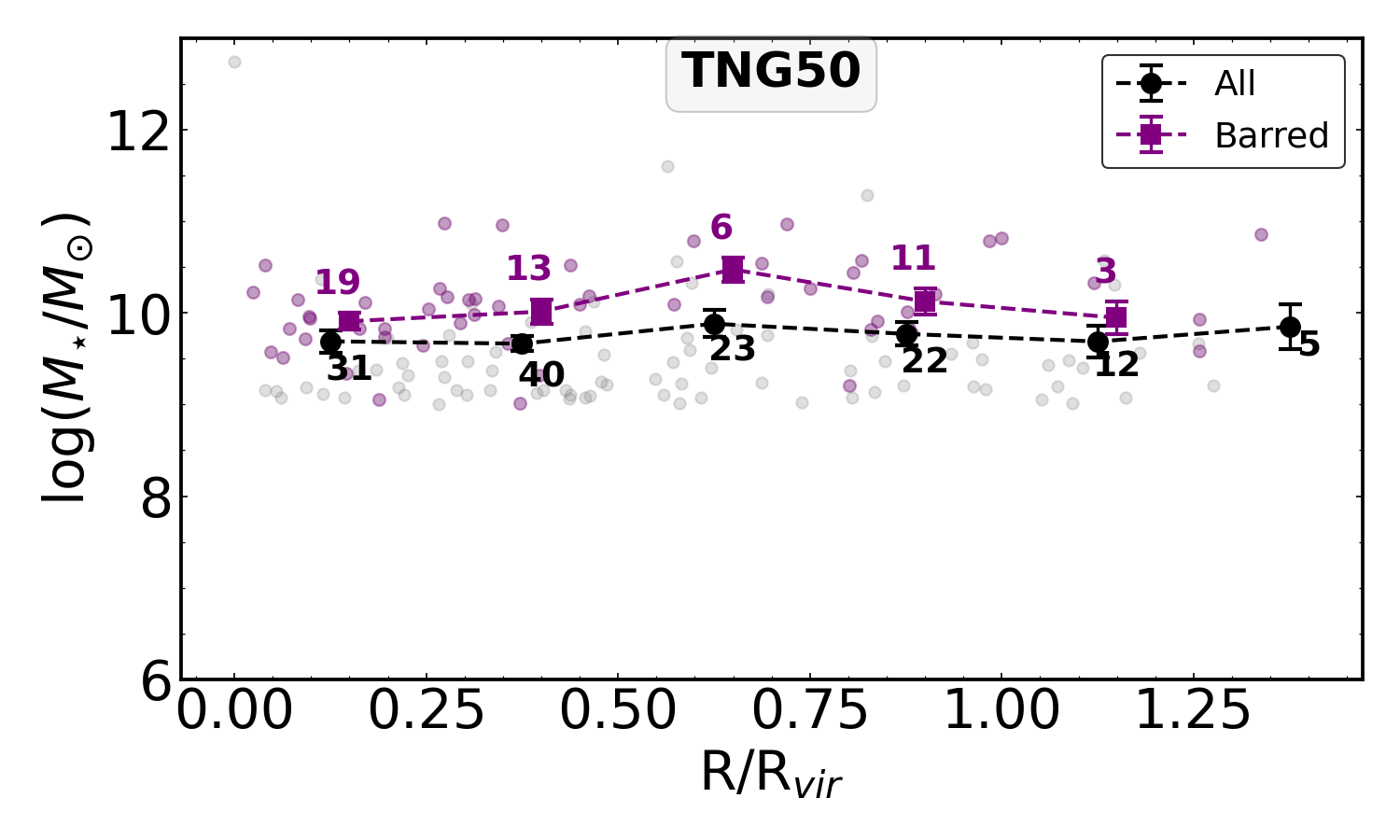}
     \end{subfigure}
     \begin{subfigure}[b]{0.245\textwidth}
         \centering
         \includegraphics[width=\textwidth]{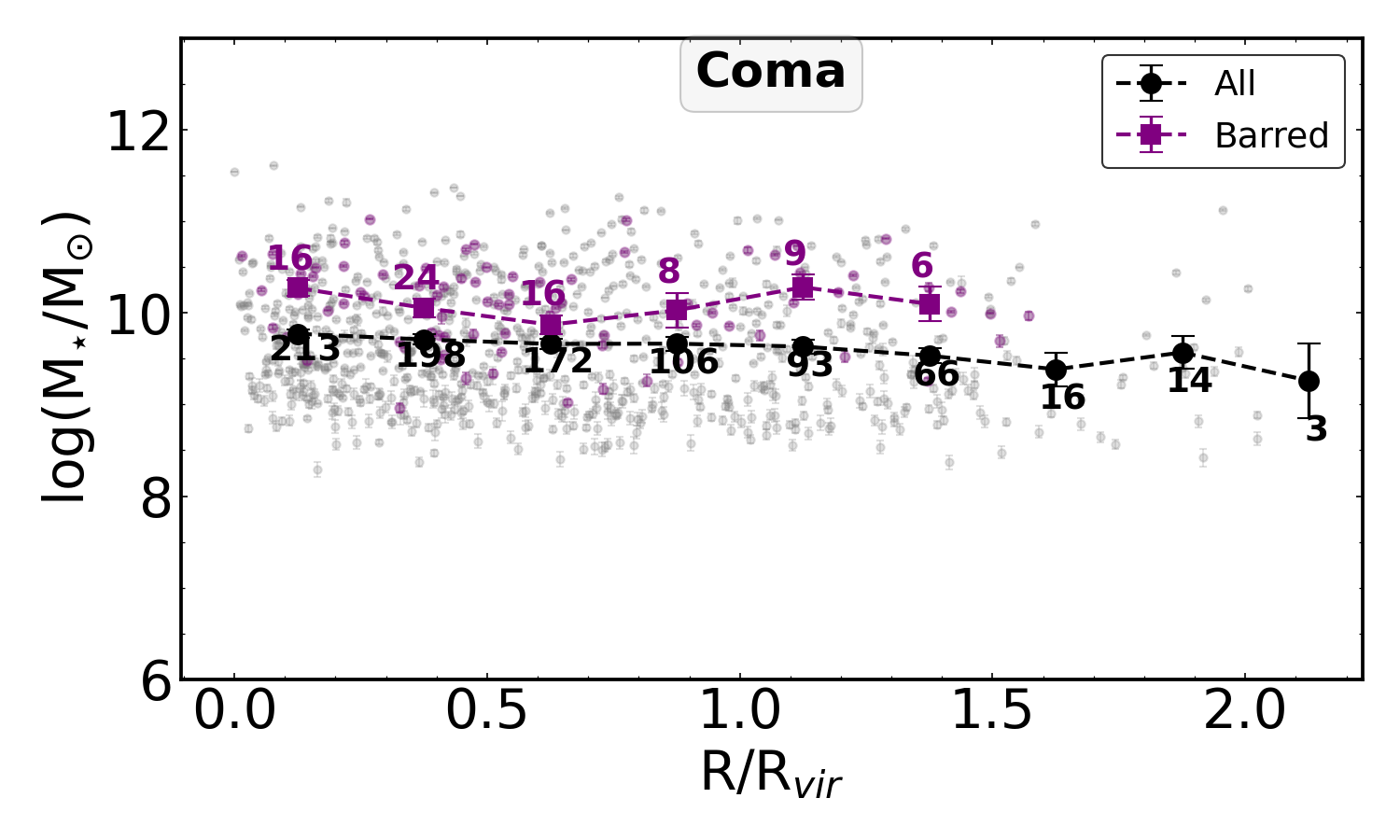}
     \end{subfigure}
      \begin{subfigure}[b]{0.245\textwidth}
         \centering
         \includegraphics[width=\textwidth]{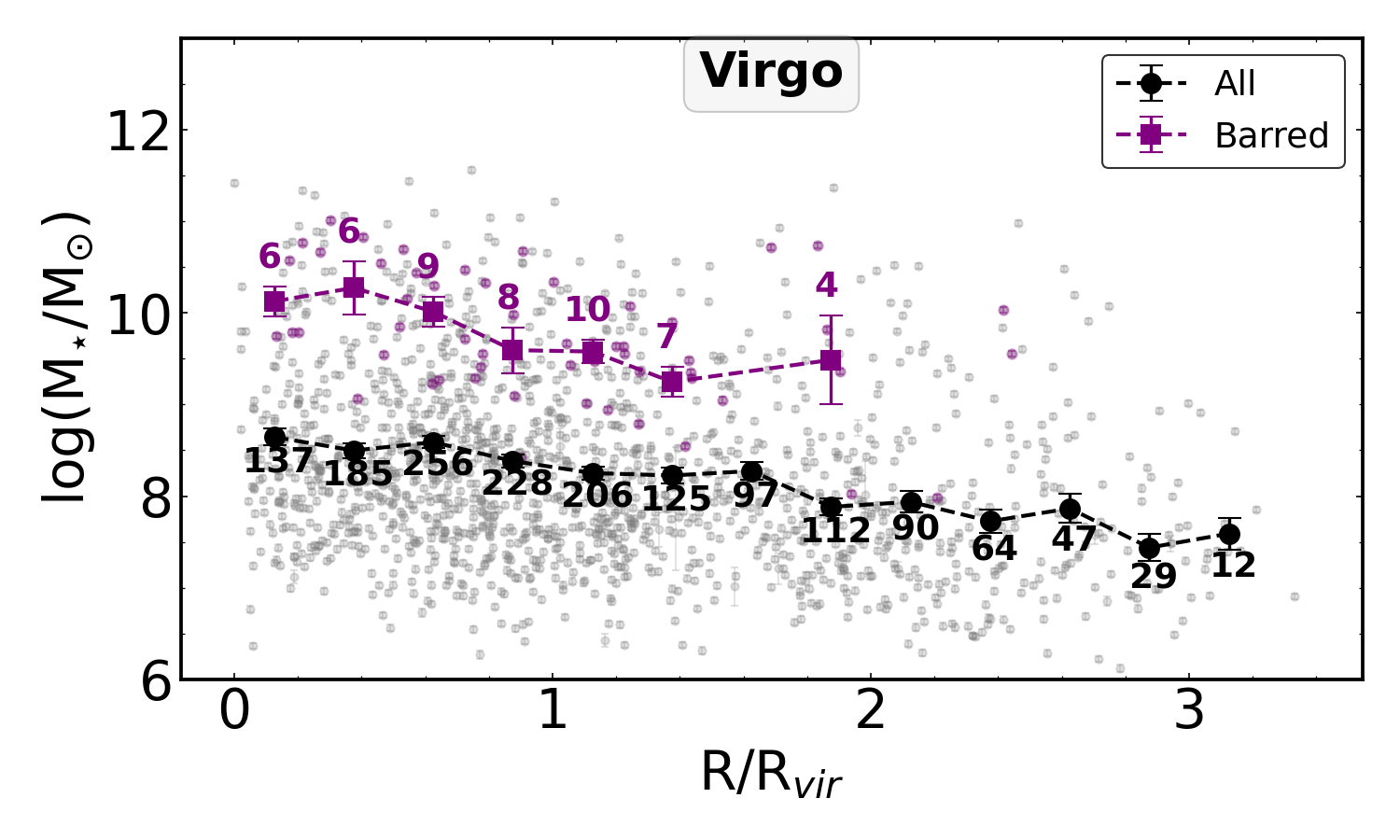}
     \end{subfigure}
     \begin{subfigure}[b]{0.245\textwidth}
         \centering
      \includegraphics[width=\textwidth]{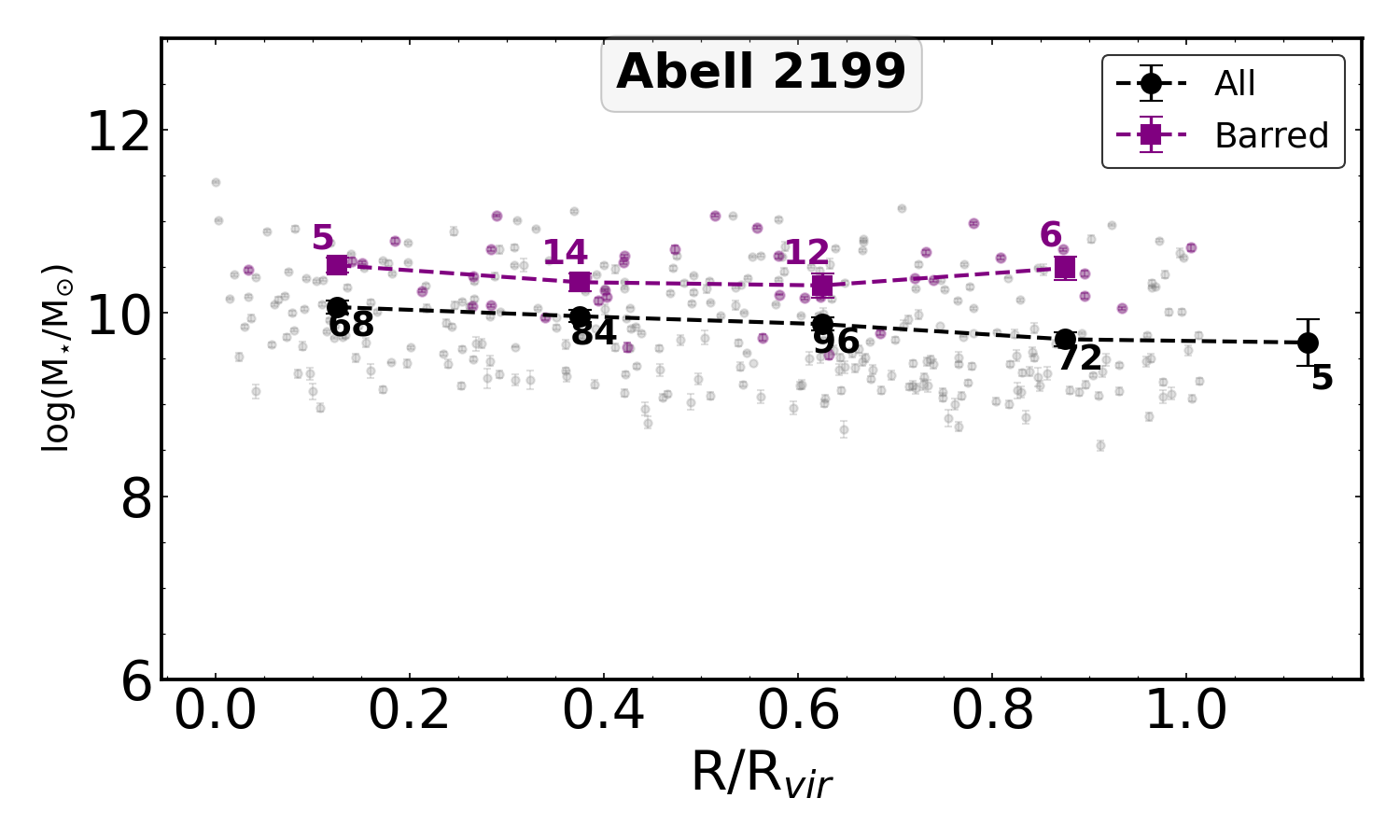}
     \end{subfigure}
     \caption{Distribution of stellar mass for all galaxies (black) and barred galaxies (purple) as a function of cluster-centric distance in TNG50, Coma, Virgo, and Abell 2199, shown from left to right. The number of galaxies in each radial bin is marked near the corresponding data point. The dashed line with data points shows the mean trend in stellar mass across the radial bins. Error bars represent the 1$\sigma$ uncertainties estimated using the bootstrap method. Bins with fewer than 3 galaxies are not included.}
    \label{fig:mass_fraction}
\end{figure*}

For the Virgo cluster, the cross-match resulted in only 14 galaxies. Therefore, we could not perform the SFR analysis or obtain reliable SED-based mass estimates for the Virgo sample. However, \citet{2014ApJS..215...22K} provide SDSS magnitudes for galaxies in the sample. We therefore estimate the stellar masses using the $g-i$ colour and the $i-$band luminosity following the colour--mass-to-light relation given by \citet{2009MNRAS.400.1181Z}. The associated uncertainties are calculated using error propagation. We caution that these colour-based mass estimates may differ from SED-based estimates because of the different methods used, and this should be considered when comparing stellar masses across the clusters. However, we tested the differences between SED-based and colour-based stellar masses using galaxies in Coma and Abell 2199 for which both estimates are available. The mean absolute difference exceeds 0.15 dex mainly below $10^9\,M_\odot$ and is generally smaller at higher masses. All barred galaxies in our Virgo sample mostly have stellar masses above $10^9\,M_\odot$. These colour-based estimates are used only to examine the stellar mass distribution as a function of cluster-centric distance and are not used in any further quantitative analysis.

To measure the other structural parameters, we used the \texttt{isophote} module from the \texttt{photutils} package \texttt{version 1.9.0} to fit the elliptical isophotes to the DECaLS $r$-band images of the galaxies in the observed clusters. Using these isophotes, we measured the $R_{90}$, position angle, and inclination for each galaxy. The $R_{90}$ values correspond to the radii enclosing 90\% of the total flux. To ensure reliable measurements, we masked foreground stars and background sources and visually inspected the isophotal fits and curves of growth. We verified that the cumulative flux in the curve of growth profile reaches a stable plateau as the semi-major axis increases. The position angle is estimated from the mean position angle of the outer disc isophotes measured over the region between 90\% and 95\% of the enclosed flux. The inclination angle is then derived from the mean axis ratio of the outer disc isophotes using $i = \cos^{-1}(b/a)$, where $b/a$=$1-\epsilon$ and $\epsilon$ is the ellipticity obtained from ellipse fitting. We tested different outer-region selections \citep{2019MNRAS.482.1733G, 2023MNRAS.521.1775G} and found consistent inclination estimates within uncertainties.

We used the measured structural parameters such as inclination and position angle to deproject the observed galaxy images before applying the Fourier decomposition method. This allowed us to measure bar lengths in the observed galaxies using the same method as for the simulated galaxies. For the observed clusters, we used a lower threshold of $A_2/A_0>0.1$ than for simulated cluster galaxies, since all galaxies in our sample are visually confirmed to be barred. We also estimated bar length from the ellipticity profiles obtained through isophotal analysis, using the semi-major axis at which the ellipticity reaches a maximum ($\epsilon$ > 0.2) near the end of the bar \citep{2009A&A...495..491A,2019MNRAS.482.1733G, 2007ApJ...657..790M}. The Fourier method yields slightly longer bar lengths in some cases, as also observed in the study by \citet{2019MNRAS.482.1733G}. For consistency, we used the Fourier-based bar lengths in our final analysis.

The bar pattern speed is measured using the publicly available implementation of the Tremaine--Weinberg (TW) method \citep{1984ApJ...282L...5T} developed by \citet{2023MNRAS.521.1775G}. The TW method estimates the bar pattern speed by relating the luminosity-weighted mean line-of-sight velocity to the luminosity-weighted mean position along slits placed parallel to the major axis of the disc. For a tracer (gas or stars) that satisfies the continuity equation, the method gives
\begin{equation*}
\Omega_{\rm bar}\sin i =
\frac{\int_{-\infty}^{+\infty} h(Y)
\int_{-\infty}^{+\infty} \Sigma(X,Y)V_{\rm los}(X,Y)\,dX\,dY}
{\int_{-\infty}^{+\infty} h(Y)
\int_{-\infty}^{+\infty} X\Sigma(X,Y)\,dX\,dY
}
\end{equation*}
where $\Omega_{\rm bar}$ is the bar pattern speed, $i$ is the disc inclination, $\Sigma(X,Y)$ is the projected surface brightness, $V_{\rm los}(X,Y)$ is the mean line-of-sight velocity, and $(X,Y)$ are the Cartesian coordinates along the line of nodes and perpendicular to it, respectively. The function $h(Y)$ is a weighting function that selects the slits parallel to the line of nodes; for a single slit at offset $Y_0$, it can be represented by $h(Y)=\delta(Y-Y_0)$. In this study, we used the stellar surface-brightness distribution and line-of-sight stellar velocities from the MaNGA integral-field unit (IFU) observations as the tracer. IFU data allow the TW method to be applied using multiple pseudo-slits across each galaxy. This provides spatial information that is not available from a single long-slit spectrum. For each slit, the TW relation can be written as $\Omega_{\rm bar}\sin i ={\langle V\rangle}/{\langle X\rangle}$. Here, $\langle V\rangle$ is the luminosity-weighted mean line-of-sight velocity, and $\langle X\rangle$ is the luminosity-weighted mean position along the slit relative to the galaxy centre. Measurements from multiple parallel slits are then used to estimate the bar pattern speed by fitting a straight line and measuring its slope.

Previous studies have demonstrated the applicability of the method to IFU observations and discussed the associated uncertainties \citep{2011MSAIS..18...23C, 2015A&A...576A.102A, 2019ApJ...884...23Z, 2019A&A...632A..51C,2020MNRAS.491.3655G, 2020A&A...641A.111C, 2021AJ....161..185W, 2023gbdd.confE..49B, 2025A&A...701A.160R}. However, the finite field of view of MaNGA can limit the slit lengths and the spatial coverage of the bar and surrounding disc. Inadequate slit lengths may affect the convergence of the TW integrals and hence the derived pattern speed \citep{2019MNRAS.482.1733G, 2023MNRAS.521.1775G}. The measurements are also sensitive to the adopted disc position angle and inclination.

We used the publicly available code of \citet{2023MNRAS.521.1775G} to measure the bar pattern speeds and estimate their uncertainties. We enabled the aperture convergence in the code to examine the stability of the measurements as the slit lengths are varied. We also used the Monte Carlo procedure implemented in the code to propagate uncertainties in the pattern speeds by varying the input parameters within their uncertainties. 

% \begin{figure*}[htb!]
%      \centering
%      \begin{subfigure}[b]{0.48\textwidth}
%          \centering
%          \includegraphics[width=\textwidth]{Simulations/mass_all_bar_combined.png}
%      \end{subfigure}
%      \begin{subfigure}[b]{0.48\textwidth}
%          \centering
%          \includegraphics[width=\textwidth]{coma/mass_all_bar_combined.png}
%      \end{subfigure} \\[1ex]
%       \begin{subfigure}[b]{0.48\textwidth}
%          \centering
%          \includegraphics[width=\textwidth]{Virgo/mass_all_bar_combined.png}
%      \end{subfigure}
%      \begin{subfigure}[b]{0.48\textwidth}
%          \centering
%       \includegraphics[width=\textwidth]{Abell_2199/mass_all_bar_combined.png}
%      \end{subfigure}
%      \caption{Distribution of stellar mass for all galaxies (black) and barred galaxies (purple) with cluster-centric distance in TNG50 (top left), Coma cluster (top right), Virgo cluster (bottom left), and Abell 2199 (bottom right). The number of galaxies in each radial bin is marked near the corresponding data point. The dashed line with data points shows the mean trend in stellar mass across the radial bins. Error bars represent the 1$\sigma$ uncertainties estimated using the bootstrap method. Bins with fewer than 3 galaxies are not included.}
%     \label{fig:mass_fraction}
% \end{figure*}

Before applying the TW method, we verified that the required geometric conditions are satisfied. Specifically, the galaxy inclinations are within the range $20^{\circ} < i < 70^{\circ}$, and a bar position angle offset is greater than $10^{\circ}$ from both the photometric major and minor axes. We used the \textsc{PaFit} v2.0.8 package to derive the kinematic position angles of the disc from the MaNGA stellar velocity fields for the TW method \citep{2006MNRAS.366..787K}.

We cross-matched the 92 barred galaxies in the Coma cluster with MaNGA, resulting in 62 galaxies. Among these, 40 galaxies satisfy the geometric criteria for the TW method. We further adopt the same quality threshold (normalised root-mean-square error smaller than 0.2) as \citet{2023MNRAS.521.1775G}, and this resulted in a final sample of 27 galaxies with reliable bar pattern speed measurements.

The Virgo cluster is not covered by the MaNGA survey because of the survey's sky coverage. Although 15 sample barred galaxies overlap with observations from the Multi Unit Spectroscopic Explorer (MUSE), only 5 galaxies are fully covered by the available MUSE pointings, while the remaining galaxies have only partial coverage of the bar or stellar disc region. Therefore, we do not provide bar pattern speed measurements for the Virgo cluster. 

\begin{figure*}[htb!]
     \centering
     \begin{subfigure}[b]{0.48\textwidth}
         \centering
         \includegraphics[width=\textwidth]{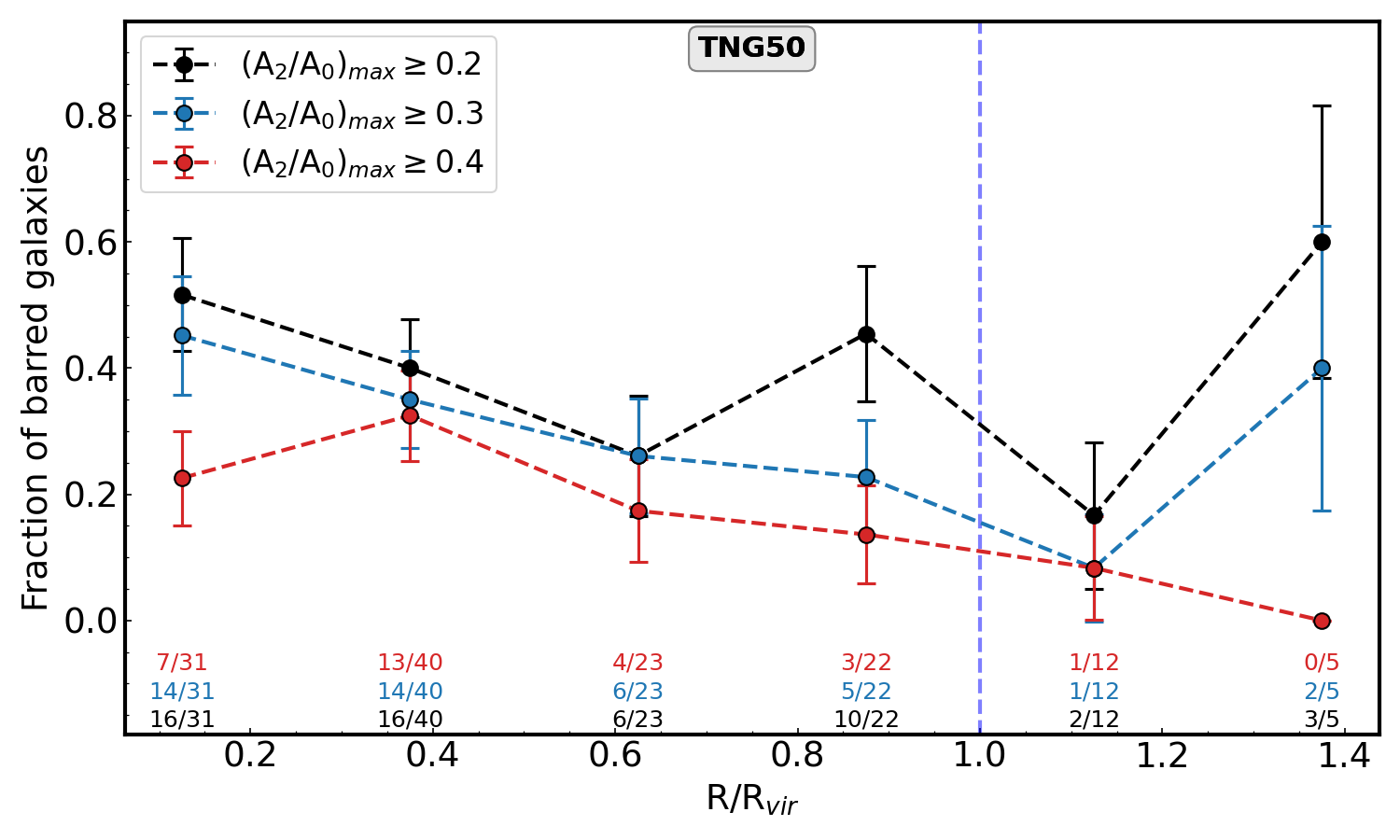}
     \end{subfigure}
     \begin{subfigure}[b]{0.48\textwidth}
         \centering
         \includegraphics[width=\textwidth]{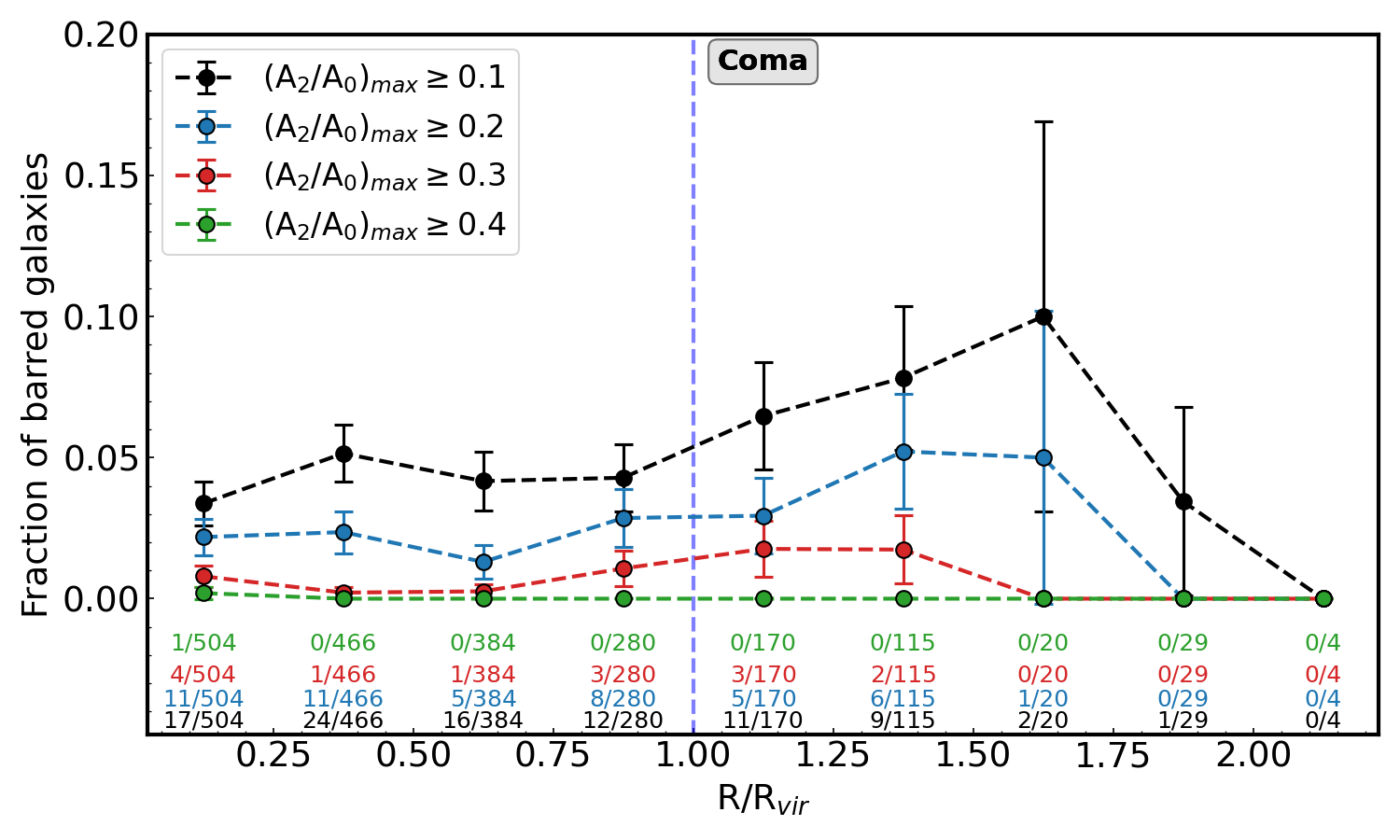}
     \end{subfigure} \\[1ex]
      \begin{subfigure}[b]{0.48\textwidth}
         \centering
         \includegraphics[width=\textwidth]{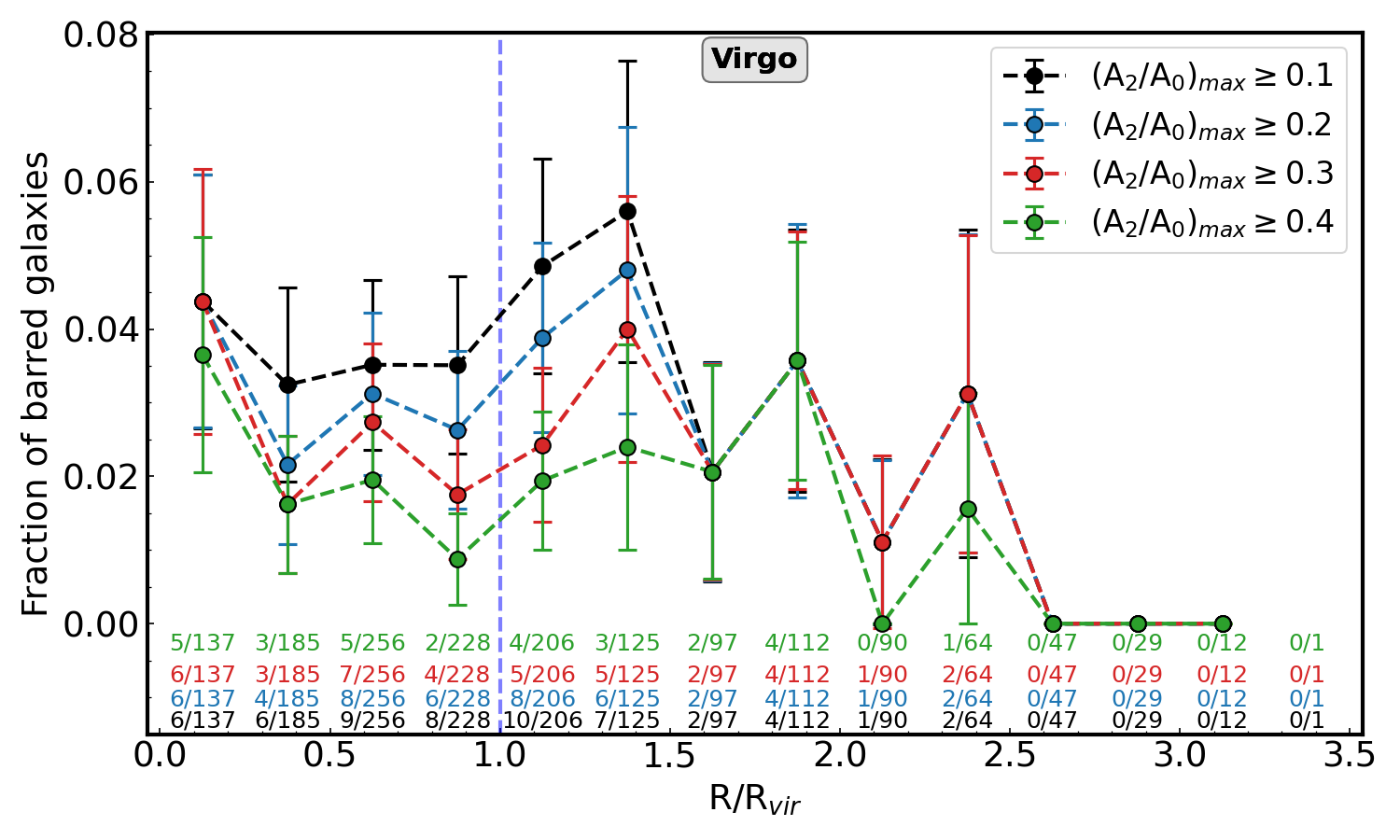}
     \end{subfigure}
     \begin{subfigure}[b]{0.48\textwidth}
         \centering
         \includegraphics[width=\textwidth]{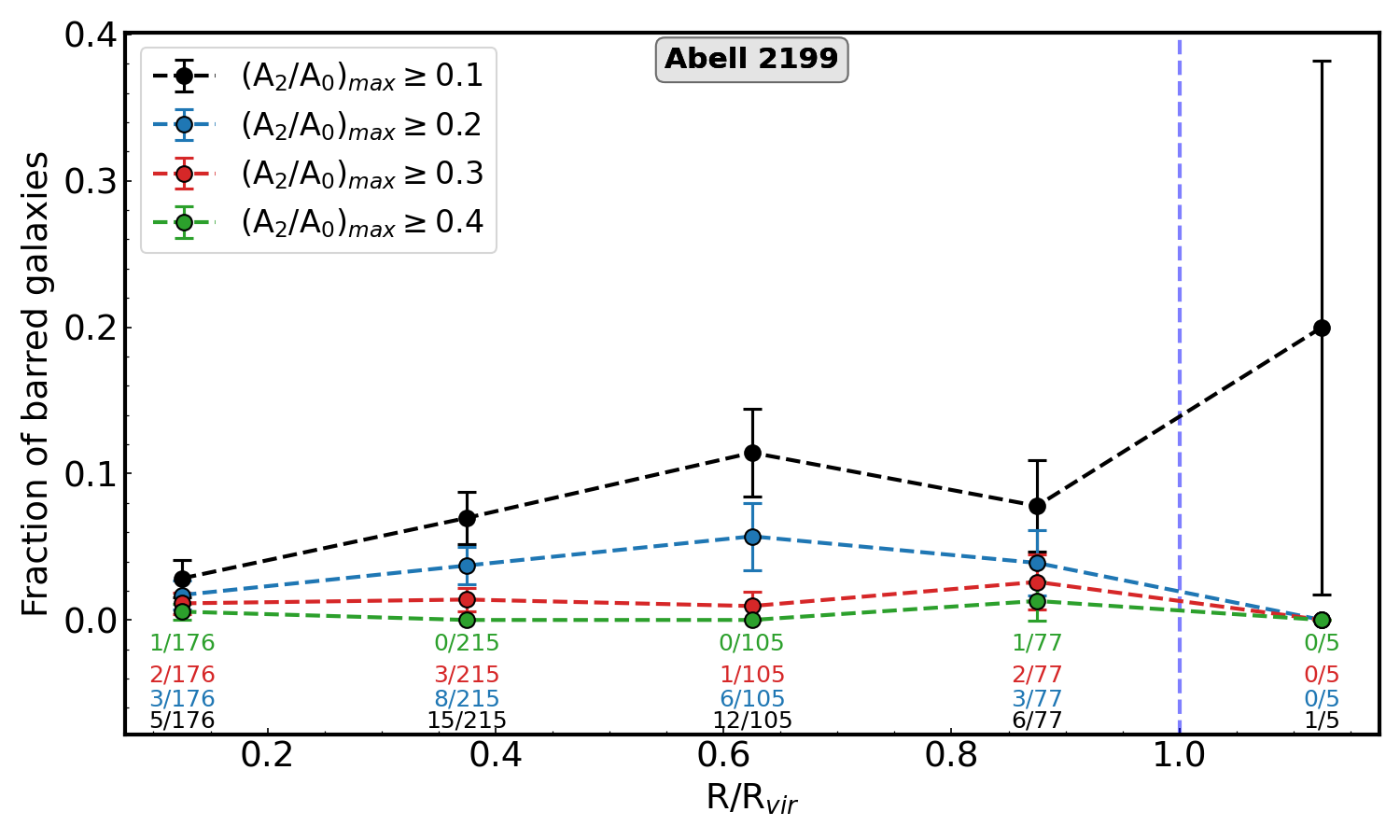}
     \end{subfigure}
     \caption{Distribution of the fraction of barred galaxies with cluster-centric distance in TNG50 (top left),  Coma cluster (top right), Virgo cluster (bottom left), and Abell 2199 (bottom right). The fractions are measured using a bin width of 0.25 $R/R_{\rm vir}$. The vertical dashed line corresponds to the virial radius ($R_{\rm vir}$) of the cluster. The numbers in each radial bin show the ratio of barred galaxies to the total number of galaxies (barred/unbarred).}
    \label{fig:bar_fraction}
\end{figure*}

\section{Results and discussion}
We further divide the sample galaxies into different star-formation categories based on their specific star formation rate (sSFR) values \citep{2014SerAJ.189....1S}. The sSFR is the SFR normalised by the stellar mass of the galaxy. These categories are star-forming ($\log(\mathrm{sSFR}) \geq -10.8$), green valley ($-11.8 < \log(\mathrm{sSFR}) < -10.8$), and quenched ($\log(\mathrm{sSFR}) \leq -11.8$) populations.

\subsection{Mass distribution}
We first examine how the stellar mass of cluster galaxies is distributed across cluster-centric distance for all clusters in our sample. Fig.~\ref{fig:mass_fraction} presents the variation of stellar mass with projected cluster-centric distance for observed clusters and with 3D cluster-centric distance for the TNG50 cluster. To ensure consistent comparison across clusters, the cluster-centric distances are normalised by the corresponding virial radius, and a common bin size of 0.25 is used throughout the analysis, except for the morphological analysis, for which a bin size of 0.3 is adopted to ensure adequate numbers of galaxies in each bin. The associated uncertainties are estimated using bootstrap resampling and are represented as error bars in the figures to evaluate the reliability of the mean radial trends.

Among the observed clusters, Virgo exhibits the most noticeable decrease in stellar mass with increasing cluster-centric distance, indicating that more massive galaxies are preferentially located toward the inner regions. The Coma and Abell 2199 clusters show only weak radial variations, while the TNG50 cluster does not display a comparable trend. These differences may reflect variations in the evolutionary histories and dynamical states of the clusters, although differences in the stellar mass estimation methods may also contribute to the observed trends.

Fig.~\ref{fig:mass_fraction} also presents the stellar mass distribution of barred galaxies. The observed clusters show trends similar to those seen for the full galaxy sample. On the other hand, the TNG50 cluster barred galaxies show an initial increase followed by a decline in stellar mass with cluster-centric distance. This behaviour may reflect differences in environmental processing of galaxies in simulations, where interactions, mergers, and bar evolution can proceed differently from those observed in clusters.

Further, we investigate the fraction of barred galaxies in different stellar mass bins, as shown in Fig.~\ref{fig:bar_fraction_with logmass}. The observed clusters show an overall increase in the barred galaxy fraction with stellar mass, reaching a maximum around $\log(M_{\star}/M_{\odot}) \sim 10.5{-}11.0$. Beyond this range, the barred fraction decreases in Coma and Virgo, although the outermost bins are affected by relatively small number statistics.

In contrast, the TNG50 galaxies exhibit a continuous rise in the barred fraction with increasing stellar mass over the explored mass range. This trend suggests that bars are more commonly associated with massive galaxies, consistent with the idea that massive disc galaxies are more favourable for bar formation and long-term survival \citep{2012ApJ...758..136S}. Similar trends have been reported in previous observational studies of the Virgo and Coma clusters, as well as in the more distant cluster SMACS J0723 \citep{2010ApJ...711L..61M, 2012ApJ...761L...6M, 2023A&A...678A..54M}. For simulations, our results are consistent with previous studies based on the IllustrisTNG simulations, which also reported an increase in the bar fraction with stellar mass up to approximately $\log(M_{\star}/M_{\odot}) \sim 11.0$ in both TNG50 and TNG100, followed by a decline in some studies at higher masses \citep{2020ApJ...904..170Z, 2020MNRAS.491.2547R, 2026MNRAS.553g2101C}. Our sample consists of barred galaxies only up to $\log(M_{\star}/M_{\odot}) \sim 11.0$, so we cannot investigate this decline at higher masses. The higher bar fraction observed in TNG50 compared with the observed clusters may partly reflect differences in sample selection between simulations and observations. 

\subsection{Fraction of barred galaxies}
We further investigate the distribution of barred galaxies throughout the cluster environment. Fig.~\ref{fig:bar_fraction} shows the variation in the fraction of barred galaxies as a function of normalised cluster-centric distance.

The barred galaxy fraction exhibits different behaviours across the clusters. In the Coma cluster, the barred fraction \textbf{($(A_2/A_0)_{\rm max}\geq0.1$)} gradually increases with cluster-centric distance, reaches a maximum around $R/R_{\rm vir} \sim 1.5$, and decreases toward the outer regions. Virgo shows comparatively lower barred fractions with noticeable fluctuations, followed by a decline at larger radii. In Abell 2199, the barred fraction peaks at intermediate cluster-centric distances and decreases outward. For bars with $(A_2/A_0)_{\rm max}\geq0.2$, the observed clusters broadly retain the radial trends seen for the full barred sample. However, when only stronger bars are considered, with $(A_2/A_0)_{\rm max}\geq0.3$ and $\geq0.4$, the barred fractions in Coma and Abell 2199 remain nearly flat across the radial range, with considerable fluctuations likely arising from the small number of galaxies in these subsamples. In Virgo, however, the stronger-bar fractions decrease toward $R/R_{\rm vir}\sim1$ and increase at larger cluster-centric distances, showing substantial fluctuations in the outer regions. On the other hand, the TNG50 galaxies do not show a clear monotonic trend and instead display significant variations across different radial bins. The bar fraction for galaxies with $(A_2/A_0)_{\rm max}\geq0.3$ and $\geq0.4$ shows an overall decline with increasing cluster-centric distance, despite some fluctuations in the outermost radial bins likely associated with the smaller number of galaxies.

The differences in these trends may reflect the varying dynamical states and environmental histories of the clusters. Intermediate cluster regions may favour bar formation and survival through tidal interactions and galaxy encounters, while the dense inner regions of clusters may suppress bar formation due to stronger environmental effects \citep{Thompson1981, valluri.1993, Andersen1996, 2009A&A...497..713B, 2014MNRAS.439.1749L}. The fluctuations observed in the outer regions are also likely influenced by small-number statistics. A similar radial trend is reported by \citet{2026arXiv260908962M}. In their study of 71 clusters over the redshift range 0.2 $\leq$ $z$ $\leq$ 0.5, they find a lower bar fraction towards the cluster centres using the Euclid Q1 visual morphology catalogue, suggesting a possible suppression of bars in the dense inner regions. However, their analysis combines galaxies from multiple clusters, which may span different dynamical states, whereas our study examines the radial trends in individual clusters.

\subsection{Normalised bar length }\label{sec:bar_length}
\citet{2026A&A...711A.273W} reported a decreasing trend in normalised bar length with increasing cluster-centric distance in Abell 2199, independent of the normalisation parameter used, including disc scale length, $R_{50}$, and $R_{90}$. In this work, we use deprojected $R_{90}$ to normalise the bar length, since it provides a good approximation to the disc extent and allows a consistent comparison among the different samples.

% \begin{figure*}[htb!]
%      \centering
%      \begin{subfigure}[b]{0.49\textwidth}
%          \centering
%          \includegraphics[width=\textwidth]{Simulations/rbar_r90.png}
%      \end{subfigure}
%      \begin{subfigure}[b]{0.48\textwidth}
%          \centering
%          \includegraphics[width=\textwidth]{coma/all_rbar_r90.png}
%      \end{subfigure} \\[1ex]
%       \begin{subfigure}[b]{0.48\textwidth}
%          \centering
%          \includegraphics[width=\textwidth]{Virgo/all_rbar_r90.png}
%      \end{subfigure}
%      \begin{subfigure}[b]{0.48\textwidth}
%          \centering
%          \includegraphics[width=\textwidth]{Abell_2199/all_rbar_r90.png}
%      \end{subfigure}
%      \caption{Distribution of bar length  ($R_{\rm bar}$) normalised by $R_{90}$ in the TNG50 cluster (top left), Coma cluster (top right), Virgo cluster (bottom left), and Abell 2199 (bottom right). The number of galaxies in each bin is marked near the corresponding data point. The dashed line with data points shows the mean trend in normalised bar length  across the radial bins. Error bars represent the 1$\sigma$ uncertainties estimated using the bootstrap method. Bins with fewer than 3 galaxies are not included.}
%     \label{fig:normalized_bar_with_r90}
% \end{figure*}

\begin{figure*}[htb!]
     \centering
     \begin{subfigure}[b]{0.245\textwidth}
         \centering
         \includegraphics[width=\textwidth]{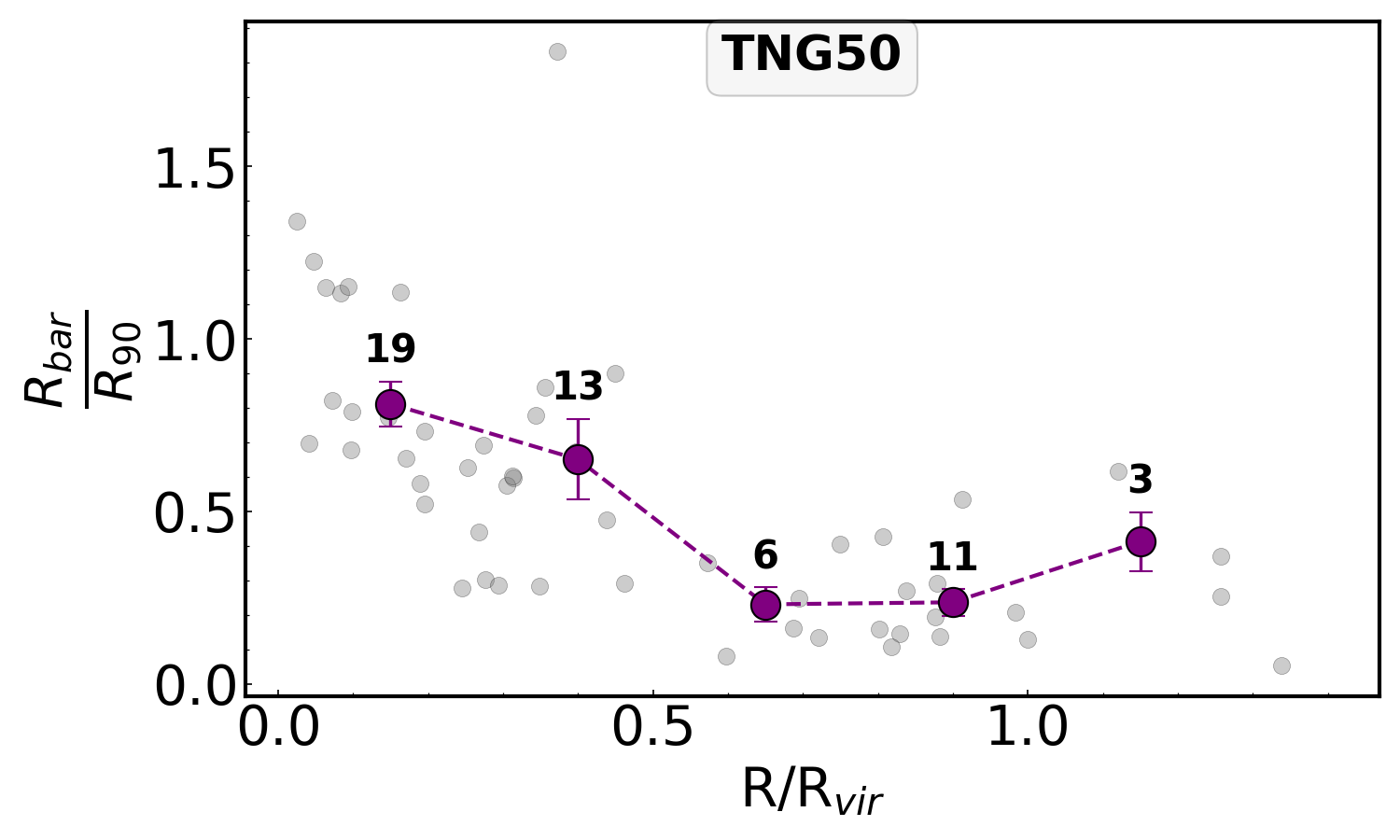}
     \end{subfigure}
     \begin{subfigure}[b]{0.245\textwidth}
         \centering
         \includegraphics[width=\textwidth]{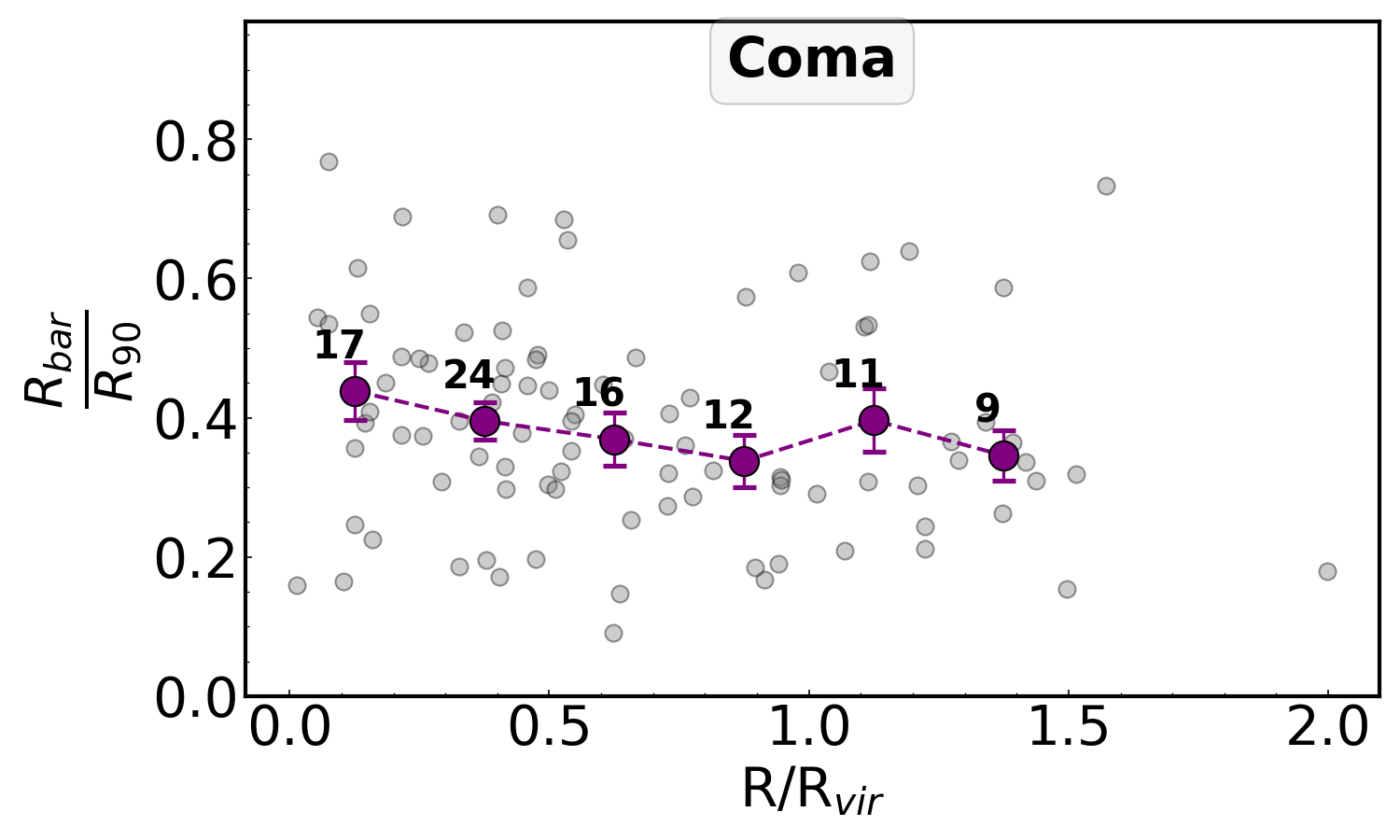}
     \end{subfigure}
      \begin{subfigure}[b]{0.245\textwidth}
         \centering
         \includegraphics[width=\textwidth]{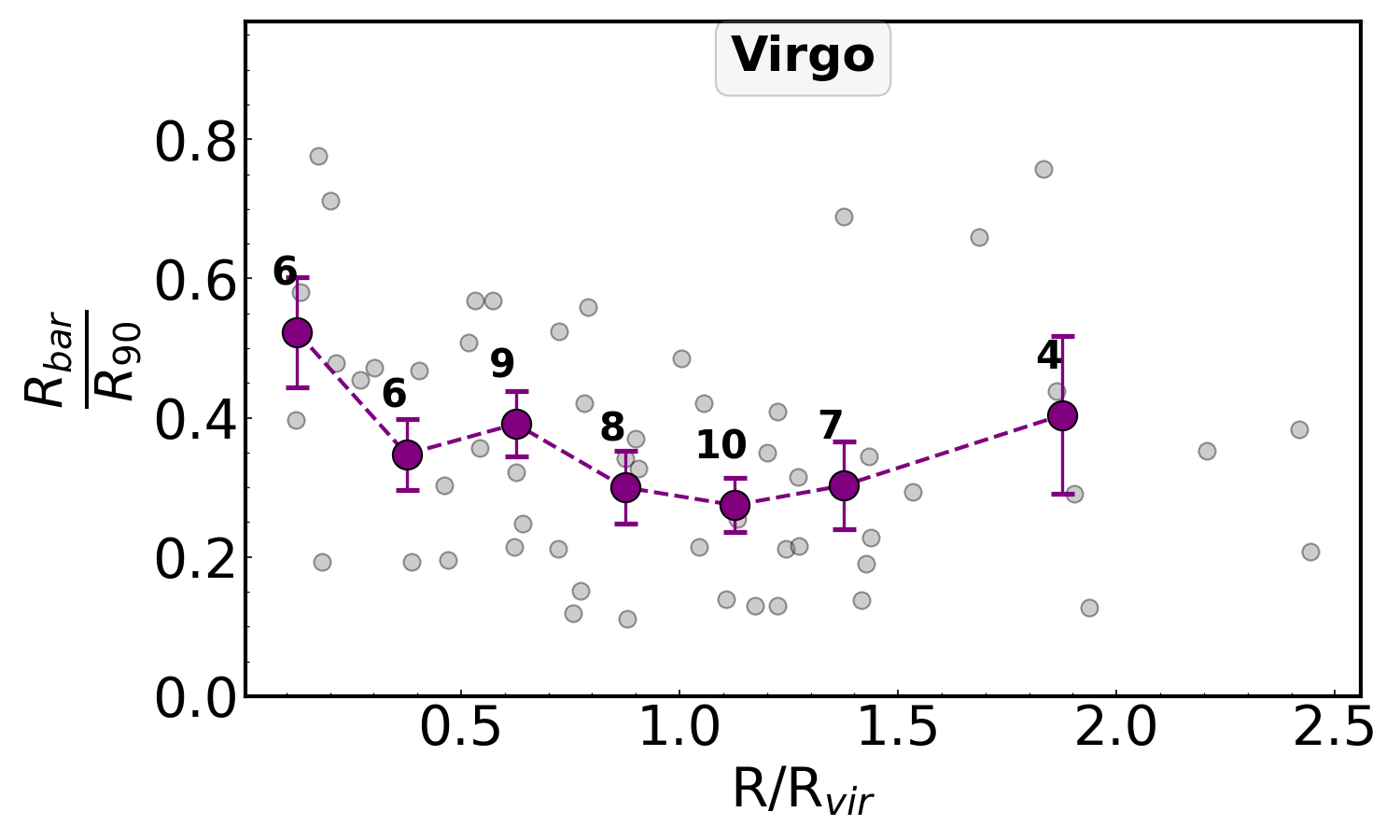}
     \end{subfigure}
     \begin{subfigure}[b]{0.245\textwidth}
         \centering
         \includegraphics[width=\textwidth]{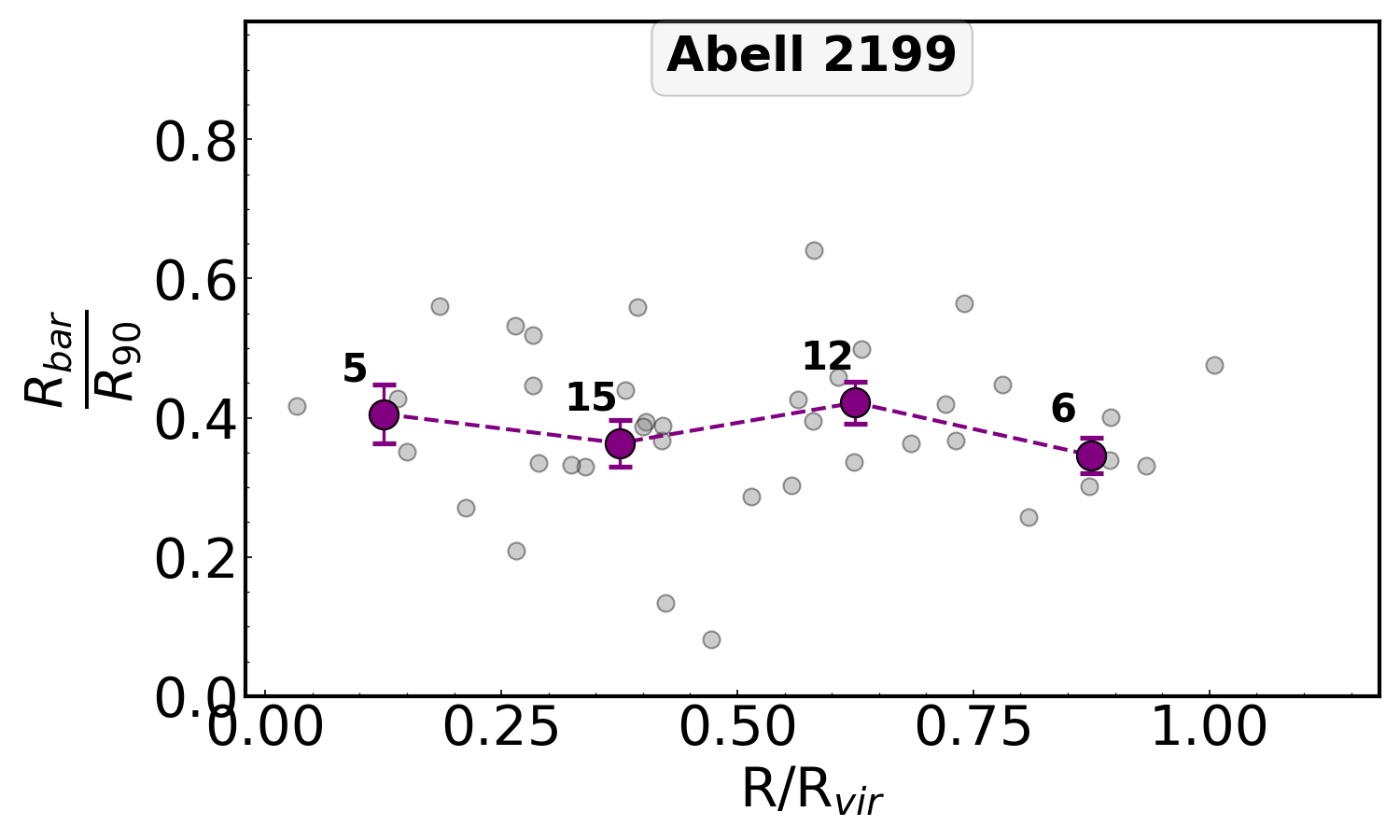}
     \end{subfigure}
     \caption{Distribution of bar length  ($R_{\rm bar}$) normalised by $R_{90}$ in the TNG50, Coma, Virgo, and Abell 2199, shown from left to right. The number of galaxies in each bin is marked near the corresponding data point. The dashed line with data points shows the mean trend in normalised bar length  across the radial bins. Error bars represent the 1$\sigma$ uncertainties estimated using the bootstrap method. Bins with fewer than 3 galaxies are not included.}
    \label{fig:normalized_bar_with_r90}
\end{figure*}

\begin{figure*}[htb!]
     \centering
     \begin{subfigure}[b]{0.33\textwidth}
         \centering
         \includegraphics[width=\textwidth]{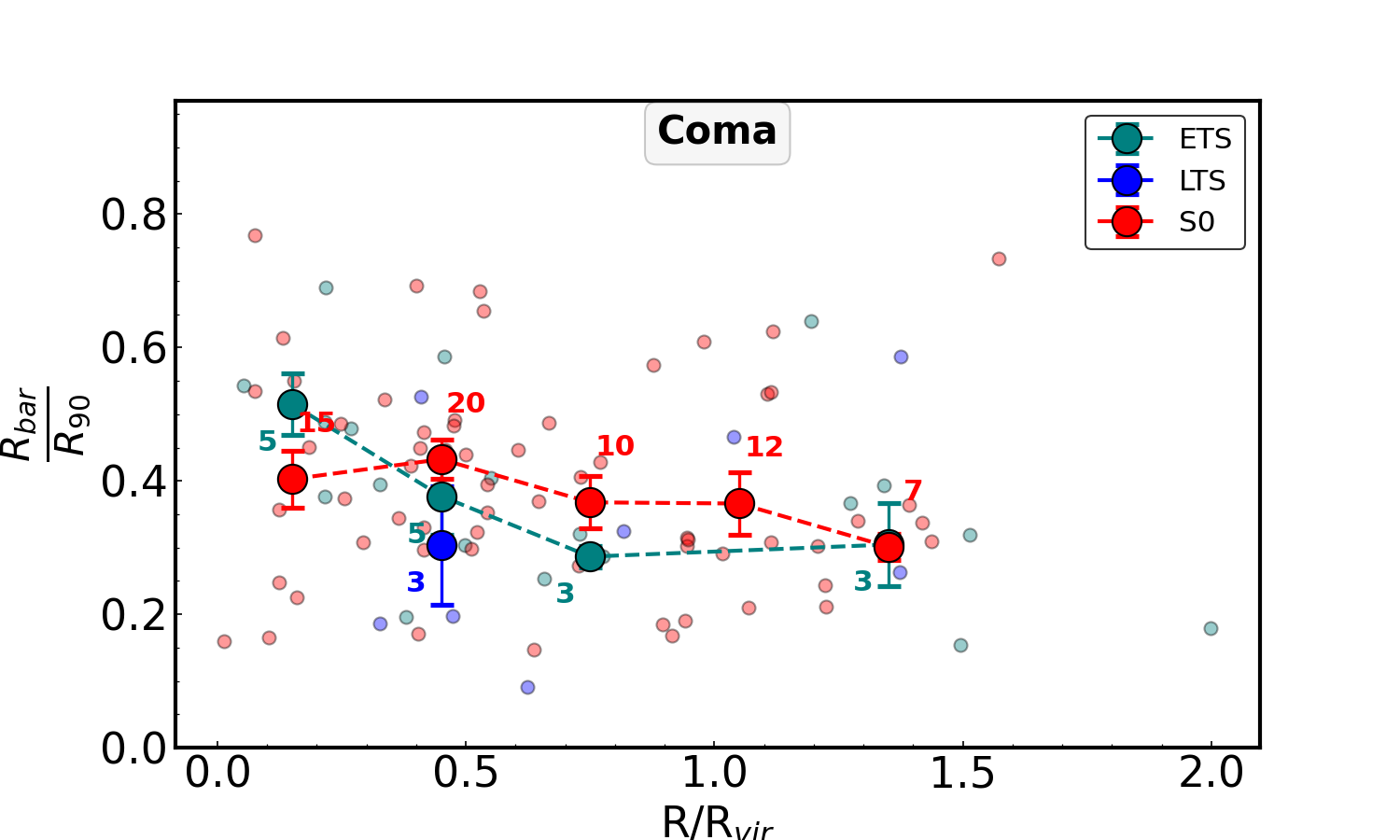}
     \end{subfigure}
     \begin{subfigure}[b]{0.33\textwidth}
         \centering
         \includegraphics[width=\textwidth]{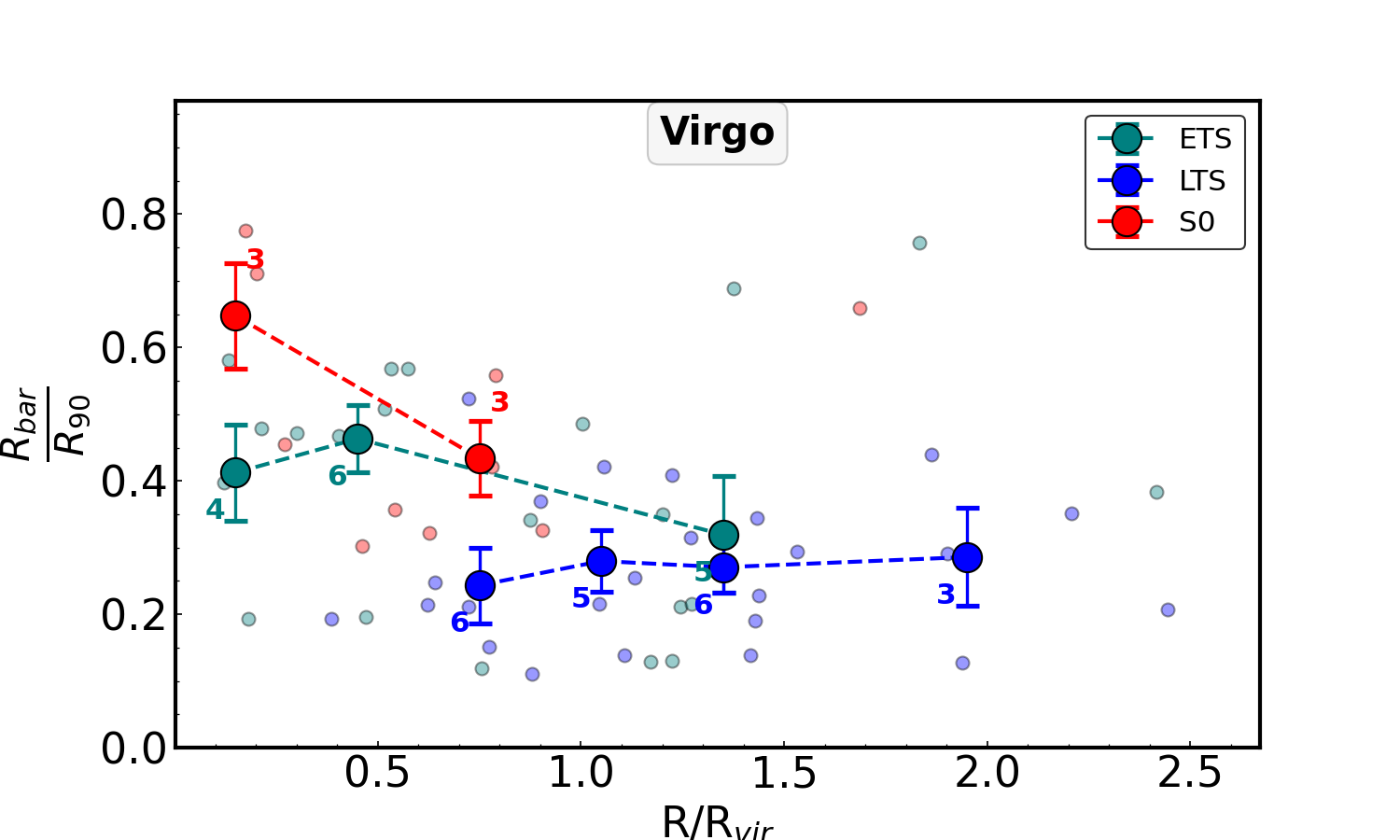}
     \end{subfigure} 
      \begin{subfigure}[b]{0.33\textwidth}
         \centering
         \includegraphics[width=\textwidth]{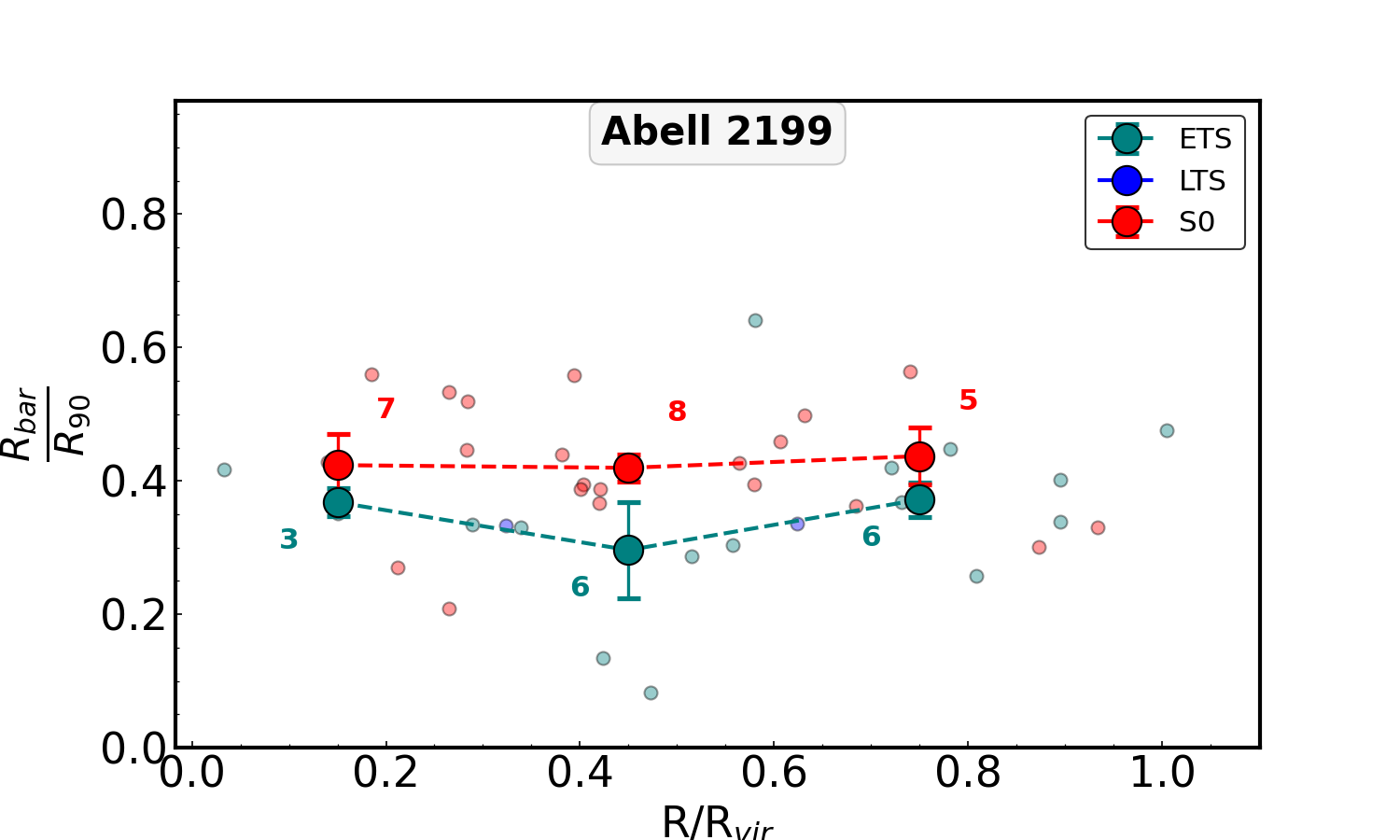}
     \end{subfigure}
     \caption{Distribution of bar length ($R_{\rm bar}$) normalised by $R_{90}$ for different galaxy morphologies (S0: red; ETS: teal; LTS: blue) in the Coma cluster (left), Virgo cluster (middle), and Abell 2199 (right). The number of galaxies in each bin is marked near the corresponding data point. The dashed line with data points shows the mean trend in normalised bar length across the radial bins (bin size = 0.3). Error bars represent the 1$\sigma$ uncertainties estimated using the bootstrap method. Bins with fewer than 3 galaxies are not included.}
    \label{fig:morph_normalized_bar_with_r90}
\end{figure*}

Fig.~\ref{fig:normalized_bar_with_r90} shows the variation of the normalised bar length, $R{_{\rm bar}}$/$R_{90}$, as a function of projected cluster-centric distance. Abell 2199 shows weak fluctuations in normalised bar length with increasing cluster-centric distance. A clear overall trend is seen in the TNG50 galaxies, although the outer regions show noticeable fluctuations. Virgo exhibits a weak declining trend up to intermediate radii, while Coma shows a comparatively shallow gradient with only mild variations across the cluster-centric distance range.

In simulations, we have the privilege of exploring the cluster from different projections. We therefore investigate the trends in normalised bar length using different projected cluster-centric distances ($xy$, $yz$, and $zx$ planes), as shown in Fig.~\ref{fig:proj_normalized_bar_with_r90}. All projected cluster-centric distances show a similar trend, where the normalised bar length decreases with increasing cluster-centric distance.

To further investigate the dependence of normalised bar length on galaxy morphology, we separated the observational sample into ETS, S0, and LTS (Fig.~\ref{fig:morph_normalized_bar_with_r90}). This analysis follows the results of \citet{2026A&A...711A.273W}, who reported that the decreasing trend in normalised bar length is primarily associated with ETS galaxies rather than S0 galaxies. Since morphological classifications are not available for the TNG50 cluster sample, this analysis is restricted to the observed clusters.

In the Coma cluster, ETS galaxies show a clear decrease in normalised bar length with increasing cluster-centric distance, whereas the S0 population remains comparatively flat across the radial range. Because S0 galaxies constitute a larger fraction of the barred population in Coma, their shallow distribution likely reduces the overall gradient observed in the combined sample.

A similar mild decreasing trend for ETS galaxies is also observed in Abell 2199 when adopting the same radial binning. In contrast, Virgo shows a more complex behaviour. The ETS galaxies initially show a mild increase in normalised bar length, followed by a decline toward larger cluster-centric distances. The LTS population in Virgo remains approximately constant with a mild outward increase.  The S0 population in Virgo exhibits a steep decline in normalised bar length with increasing cluster-centric distance. However, this trend should be interpreted cautiously because of the small number of galaxies, which populate only two radial bins. The different behaviour observed in Virgo may be related to its dynamically less active state than the Coma cluster and its galaxy population. Compared to Coma and Abell 2199, Virgo contains a larger fraction of LTS galaxies, which may contribute to the weaker and more complex radial trends observed in its barred galaxy population.

These results suggest that the environmental influence on bar growth depends on both galaxy morphology and cluster dynamical state. ETS+Bar galaxies show a clearer decrease in normalised bar length with increasing cluster-centric distance than S0 galaxies, indicating a stronger response to environmental processes. However, these trends should be interpreted with caution because of the small number of galaxies in some morphological bins.

Previous studies have reported that bar properties depend on the environment. \citet{2023A&A...679A...5A} compared Virgo cluster and field galaxies at comparable luminosities and found that cluster galaxies host shorter bars on average. However, this difference becomes less pronounced when bar lengths are normalised by $R_{90}$, suggesting that the environmental dependence is partly associated with differences in host-galaxy sizes. More recently, \citet{2026A&A...705A.115C} extended this comparison to galaxies in the Virgo cluster, filaments, and the field. They found that cluster galaxies have shorter median bar lengths than galaxies in less dense environments, with the difference persisting even when bar lengths are normalised by the disc scale length. This suggests that the cluster environment may influence bar evolution, potentially leading to a slower secular evolution of bars. In the present work, we investigate the radial variation of bar properties within individual clusters spanning different dynamical states. Our results show that the normalised bar length varies with cluster-centric distance, with the trends depending on both galaxy morphology and cluster. This indicates that bar properties are not uniform within cluster environments and may be influenced by the local conditions and dynamical history of the host cluster.

We further investigate the radial trend in the normalised bar lengths using the cluster-centric distributions of the $R_{\rm bar}$ and $R_{90}$ separately for all four clusters (Fig.~\ref{fig:r_bar_with_r90}). For the observed clusters, both $R_{\rm bar}$ and $R_{90}$ show radial variations with cluster-centric distance. The trends in $R_{\rm bar}/$$R_{90}$ are also evident when considering $R_{\rm bar}$ alone, as shown in Fig.~\ref{fig:r_bar_with_r90}. This indicates that the observed trends in the normalised bar lengths are not solely attributable to variations in the host galaxy size, but reflect the radial behaviour of both bar and galaxy sizes. In contrast, the TNG50 cluster shows a different behaviour, with $R_{90}$ decreasing toward the cluster centre, consistent with tidal truncation of galaxies in the inner region of the cluster environment. For TNG50, the higher $R_{\rm bar}/$$R_{90}$ ratios in the inner regions are primarily driven by smaller $R_{90}$ values, potentially reflecting tidal truncation of the outer discs. In contrast, both $R_{\rm bar}$ and $R_{90}$ vary with cluster-centric distance in the observed clusters, indicating that the radial trends in normalised bar lengths reflect variations in both quantities.

We verified that this trend remains qualitatively unchanged when projected cluster-centric distances are used in TNG50. The absence of a similarly clear trend in the observed clusters may result from projection effects in the cluster-centric distances, which can place galaxies at different three-dimensional radii into the same projected radial bins. Differences between the observed and simulated clusters, including their evolutionary histories and dynamical states, may also contribute to the observed behaviour, although the present analysis does not allow these effects to be disentangled.

\subsection{Bar strength}
Fig.~\ref{fig:bar_strength} shows the variation of bar strength with normalised cluster-centric distance for the barred galaxy sample. Bar strength is measured using the maximum amplitude of the $A_{2}/A_{0}$ ratio \citep{2002MNRAS.330...35A}.

The clusters exhibit different radial behaviours in bar strength, similar to the trends observed for the bar length alone, as shown in the upper panel of Fig.~\ref{fig:r_bar_with_r90}. In TNG50, bar strength shows noticeable fluctuations with cluster-centric distance, with stronger bars generally found near the cluster centre than in the outskirts. Coma and Virgo also show higher bar strength near the cluster centre, followed by a decrease and then an increase towards the outer regions, although the uncertainties are relatively large in Virgo. In contrast, Abell 2199 exhibits only weak radial variations, with bar strength remaining nearly constant across the explored radial range. These results indicate that the radial variation in bar strength differs among clusters and does not follow a uniform trend, but shows stronger bars near the cluster centre.

The comparison of bar strength across the observed clusters and TNG50 should be interpreted with caution because the measurements are based on different tracers. In the observed clusters, bar strength is measured from stellar light distribution, while the TNG50 measurements are based on the stellar-mass distribution. Furthermore, the greater distance of Coma compared with Virgo may contribute to differences in the measured bar strengths. These factors may partly account for the differences in the measured bar strengths. However, intrinsic differences in galaxy populations and cluster dynamical states may also contribute to the observed variations.

The environmental dependence of bar strength has been investigated in previous studies. \citet{2016ApJ...826..227L} showed through simulations that tidal forces can trigger bar formation and produce stronger bars in galaxies on tighter cluster orbits. Similarly, \citet{2019NatAs...3..844Y} reported an enhanced barred galaxy fraction around interacting clusters compared with isolated clusters, suggesting that cluster dynamical state may influence bar formation. However, \citet{2023A&A...679A...5A} found no significant difference in bar strength between Virgo cluster and field galaxies for bright galaxies, while faint cluster galaxies host weaker bars than their field counterparts. Our results extend these studies by examining the radial variation of bar strength within individual clusters. The different radial behaviours observed across TNG50, Coma, Virgo, and Abell 2199 suggest that the influence of the cluster environment on bar strength varies with cluster-centric distance and dynamical state.

\subsection{Bar pattern speed}\label{sec:pattern_speed}
\begin{figure*}[htb!]
     \centering
     \begin{subfigure}[b]{0.48\textwidth}
         \centering
         \includegraphics[width=\textwidth]{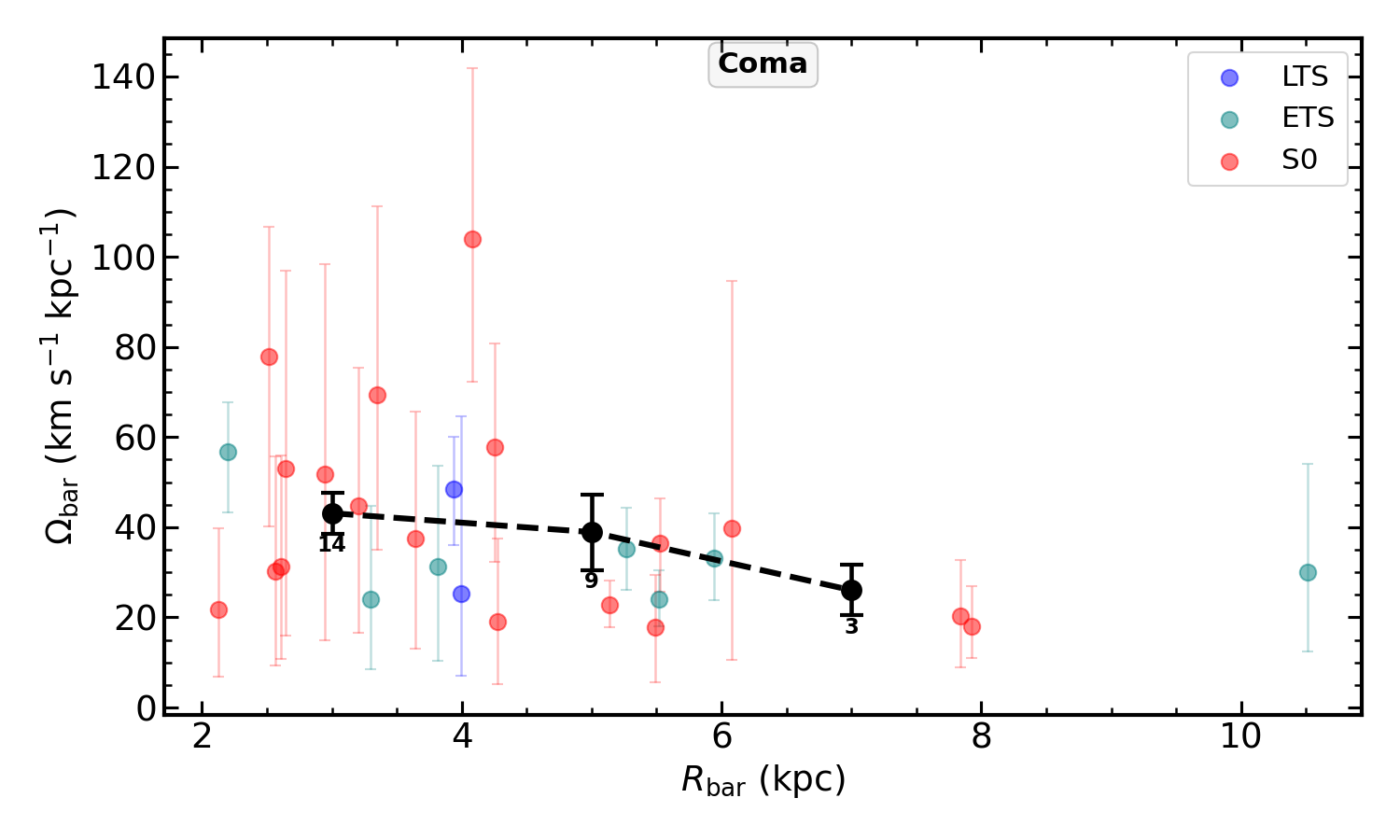}
     \end{subfigure}
     \begin{subfigure}[b]{0.48\textwidth}
         \centering
         \includegraphics[width=\textwidth]{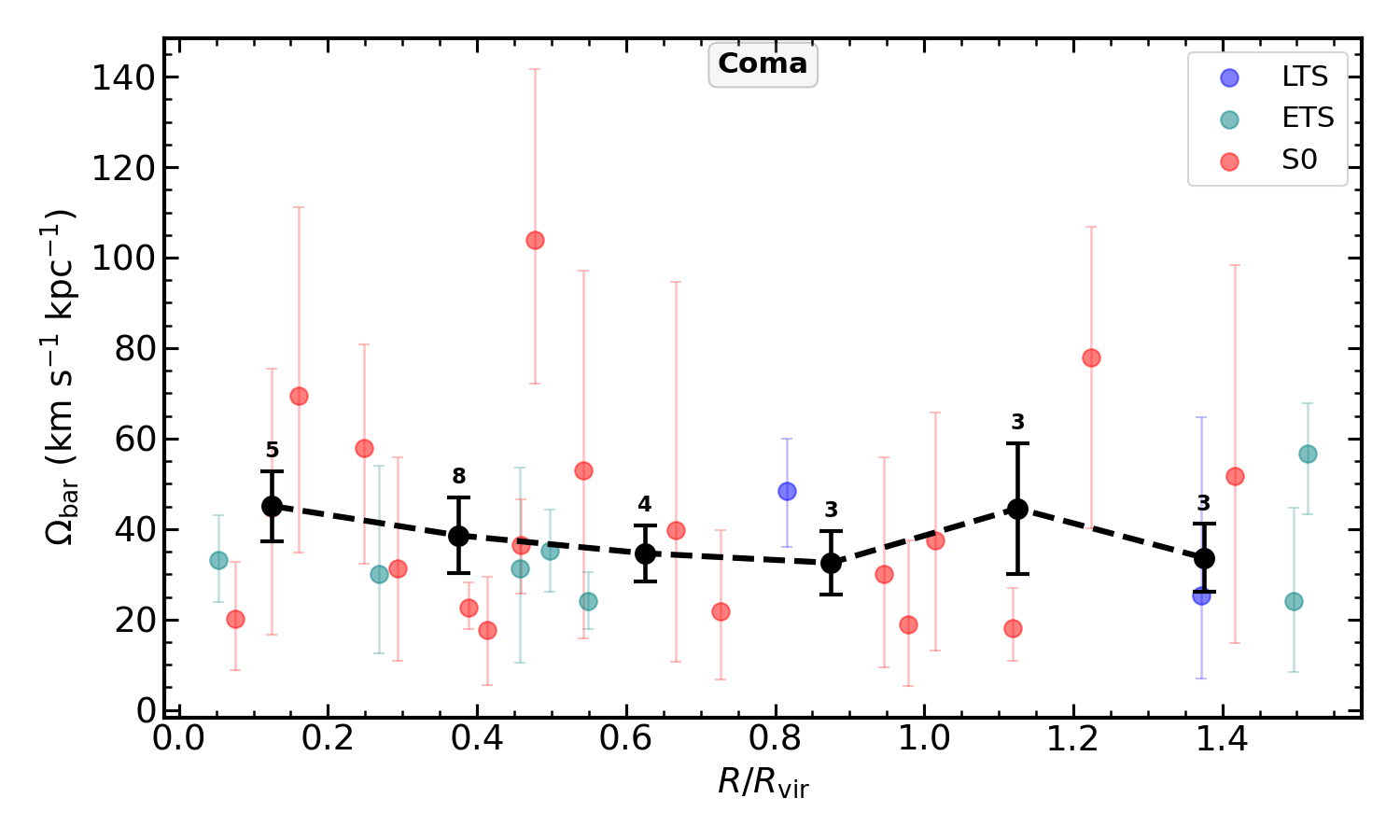}
     \end{subfigure}
     \caption{Bar pattern speed ($\Omega_{\mathrm{bar}}$) as a function of deprojected bar length (left) and projected cluster-centric distance (right) in the Coma cluster. Scattered points are individual galaxies, and colour-coded by morphology: S0+Bar (red), ETS+Bar (teal), and LTS+Bar (blue). The black dashed line with data points indicates the mean trend for all galaxies across the radial bins. Error bars represent the 1$\sigma$ uncertainties estimated using the bootstrap method. Bins with fewer than 3 galaxies are not included.}
    \label{fig:bar_ps_coma}
\end{figure*}

\begin{figure*}[htb!]
     \centering
     \begin{subfigure}[b]{0.48\textwidth}
         \centering
         \includegraphics[width=\textwidth]{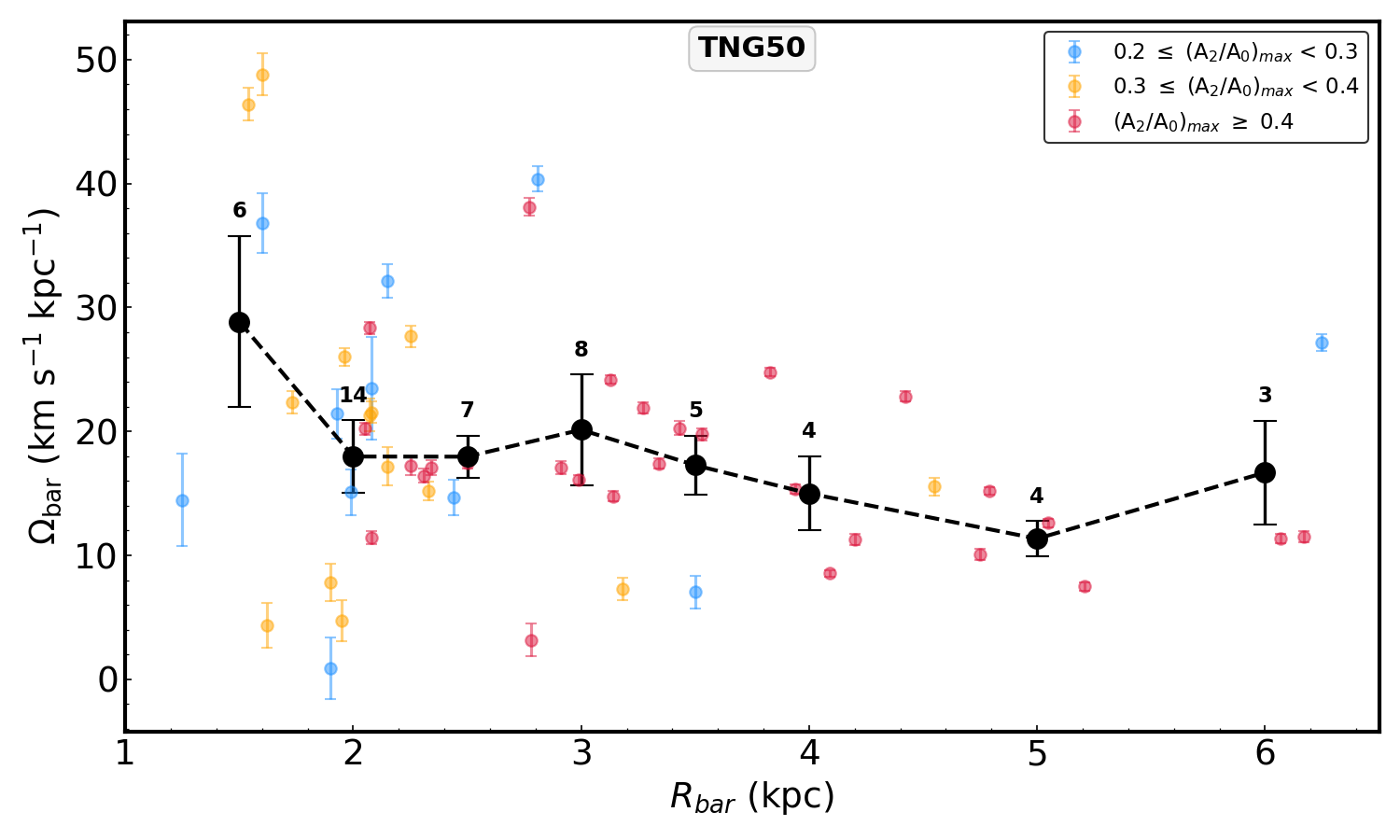}
     \end{subfigure}
     \begin{subfigure}[b]{0.48\textwidth}
         \centering
         \includegraphics[width=\textwidth]{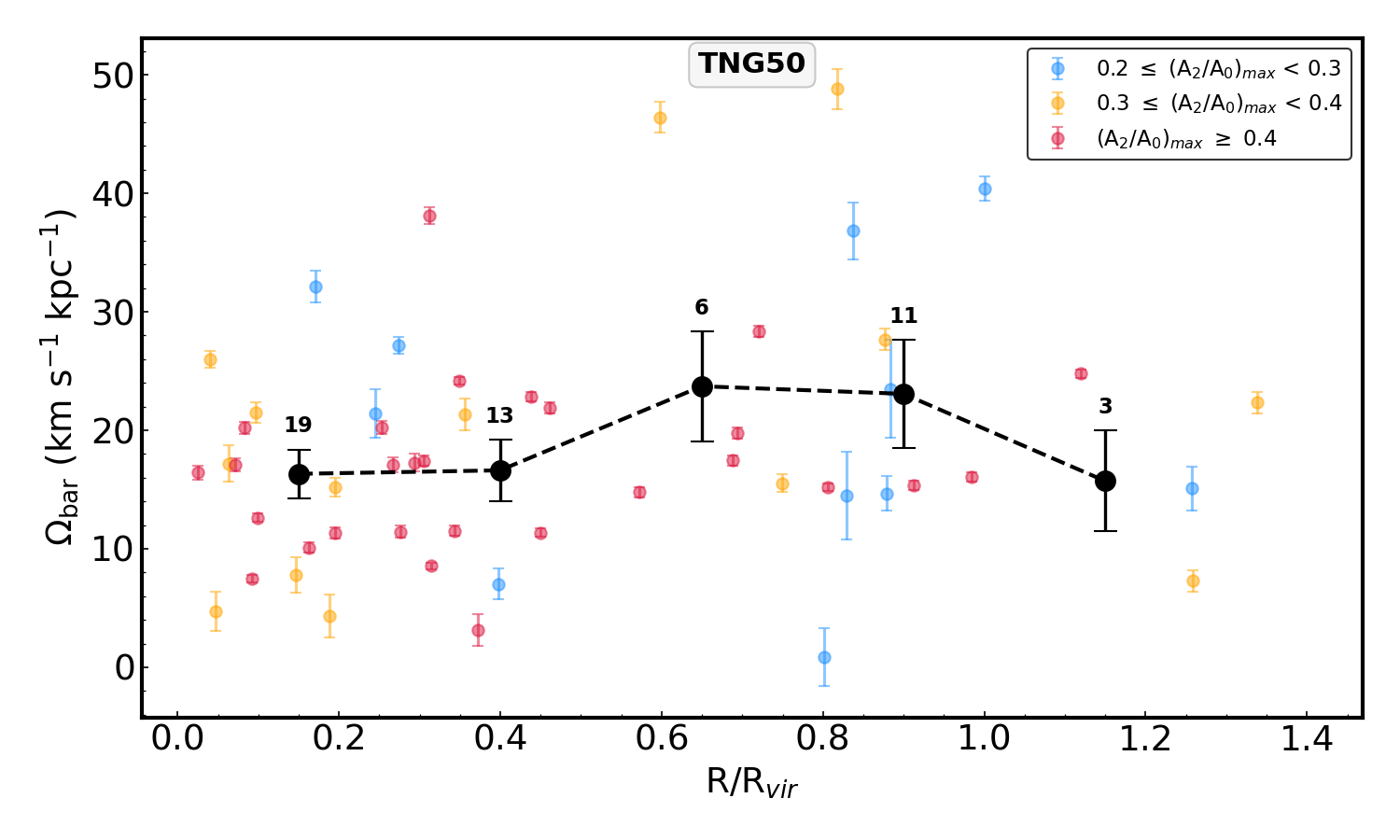}
     \end{subfigure}
     \caption{Distribution of $\Omega_{\mathrm{bar}}$ with bar length (left), and 3D cluster-centric distance (right) in TNG50 cluster. The colours of the individual galaxy data points indicate different bar strength ranges: $0.2 \leq (A_2/A_0)_{\rm max} < 0.3$ (blue), $0.3 \leq (A_2/A_0)_{\rm max} < 0.4$ (orange), and $(A_2/A_0)_{\rm max} \geq 0.4$ (red). The number of galaxies in each bin is marked near the corresponding data point. The dashed line with data points shows the mean trend across the radial bins. Error bars represent the 1$\sigma$ uncertainties estimated using the bootstrap method. Bins with fewer than 3 galaxies are not included.}
    \label{fig:bar_ps_simulations}
\end{figure*}

We further investigated the relationship between bar pattern speed, bar length, and cluster-centric distance in the Coma cluster and TNG50 galaxies. Fig.~\ref{fig:bar_ps_coma} and \ref{fig:bar_ps_simulations} show the variation of the pattern speed with bar length and normalised cluster-centric distance, respectively. The galaxies in Fig.~\ref{fig:bar_ps_coma} are colour-coded according to their morphological types to illustrate the distribution of pattern speed measurements across the different classes. However, the small number of galaxies in some morphological classes does not allow a meaningful comparison of their individual trends. Therefore, we present the combined trend for the full sample while retaining the morphological separation in Coma and the bar strength separation in TNG50 for illustration only.

In both Coma and TNG50, the mean trend shows that shorter bars generally exhibit higher pattern speeds, whereas longer bars show lower pattern speeds. This behaviour is consistent with the scenario in which bars lose angular momentum during their secular evolution, leading to bar growth accompanied by a decrease in pattern speed \citep{2015PASJ...67...63O, 2023MNRAS.521.1775G}. A similar behaviour is also reported for Abell 2199 by \citet{2026A&A...711A.273W}. Bar pattern speeds are also affected by bulge mass; simulations show that bar pattern speed decreases faster for galaxies with more massive bulges \citep{kataria.das.2019}. Galaxies closer to the cluster centre have usually undergone more mergers and bulge growth than outer disk galaxies, and this may affect the pattern speed.

When examined as a function of normalised cluster-centric distance, the pattern speed does not show any common radial dependence in the two samples. In TNG50, pattern speed remains nearly constant within uncertainties up to 0.4\,$R/R_{\rm vir}$, while Coma shows a gradual decrease in the pattern speed with cluster-centric distance. The two samples show opposite trends: the pattern speed increases with cluster-centric distance in TNG50 after 0.4\,$R/R_{\rm vir}$, while it decreases in the Coma cluster till 0.8\,$R/R_{\rm vir}$. A plausible explanation for the opposite trends observed may be the different dynamical states of the two clusters. In the dynamically active Coma cluster, the radial variations are relatively weak and should be interpreted with caution given the small number of galaxies in individual bins. Bar pattern speed evolution is often associated with angular momentum redistribution during secular evolution, with bars generally slowing down as they grow in size \citep{2024A&A...692A.159S}. However, galaxy interactions can also influence bar evolution and lead to variations in pattern speed. \citet{2026MNRAS.547ag175P} report slower bar rotation rates in high-density environments. Nevertheless, such comparisons involve different environmental regimes, whereas our analysis examines the radial variation in pattern speed within individual clusters. In contrast, galaxies in the more relaxed TNG50 cluster may experience weaker environmental processing at larger cluster-centric distances, allowing them to retain comparatively higher pattern speeds. However, given the sample size and associated uncertainties, this interpretation remains tentative. For TNG50, we also examined the variation of pattern speed using projected cluster-centric distances in the $xy$, $yz$, and $zx$ planes (Fig.~\ref{fig:proj_ps}). The overall behaviour remains broadly consistent with the 3D analysis, indicating that the main results are not sensitive to the choice of projection.

\citet{2026A&A...711A.273W} reported a correlation between pattern speed and cluster-centric distance mainly for ETS galaxies in Abell 2199. However, the present Coma sample contains only seven ETS galaxies with reliable pattern speed measurements, which is insufficient to establish a clear trend across different morphological populations.

\subsection{SF-density relation}
We further investigated the star-formation--density relation for the full galaxy sample in TNG50 and the Coma cluster. Fig.~\ref{fig:sf_gv_q} shows the variation of the star-forming, green valley, and quenched galaxy fractions with normalised cluster-centric distance.

The TNG50 cluster, which is dynamically more relaxed, is dominated by quenched galaxies over most of the radial range. The fraction of quenched galaxies decreases gradually with increasing cluster-centric distance, while the fraction of star-forming galaxies increases toward the outer regions. In contrast, the Coma cluster shows a transition between the star-forming and quenched populations near $0.5\,R/R_{\rm vir}$. By varying the radial binning, we estimated the intersection radius in Coma to be approximately $(0.45 \pm 0.06)\,R/R_{\rm vir}$. A similar behaviour is also reported for Abell 2199 by \citet{2026A&A...711A.273W}. This transition radius may indicate a characteristic environmental scale where galaxy transformation becomes significant in dynamically evolving clusters.

To investigate the barred galaxy population, we compared the $R_{\rm bar}$, $R_{90}$, and their $R/R_{\rm vir}$ among star-forming, green valley, and quenched galaxies (Fig.~\ref{fig:sf_gv_q_boxplot}). In the observed clusters, Coma and Abell 2199, star-forming barred galaxies generally have shorter bars than quenched barred galaxies, while their $R_{90}$ values are smaller in Coma and comparable in Abell 2199.  Their median cluster-centric distances also show that star-forming galaxies are preferentially located in the outskirts, whereas quenched galaxies are more centrally concentrated. These trends may suggest that environmental processes, such as tidal interactions and repeated galaxy encounters, can influence bar properties in dense environments. However, when we compare the normalised bar lengths, the differences between star-forming and quenched galaxies are less pronounced. In Coma, the median $R_{\rm bar}/$$R_{90}$ values are $0.32\pm0.07$, $0.39\pm0.05$, and $0.37\pm0.03$ for star-forming, green valley, and quenched barred galaxies, respectively. In Abell 2199, the corresponding values are $0.35\pm0.04$, $0.38\pm0.04$, and $0.39\pm0.03$. Thus, the normalised bar length shows only a modest difference between star-forming and quenched galaxies in the observed clusters.

In TNG50, $R_{\rm bar}$ and $R_{90}$ show opposite trends between the star-forming and quenched populations. When considering the normalised bar length, values are $0.37\pm0.12$ and $0.58\pm0.08$ for star-forming and quenched barred galaxies, respectively, indicating a larger normalised bar length for the quenched population. However, the TNG50 barred sample contains only three star-forming galaxies and one green valley galaxy. Therefore, the corresponding trends should be interpreted with caution and are included primarily for qualitative comparison with the observed clusters.

We further explore the green valley galaxies in the Coma cluster by separating them into early-phase green valley galaxies ($-11.3 < \log(\mathrm{sSFR}) < -10.8$) and late-phase green valley galaxies ($-11.8 < \log(\mathrm{sSFR}) \leq -11.3$). The two samples contain 5 and 12 galaxies, respectively. These show differences in their median bar lengths, with $R_{\rm bar}=4.40\pm1.32$ and $3.16\pm0.69$ for early- and late-phase green valley galaxies, respectively. Their median $R_{90}$ values are also slightly different, at $12.24\pm2.54$ and $11.41\pm2.25$, respectively. However, these differences are not reflected in the normalised bar lengths, which show no significant difference between the two populations, with median values of $0.39\pm0.08$ and $0.39\pm0.07$ for early- and late-phase green valley galaxies, respectively. Their median cluster-centric distances are also comparable, at $0.50\pm0.13$ and $0.53\pm0.15$, respectively. Both populations lie near the characteristic transition scale of $R/R_{\rm vir}\sim0.5$. These suggest that, within our sample, the normalised bar lengths and cluster-centric location do not vary clearly between the two populations. However, the small sample sizes limit the conclusions that can be drawn. For Abell 2199 and TNG50, the number of galaxies in the green valley phases is too small for a meaningful comparison. Abell 2199 contains 7 and 1 galaxies in the two phases, respectively, while TNG50 contains only one barred green valley galaxy.

Our results suggest that the dynamical state of galaxy clusters influences the evolution of barred galaxies. While all clusters show evidence for environmental effects, differences in the behaviour of bar pattern speed, bar strength, and the star-formation--density relation show that these processes do not operate in the same manner across all cluster environments. The comparison between the relaxed TNG50 cluster, the dynamically less active Virgo cluster, and the dynamically active Coma and Abell 2199 clusters suggests that differences in galaxy infall histories, pre-processing, and tidal interactions may contribute to the observed variations in barred galaxy properties. These are consistent with recent studies highlighting the role of the environment in shaping bar evolution \citep{2026A&A...705A.115C, 2026MNRAS.547ag175P}. Although the present sample does not allow a direct measurement of the impact of cluster dynamical state, the observed trends indicate that it is an important factor in shaping bar evolution in galaxy clusters.

\section{Conclusions and summary}
In this work, we perform a comparative study of barred galaxies in the massive cluster of the TNG50 simulation and three nearby galaxy clusters: Coma, Virgo, and Abell 2199. Our final barred galaxy sample consists of 53, 92, 55, and 39 galaxies in TNG50, Coma, Virgo, and Abell 2199, respectively. For these galaxies, we measure several structural parameters, including position angle, inclination, and characteristic radii such as $R_{90}$.

For the observed and simulated clusters, the bar length and bar strength are measured using the Fourier decomposition of the stellar light and stellar mass distributions, respectively. We further investigate the bar pattern speed using SDSS-MaNGA observations of the Coma cluster and previously available measurements for Abell 2199, whereas such measurements are not done for the Virgo cluster because suitable IFU coverage is unavailable for most of the sample galaxies. Information on stellar mass and SFR is available for Coma and Abell 2199 galaxies through the GSWLC-X2 catalogue, whereas similar measurements based on SED are not available for the Virgo sample. Consequently, we used colour-based mass estimates for the sample galaxies in the Virgo cluster. 

The primary motivation of this study is to compare the behaviour of barred galaxies in simulated and observed cluster environments and to investigate how environmental effects influence bar evolution. The main findings of this work are summarised below:

\begin{enumerate}

\item We find that normalised bar lengths are generally larger in the inner regions of the clusters, although their radial trends vary across the simulated and observed clusters. These trends are also evident when considering $R_{\rm bar}$ alone. In the observed clusters, both $R_{\rm bar}$ and $R_{90}$ vary with cluster-centric distance, whereas in TNG50, $R_{90}$ is more strongly affected than $R_{\rm bar}$. TNG50 shows an overall decrease in normalised bar length with increasing cluster-centric distance. Among the observed clusters, Abell 2199 shows weak fluctuations, Virgo exhibits a weak declining trend up to intermediate radii, and Coma shows a comparatively shallow gradient.  The dominant S0 population in the Coma cluster reduces the overall trend in the combined barred sample. The morphology-dependent analysis suggests that ETS galaxies exhibit a stronger decrease in normalised bar lengths with increasing cluster-centric distance than S0 galaxies in both Coma and Abell 2199. These results suggest that environmental processes such as tidal interactions and galaxy encounters may contribute to bar growth in the inner regions of clusters.

\item Bar strength exhibits different radial trends across the clusters. In TNG50, Coma, and Virgo, bar strength shows variations with cluster-centric distance, with stronger bars generally found towards the cluster centres, although the trends are not uniform. In contrast, Abell 2199 shows relatively weak radial variations, with bar strength remaining nearly constant across the explored radial range. These differences suggest that the environmental influence on bar strength varies among clusters, rather than following a single systematic trend with cluster-centric distance.

\item The bar pattern speed analysis indicates that shorter bars generally have larger pattern speeds, while longer bars exhibit lower pattern speeds in both Coma and TNG50. This behaviour is consistent with secular bar evolution, where bars grow in size while gradually losing angular momentum. However, no strong correlation is observed between pattern speed and cluster-centric distance within the present sample of the Coma cluster; perhaps morphology plays an important role.

\item The star-formation--density relation for the full cluster sample shows that the relaxed TNG50 cluster is dominated by quenched galaxies, while the Coma cluster exhibits a transition between star-forming and quenched populations near $\sim 0.5\,R_{\rm vir}$. A similar transition radius was previously reported for Abell 2199, suggesting the presence of a characteristic environmental scale associated with galaxy transformation in dynamically evolving clusters.

\item Quenched barred galaxies generally host larger bar lengths than star-forming barred galaxies in Coma and Abell 2199. Since quenched galaxies preferentially reside toward the inner cluster regions, this result may indicate that environmental interactions and secular bar evolution jointly contribute to bar growth and galaxy quenching.

\end{enumerate}

The comparison between the relaxed TNG50 cluster, the dynamically less active Virgo cluster, and the dynamically active Coma and Abell 2199 clusters suggests that cluster dynamical state plays a role in the evolution of barred galaxies. This is particularly evident in the behaviour of the star-formation--density relation, and to a lesser extent bar strength, which show differences between the relaxed and dynamically active cluster environments. Several of the observed environmental trends are reproduced in cosmological simulations, although differences remain owing to the varying dynamical states and evolutionary histories of the clusters.

Our results indicate that the environmental dependence of bar evolution is closely linked to both cluster dynamical state and galaxy morphology, with barred ETS galaxies exhibiting clearer environmental trends than barred S0 galaxies. Future studies using larger IFU samples and higher-resolution simulations across a wider redshift range will help determine whether these differences between barred ETS and S0 galaxies persist across clusters with different dynamical states. Such studies will help further constrain how cluster environment, dynamical state, and galaxy morphology shape the evolution of barred galaxies.

%%%%%%%%%%%%%%%%%%%%%%%%%%%%%%%%%%%%%%%%%%%%%%%%%%%%%%%%%%%%%%
\begin{acknowledgements}
We thank the anonymous referee for the thoughtful review, which has improved the clarity of this work. MD and SB acknowledge the support of the Science and Engineering Research Board (SERB) Core Research Grant CRG/2022/004531 and the Department of Science and Technology (DST) grant DST/WIDUSHIA/PM/2023/25(G) for this research. EL{\L} was supported by the National Science Centre of Poland with grant 2025/57/B/ST9/00321. Funding for the Sloan Digital Sky Survey IV has been provided by the Alfred P. Sloan Foundation, the U.S. Department of Energy Office of Science, and the Participating Institutions. SDSS-IV acknowledges support and resources from the Center for High-Performance Computing at the University of Utah. The SDSS web site is www.sdss.org. SDSS-IV is managed by the Astrophysical Research Consortium for the Participating Institutions of the SDSS Collaboration including the Brazilian Participation Group, the Carnegie Institution for Science, Carnegie Mellon University, the Chilean Participation Group, the French Participation Group, Harvard-Smithsonian Center for Astrophysics, Instituto de Astrof\'isica de Canarias, The Johns Hopkins University, Kavli Institute for the Physics and Mathematics of the Universe (IPMU) / University of Tokyo, Lawrence Berkeley National Laboratory, Leibniz Institut f\"ur Astrophysik Potsdam (AIP), Max-Planck-Institut f\"ur Astronomie (MPIA Heidelberg), Max-Planck-Institut f\"ur Astrophysik (MPA Garching), Max-Planck-Institut f\"ur Extraterrestrische Physik (MPE), National Astronomical Observatories of China, New Mexico State University, New York University, University of Notre Dame, Observat\'ario Nacional / MCTI, The Ohio State University, Pennsylvania State University, Shanghai Astronomical Observatory, United Kingdom Participation Group, Universidad Nacional Aut\'onoma de M\'exico, University of Arizona, University of Colorado Boulder, University of Oxford, University of Portsmouth, University of Utah, University of Virginia, University of Washington, University of Wisconsin, Vanderbilt University, and Yale University. The Legacy Surveys consist of three individual and complementary projects: the Dark Energy Camera Legacy Survey (DECaLS; Proposal ID 2014B-0404; PIs: David Schlegel and Arjun Dey), the Beijing-Arizona Sky Survey (BASS; NOAO Prop. ID 2015A-0801; PIs: Zhou Xu and Xiaohui Fan), and the Mayall z-band Legacy Survey (MzLS; Prop. ID 2016A-0453; PI: Arjun Dey). DECaLS, BASS and MzLS together include data obtained, respectively, at the Blanco telescope, Cerro Tololo Inter-American Observatory, NSF’s NOIRLab; the Bok telescope, Steward Observatory, University of Arizona; and the Mayall telescope, Kitt Peak National Observatory, NOIRLab. Pipeline processing and analyses of the data were supported by NOIRLab and the Lawrence Berkeley National Laboratory (LBNL). The Legacy Surveys project is honored to be permitted to conduct astronomical research on Iolkam Du’ag (Kitt Peak), a mountain with particular significance to the Tohono O’odham Nation. This research has made use of NASA's Astrophysics Data System (ADS), SIMBAD database and the NASA/IPAC Extragalactic Database (NED).
\end{acknowledgements}

\bibliographystyle{bibtex/aa} % style aa.bst
\bibliography{bibtex/clusters} % your references Yourfile.bib

%%%%%%%%%%%%%%%%%%%%%%%%%%%%%%%%%%%%%%%%%%%%%%%%%%%%%%%%%%%%%%%
\begin{appendix}
\onecolumn

\section{Additional figures} \label{app:b}

\begin{figure*}[htb!]
    \begin{subfigure}[b]{0.49\textwidth}
        \includegraphics[width=\textwidth]{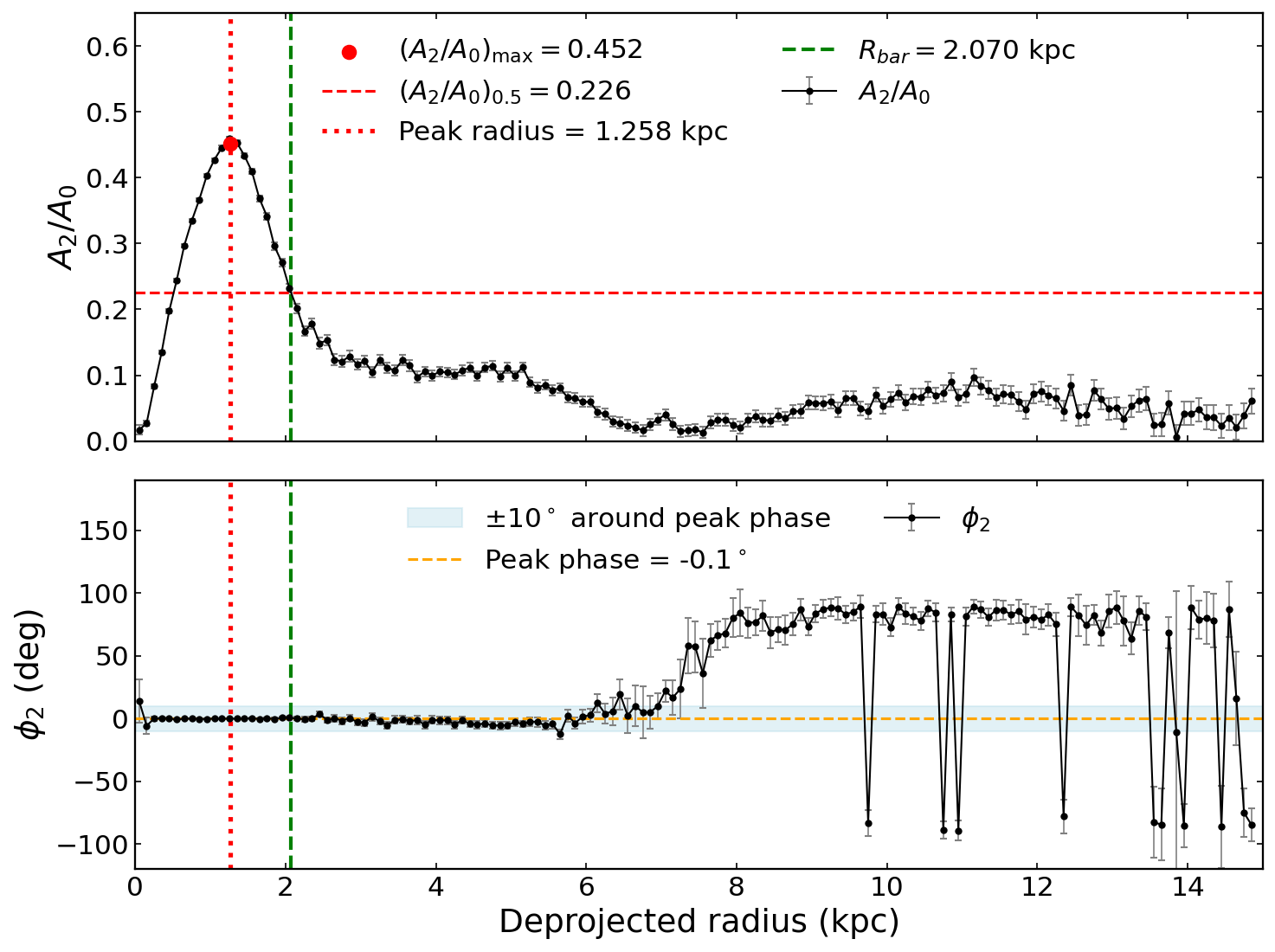}
    \end{subfigure}
    \begin{subfigure}[b]{0.49\textwidth}
        \includegraphics[width=\textwidth]{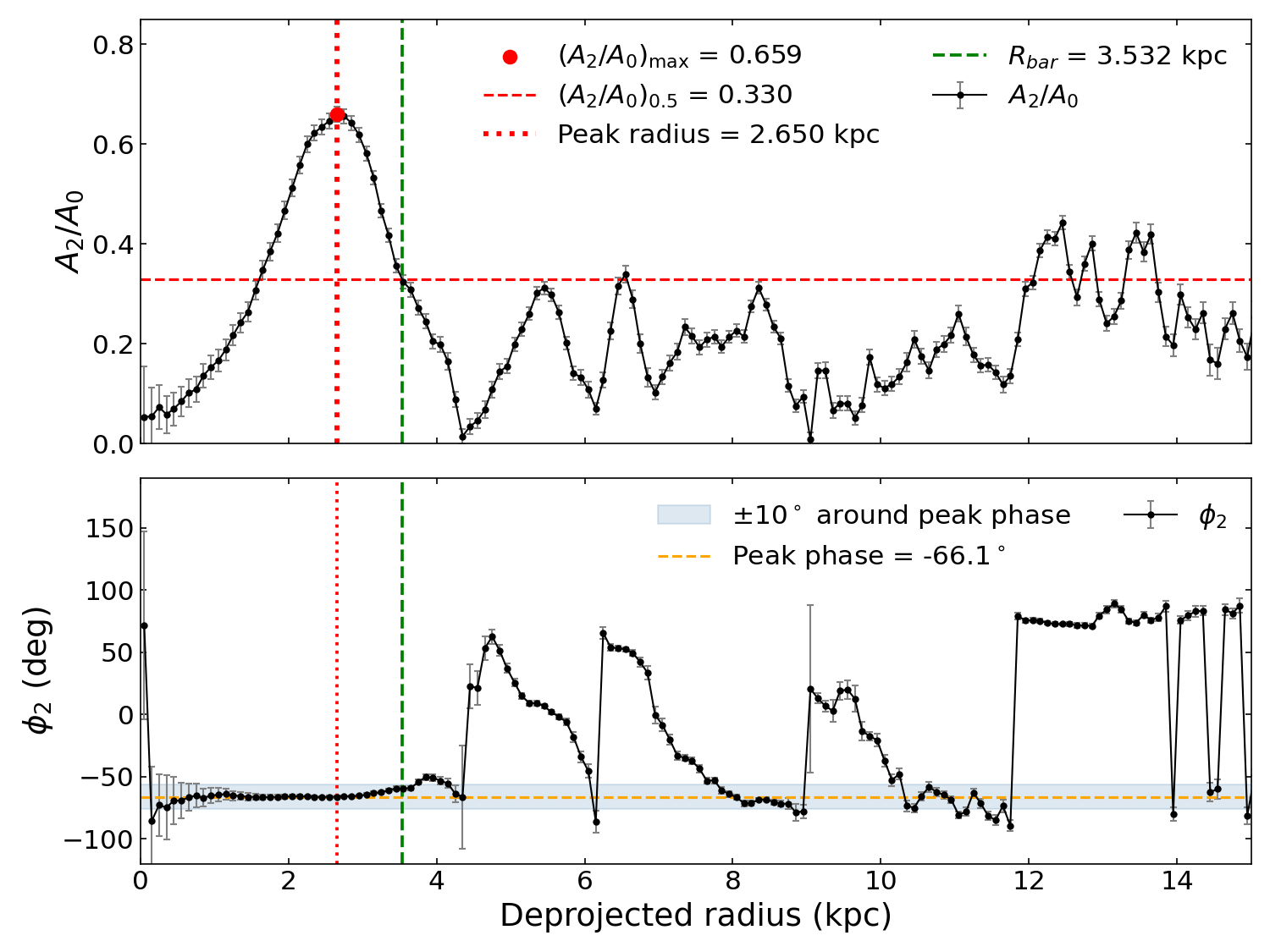}
    \end{subfigure}
    \caption{Example plot of the Fourier decomposition method used to measure bar length ($R_{\rm bar}$) in TNG50 (left) and Virgo (right). The upper panel shows the radial profile of the relative $m=2$ Fourier amplitude, $A_2/A_0$, with the maximum amplitude and 50\% of the maximum level indicated. The lower panel shows the corresponding phase angle, $\phi_2$, as a function of deprojected radius. The example galaxy from TNG50 has ID 3, while the Virgo cluster galaxy has RA = 187.5093$^\circ$ and Dec = $+$13.6362$^\circ$ (J2000).}
    \label{fig:example}
\end{figure*}

\begin{figure*}[htb!]
     \sidecaption
     \centering
    \includegraphics[width=0.5\textwidth]{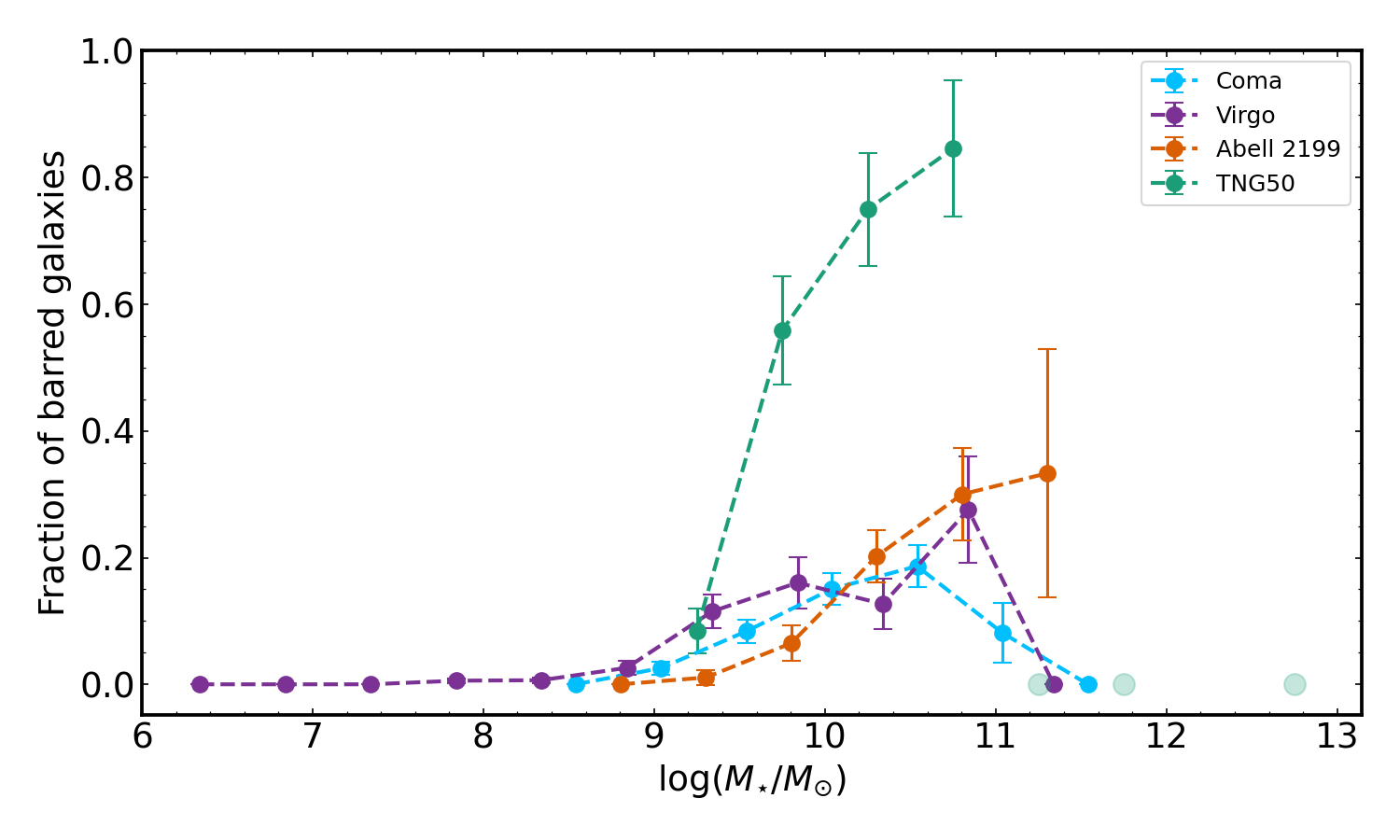}
     \caption{Distribution of the fraction of barred galaxies with different stellar mass bins in TNG50 (teal), Coma cluster (skyblue), Virgo cluster (purple), and Abell 2199 (orange). The fractions are measured using a bin width of 0.5 dex in stellar mass (M$_{\odot}$). The numbers in each mass bin show the ratio of barred galaxies to the total number of galaxies. The ratios are TNG50: 5/59, 19/34, 18/24, 11/13, 0/1, 0/1, 0/0, 0/1; Coma: 0/59, 6/234, 19/227, 28/186, 25/134, 3/37, 0/4; Virgo: 0/28, 0/115, 0/269, 2/350, 2/308, 5/192, 16/139, 13/81, 9/71, 8/29, 0/7; Abell 2199: 0/15, 1/94, 5/81, 18/89, 12/40, 2/6. Error bars represent the 1$\sigma$ uncertainties estimated using the bootstrap method. Faded big points (in the corresponding colour) mark the bins where the total number of galaxies is less than 3.}
    \label{fig:bar_fraction_with logmass}
\end{figure*}

\begin{figure*}[htb!]
     \centering
     \begin{subfigure}[b]{0.33\textwidth}
         \centering
         \includegraphics[width=\textwidth]{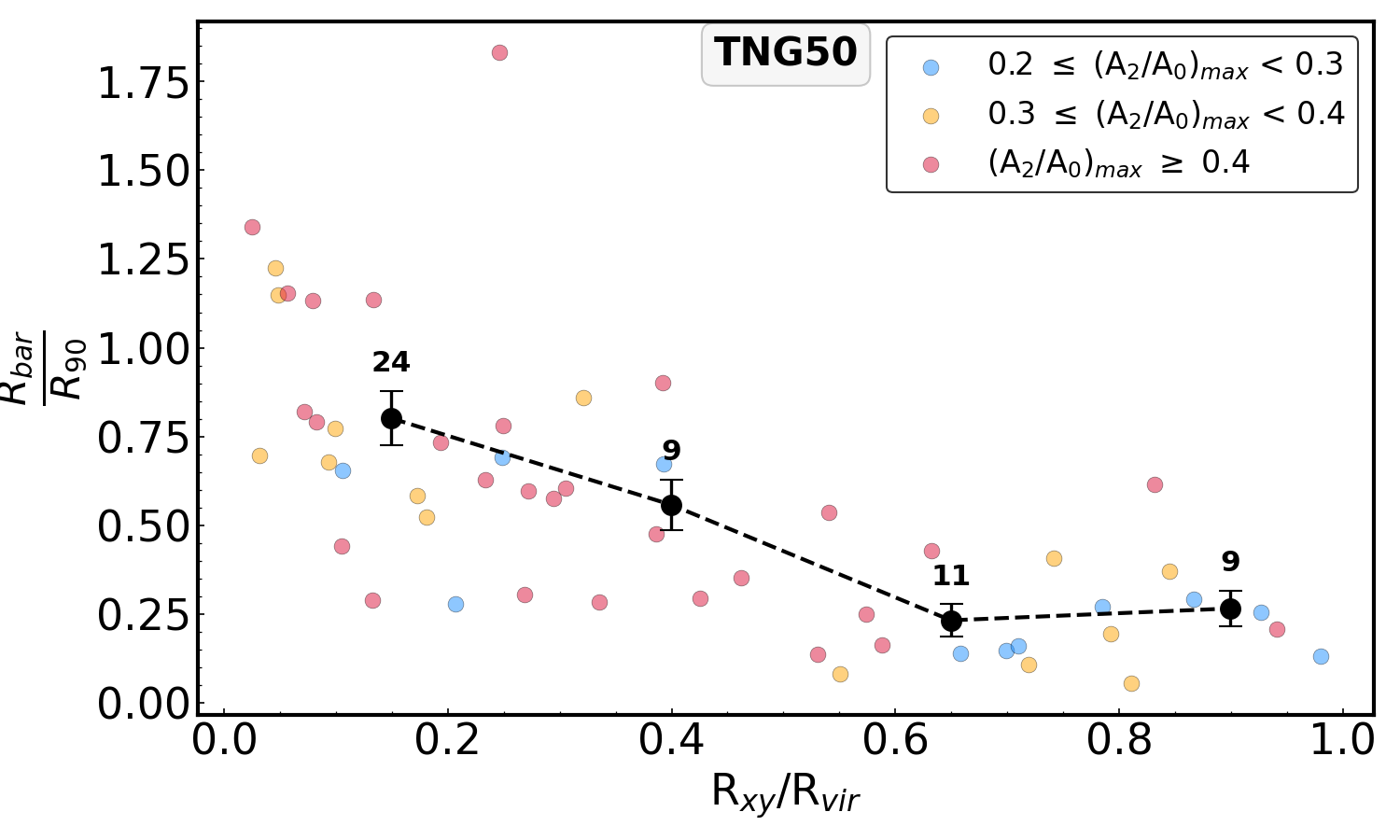}
     \end{subfigure}
     \begin{subfigure}[b]{0.33\textwidth}
         \centering
         \includegraphics[width=\textwidth]{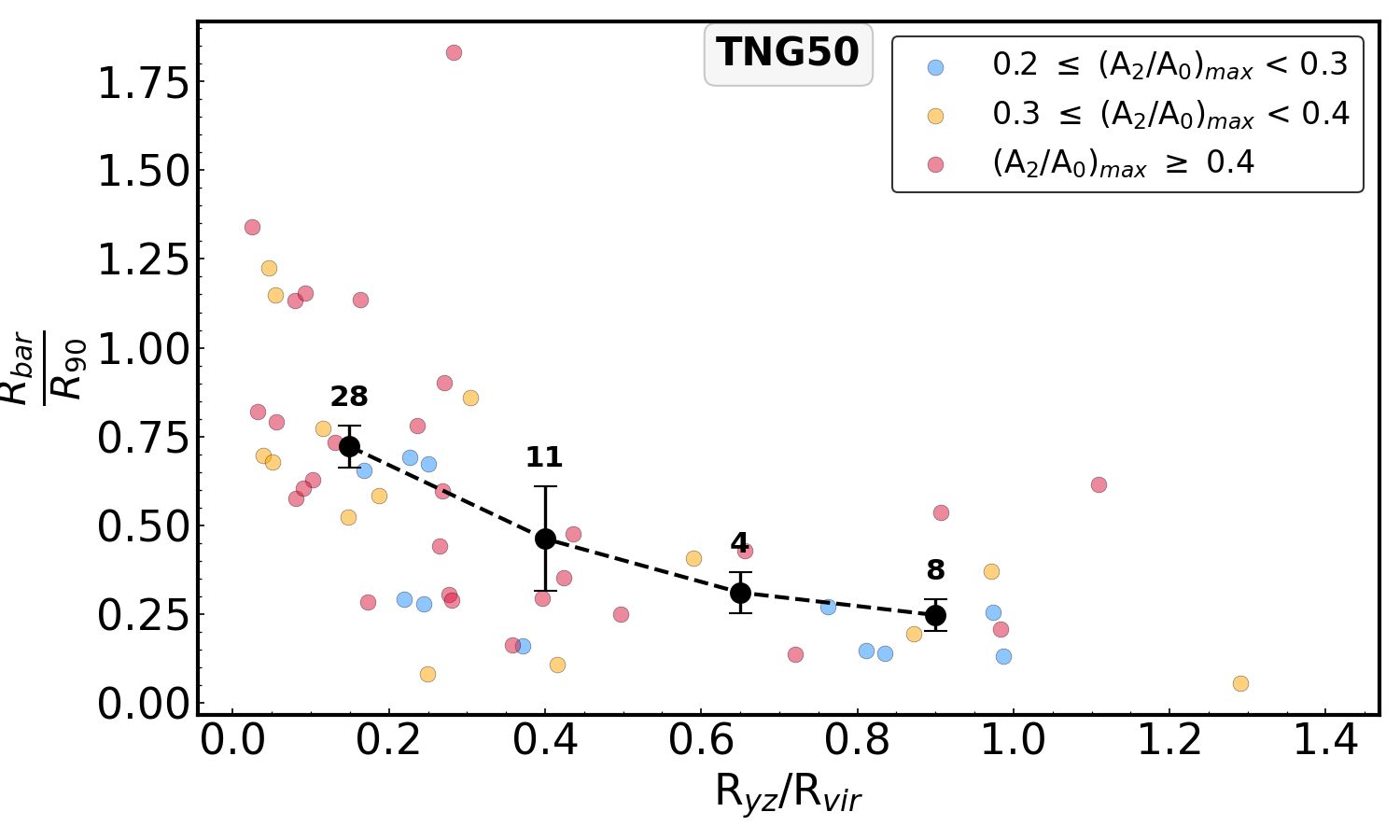}
     \end{subfigure} 
      \begin{subfigure}[b]{0.33\textwidth}
         \centering
         \includegraphics[width=\textwidth]{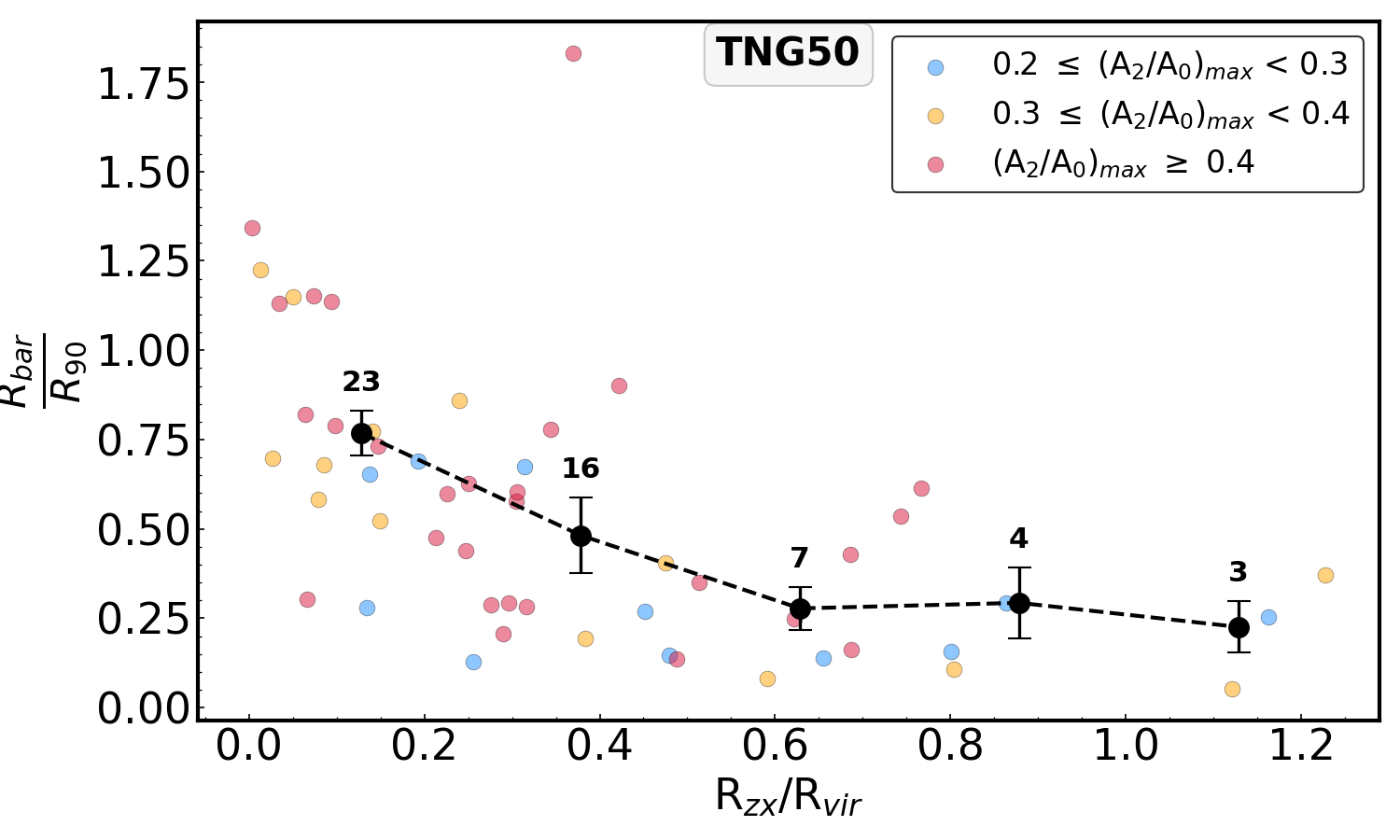}
     \end{subfigure}
     \caption{Distribution of bar length normalised by $R_{90}$ as a function of projected cluster-centric distance for different projection planes: $xy$ (left), $yz$ (middle), and $zx$ (right), for the simulated cluster. The colours of the individual galaxy data points indicate different bar strength ranges: $0.2 \leq (A_2/A_0)_{\rm max} < 0.3$ (blue), $0.3 \leq (A_2/A_0)_{\rm max} < 0.4$ (orange), and $(A_2/A_0)_{\rm max} \geq 0.4$ (red). The dashed line with data points shows the mean trend across the radial bins. The number of galaxies in each bin is marked near the corresponding data point. Error bars represent the 1$\sigma$ uncertainties estimated using the bootstrap method. Bins with fewer than 3 galaxies are not included.}
    \label{fig:proj_normalized_bar_with_r90}
\end{figure*}

\begin{figure*}[htb!]
     \centering
     \begin{subfigure}[b]{0.245\textwidth}
         \centering
         \includegraphics[width=\textwidth]{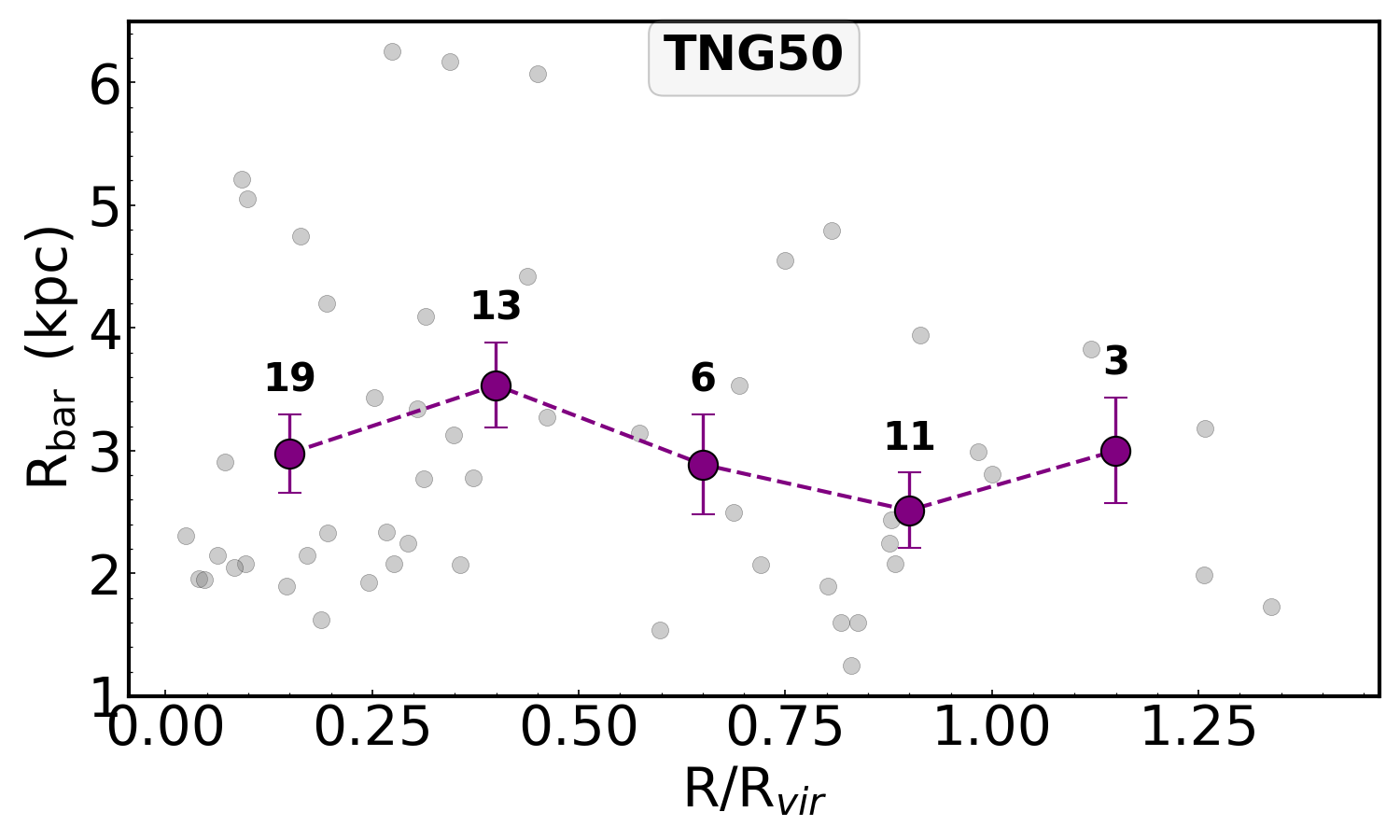}
     \end{subfigure}
     \begin{subfigure}[b]{0.245\textwidth}
         \centering
         \includegraphics[width=\textwidth]{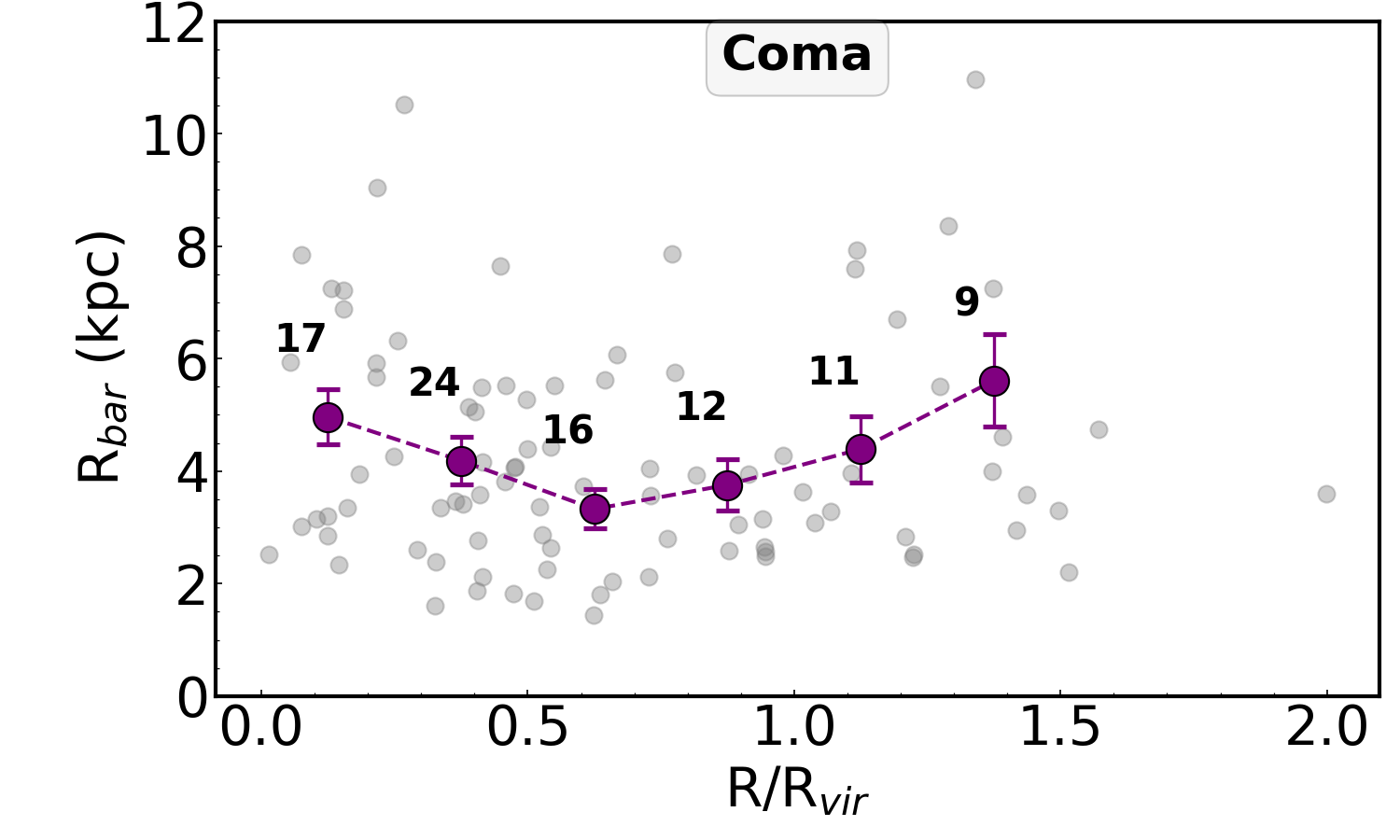}
     \end{subfigure} 
      \begin{subfigure}[b]{0.245\textwidth}
         \centering
         \includegraphics[width=\textwidth]{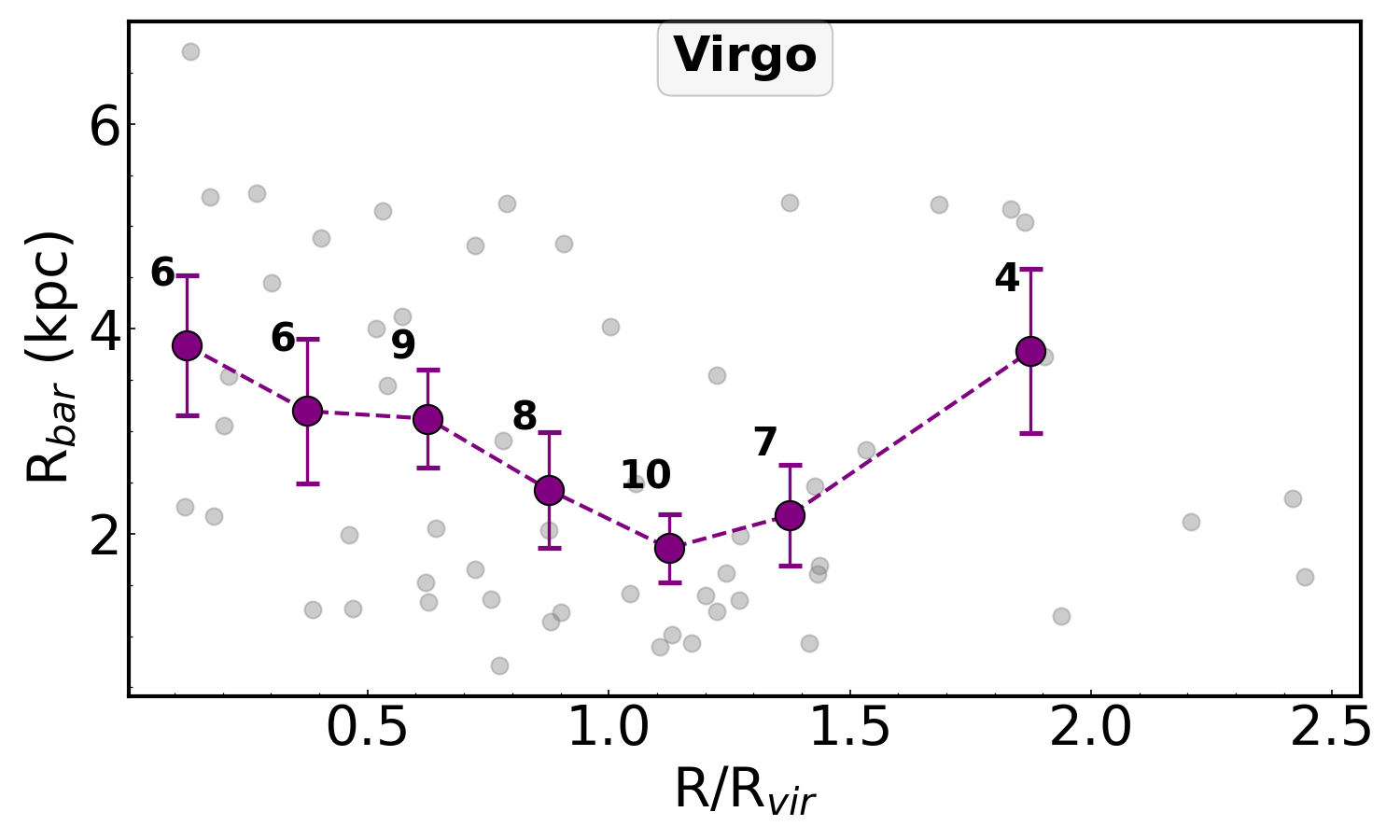}
     \end{subfigure}
     \begin{subfigure}[b]{0.245\textwidth}
         \centering
         \includegraphics[width=\textwidth]{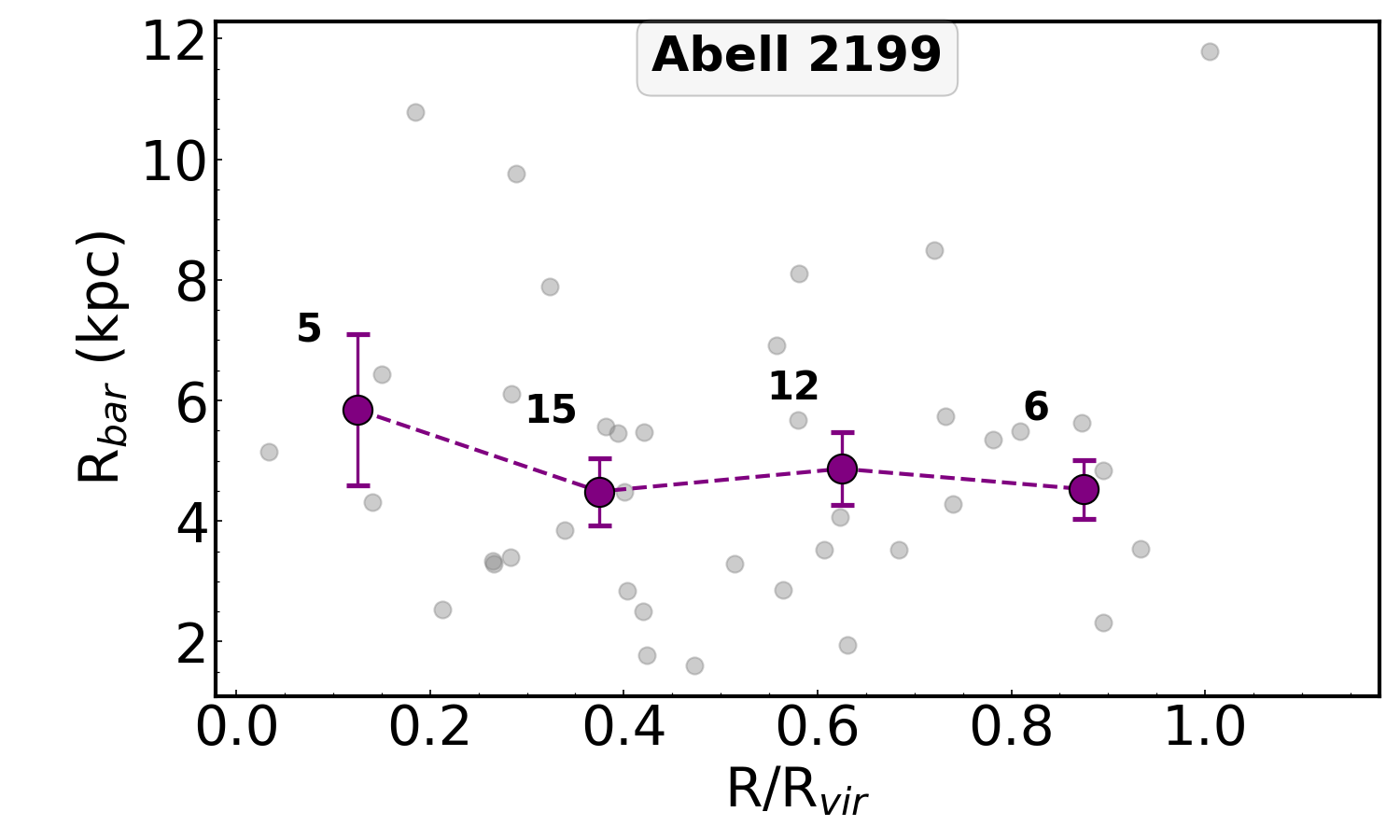}
     \end{subfigure}\\[1ex]
     \begin{subfigure}[b]{0.245\textwidth}
         \centering
         \includegraphics[width=\textwidth]{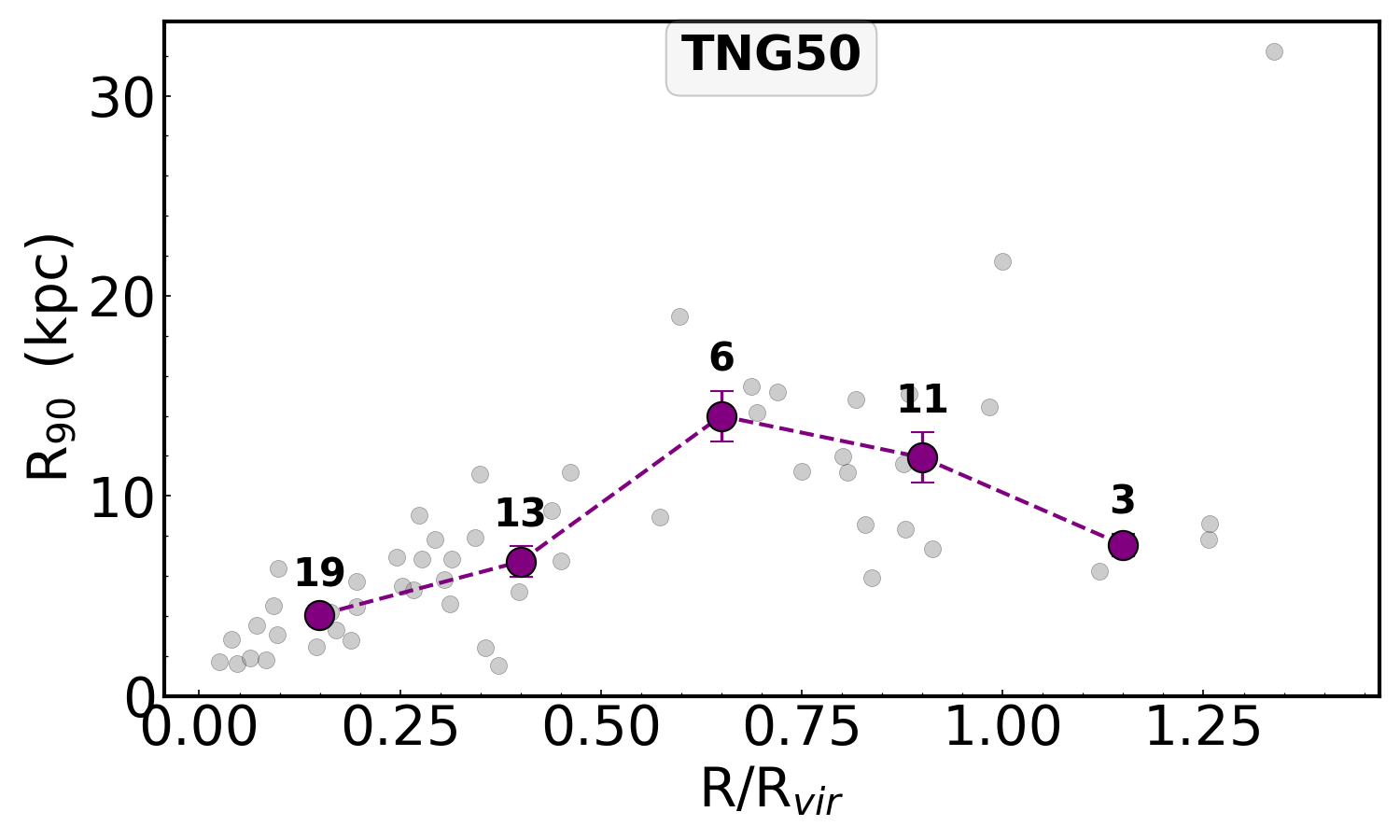}
     \end{subfigure}
     \begin{subfigure}[b]{0.245\textwidth}
         \centering
         \includegraphics[width=\textwidth]{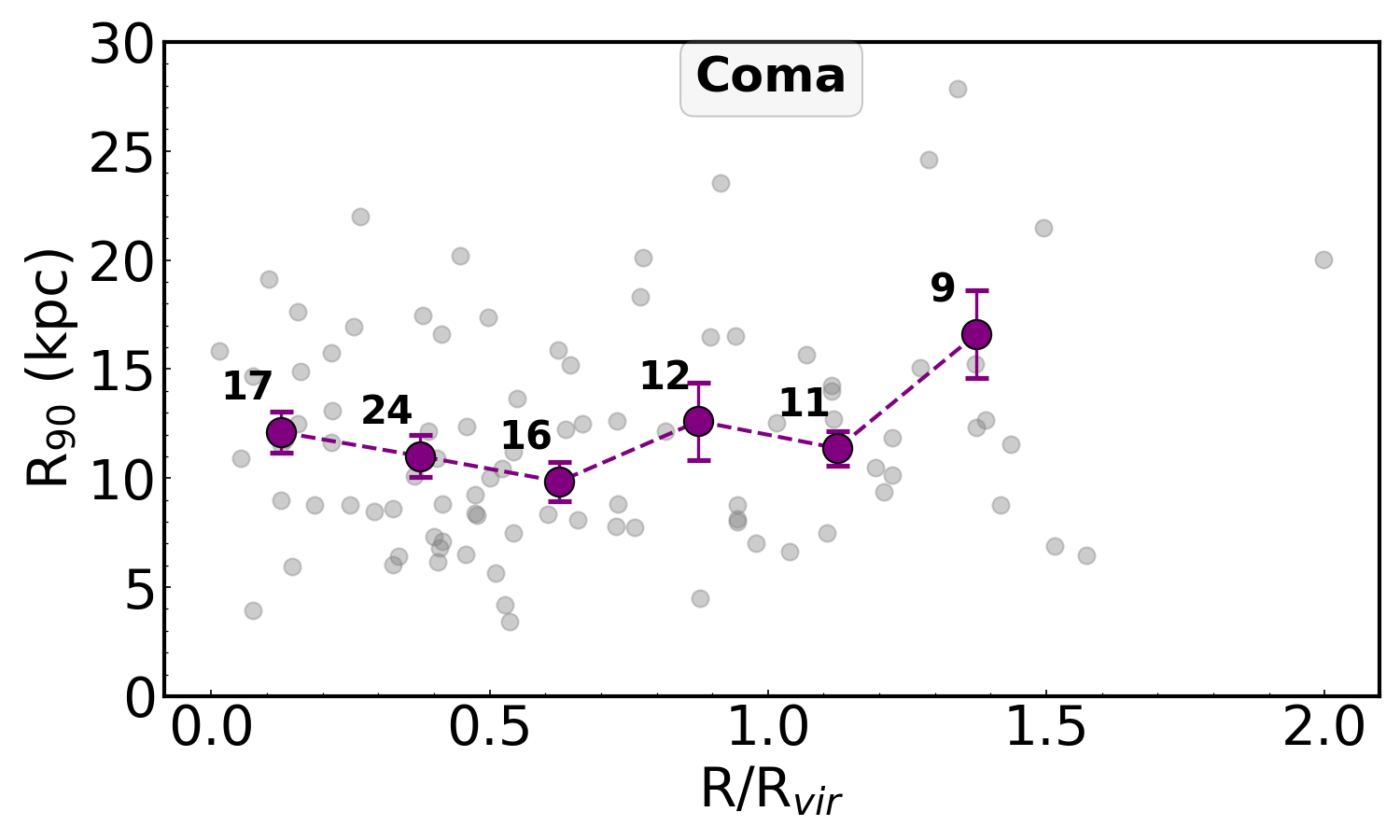}
     \end{subfigure} 
      \begin{subfigure}[b]{0.245\textwidth}
         \centering
         \includegraphics[width=\textwidth]{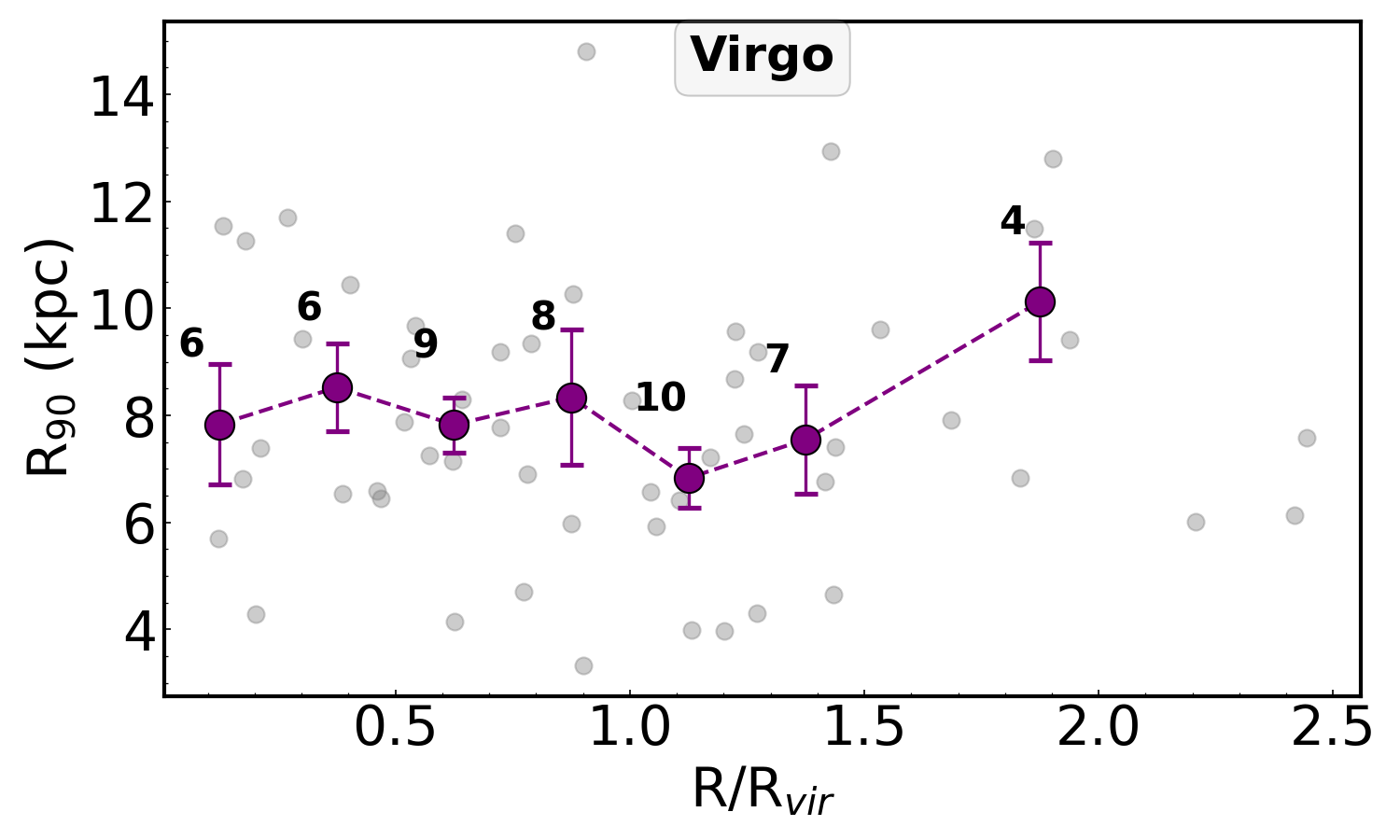}
     \end{subfigure}
     \begin{subfigure}[b]{0.245\textwidth}
         \centering
         \includegraphics[width=\textwidth]{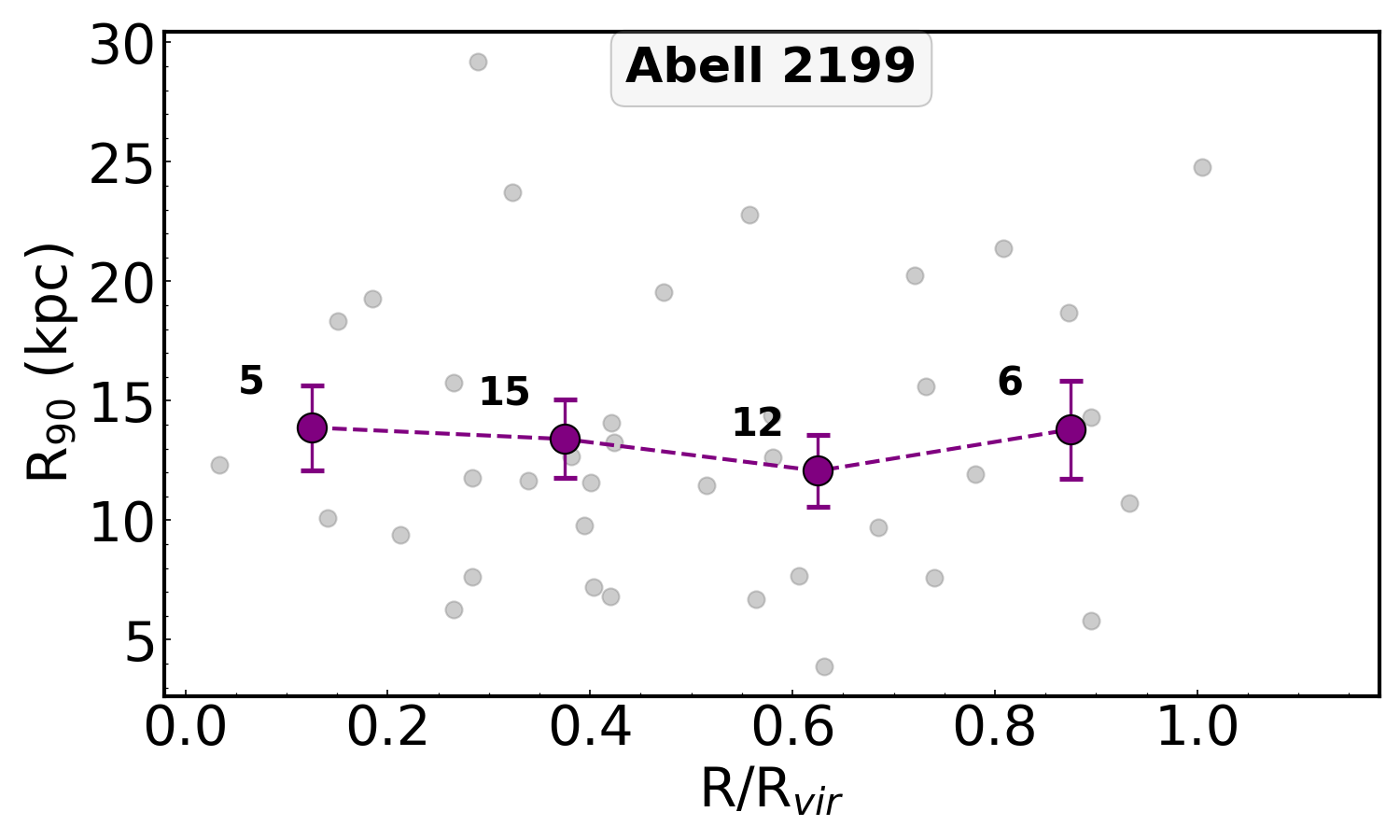}
     \end{subfigure}
     \caption{Cluster-centric distributions of the $R_{\rm bar}$ (top panels) and $R_{90}$ (bottom panels) for the TNG50, Coma, Virgo, and Abell~2199. The number of galaxies in each bin is marked near the corresponding data point. The dashed line with data points shows the mean trend across the radial bins. Error bars represent the 1$\sigma$ uncertainties estimated using the bootstrap method. Bins with fewer than 3 galaxies are not included.}
    \label{fig:r_bar_with_r90}
\end{figure*}

% \begin{figure*}[htb!]
%      \centering
%      \begin{subfigure}[b]{0.48\textwidth}
%          \centering
%          \includegraphics[width=\textwidth]{Simulations/bar_strength.png}
%      \end{subfigure}
%      \begin{subfigure}[b]{0.48\textwidth}
%          \centering
%          \includegraphics[width=\textwidth]{coma/bar_strength.png}
%      \end{subfigure} \\[1ex]
%       \begin{subfigure}[b]{0.48\textwidth}
%          \centering
%          \includegraphics[width=\textwidth]{Virgo/bar_strength.png}
%      \end{subfigure}
%      \begin{subfigure}[b]{0.48\textwidth}
%          \centering
%          \includegraphics[width=\textwidth]{Abell_2199/bar_strength.png}
%      \end{subfigure}
%      \caption{Distribution of bar strength with cluster-centric distance in the TNG50 cluster (top left), Coma cluster (top right), Virgo cluster (bottom left), and Abell 2199 (bottom right). The number of galaxies in each bin is marked near the corresponding data point. The dashed line with data points shows the mean trend in bar strength across the radial bins. Error bars represent the 1$\sigma$ uncertainties estimated using the bootstrap method. Bins with fewer than 3 galaxies are not included.}
%     \label{fig:bar_strength}
% \end{figure*}

\begin{figure*}[htb!]
     \centering
     \begin{subfigure}[b]{0.245\textwidth}
         \centering
         \includegraphics[width=\textwidth]{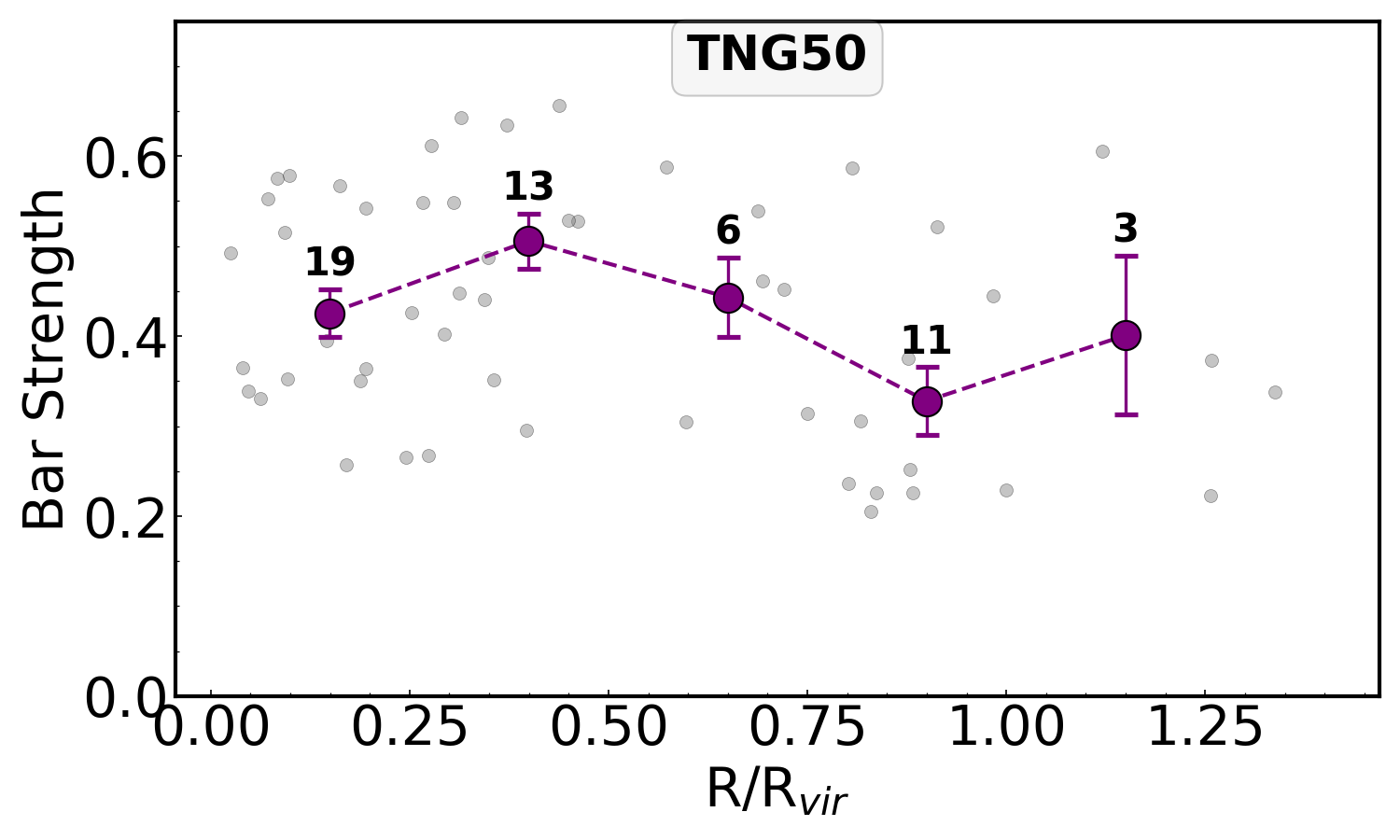}
     \end{subfigure}
     \begin{subfigure}[b]{0.245\textwidth}
         \centering
         \includegraphics[width=\textwidth]{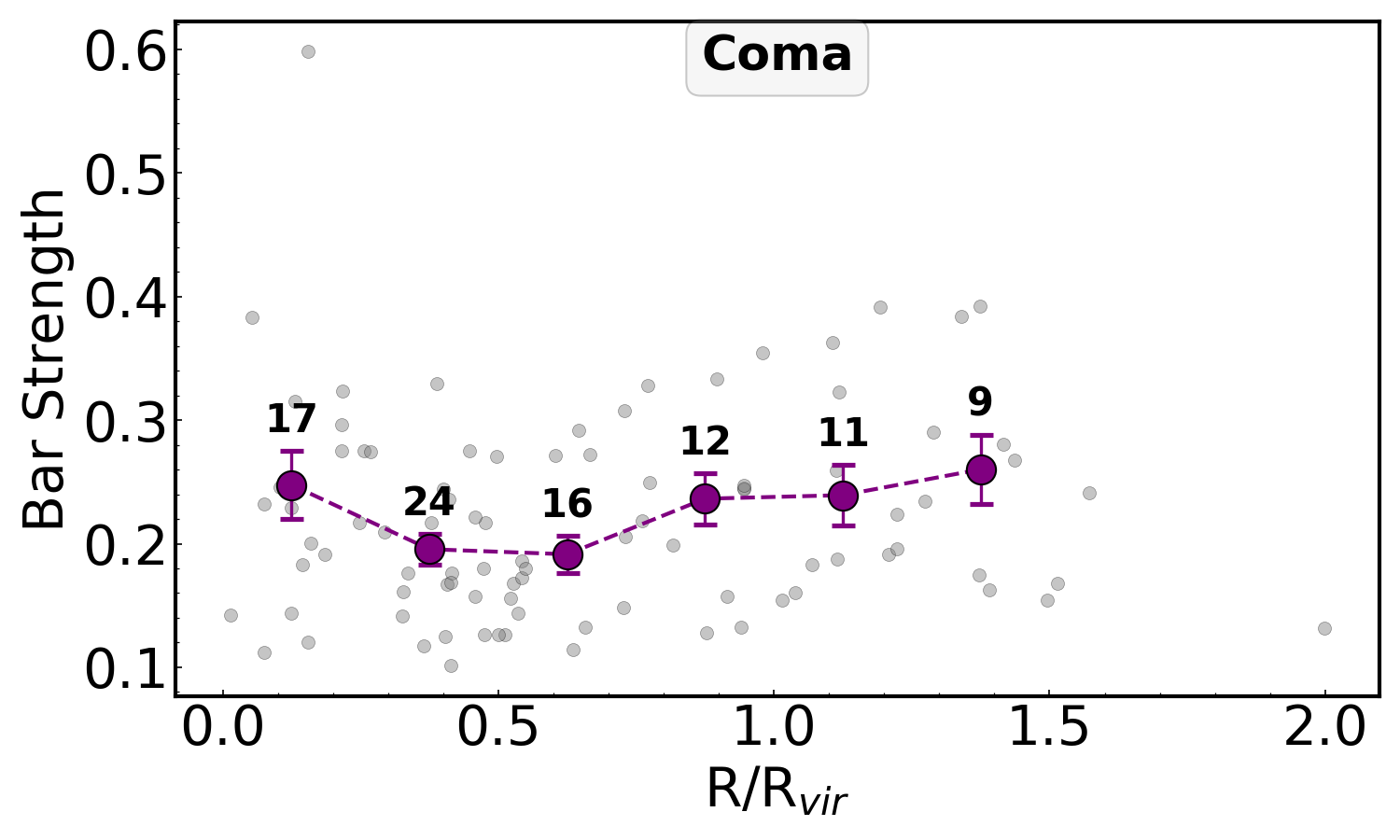}
     \end{subfigure}
      \begin{subfigure}[b]{0.245\textwidth}
         \centering
         \includegraphics[width=\textwidth]{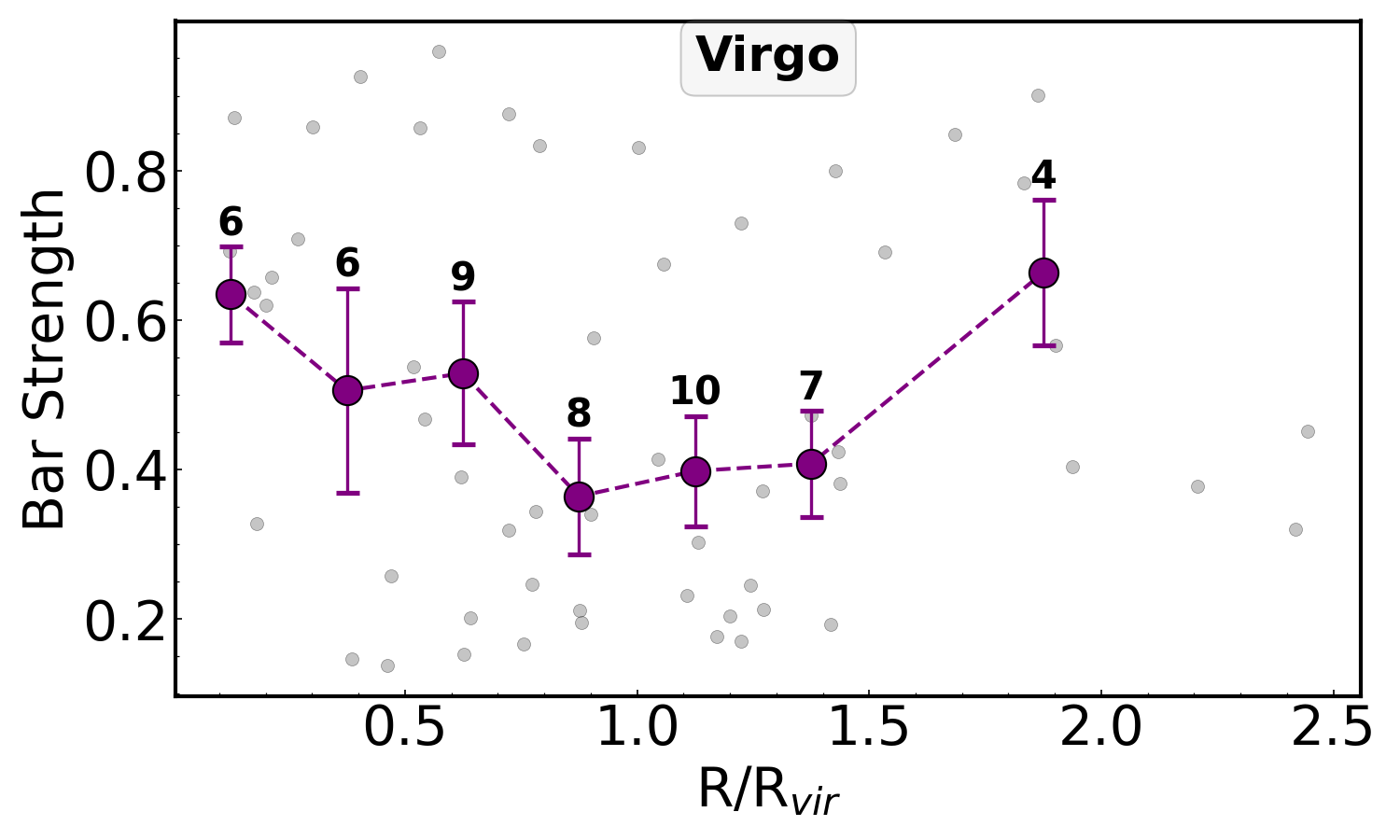}
     \end{subfigure}
     \begin{subfigure}[b]{0.245\textwidth}
         \centering
         \includegraphics[width=\textwidth]{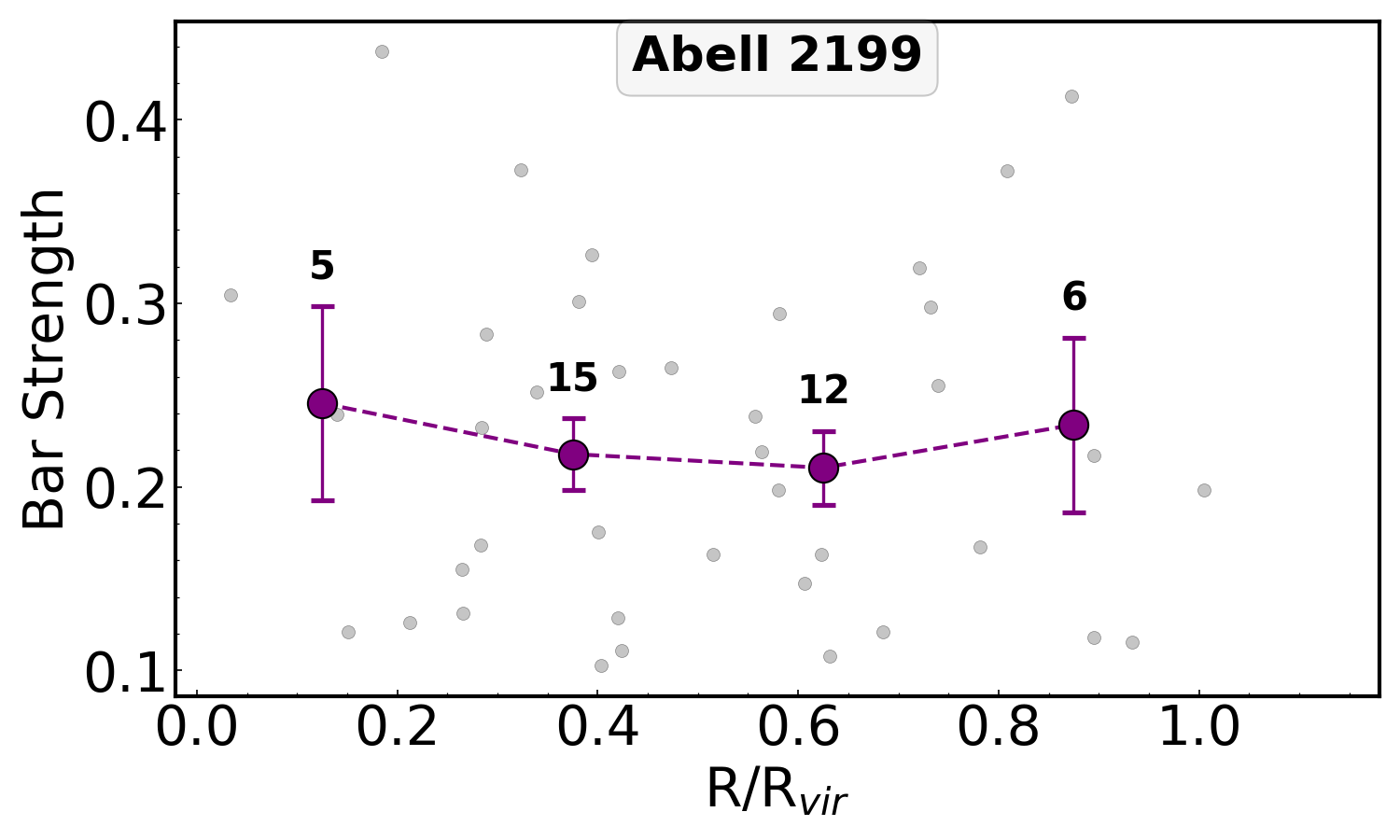}
     \end{subfigure}
     \caption{Distribution of bar strength with cluster-centric distance in the TNG50, Coma, Virgo, and Abell 2199, shown from left to right. The number of galaxies in each bin is marked near the corresponding data point. The dashed line with data points shows the mean trend in bar strength across the radial bins. Error bars represent the 1$\sigma$ uncertainties estimated using the bootstrap method. Bins with fewer than 3 galaxies are not included.}
    \label{fig:bar_strength}
\end{figure*}

\begin{figure*}[htb!]
     \centering
     \begin{subfigure}[b]{0.33\textwidth}
         \centering
         \includegraphics[width=\textwidth]{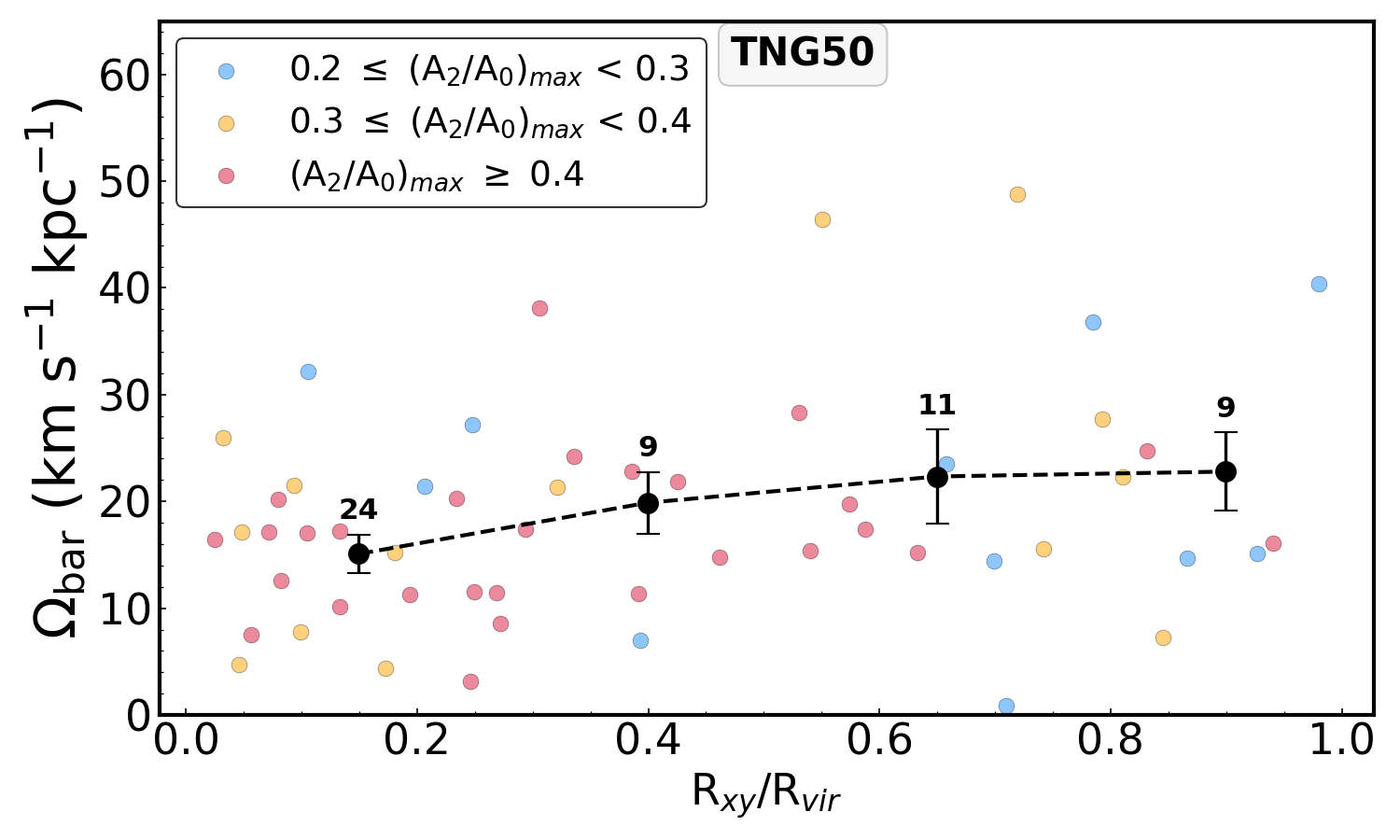}
     \end{subfigure}
     \begin{subfigure}[b]{0.33\textwidth}
         \centering
         \includegraphics[width=\textwidth]{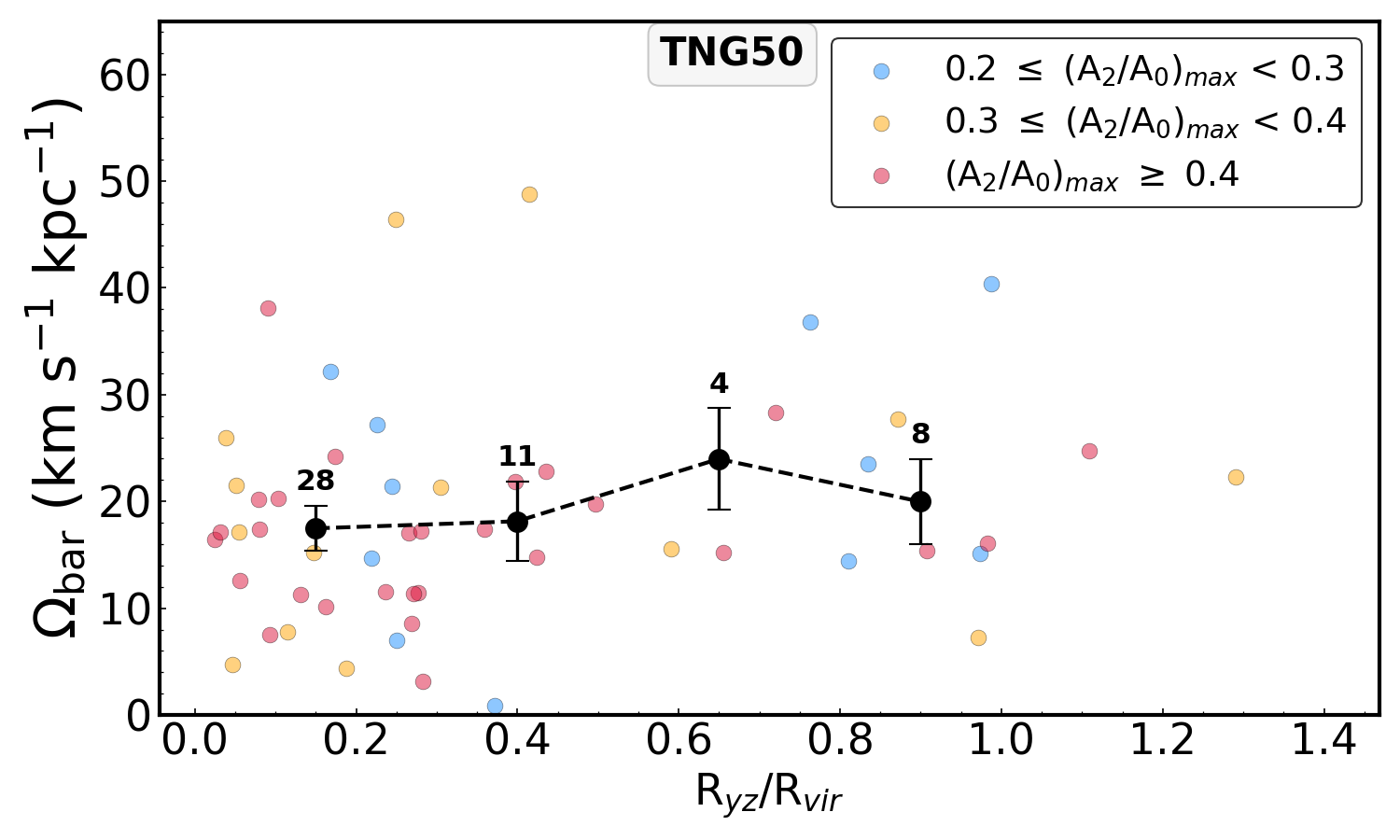}
     \end{subfigure} 
      \begin{subfigure}[b]{0.33\textwidth}
         \centering
         \includegraphics[width=\textwidth]{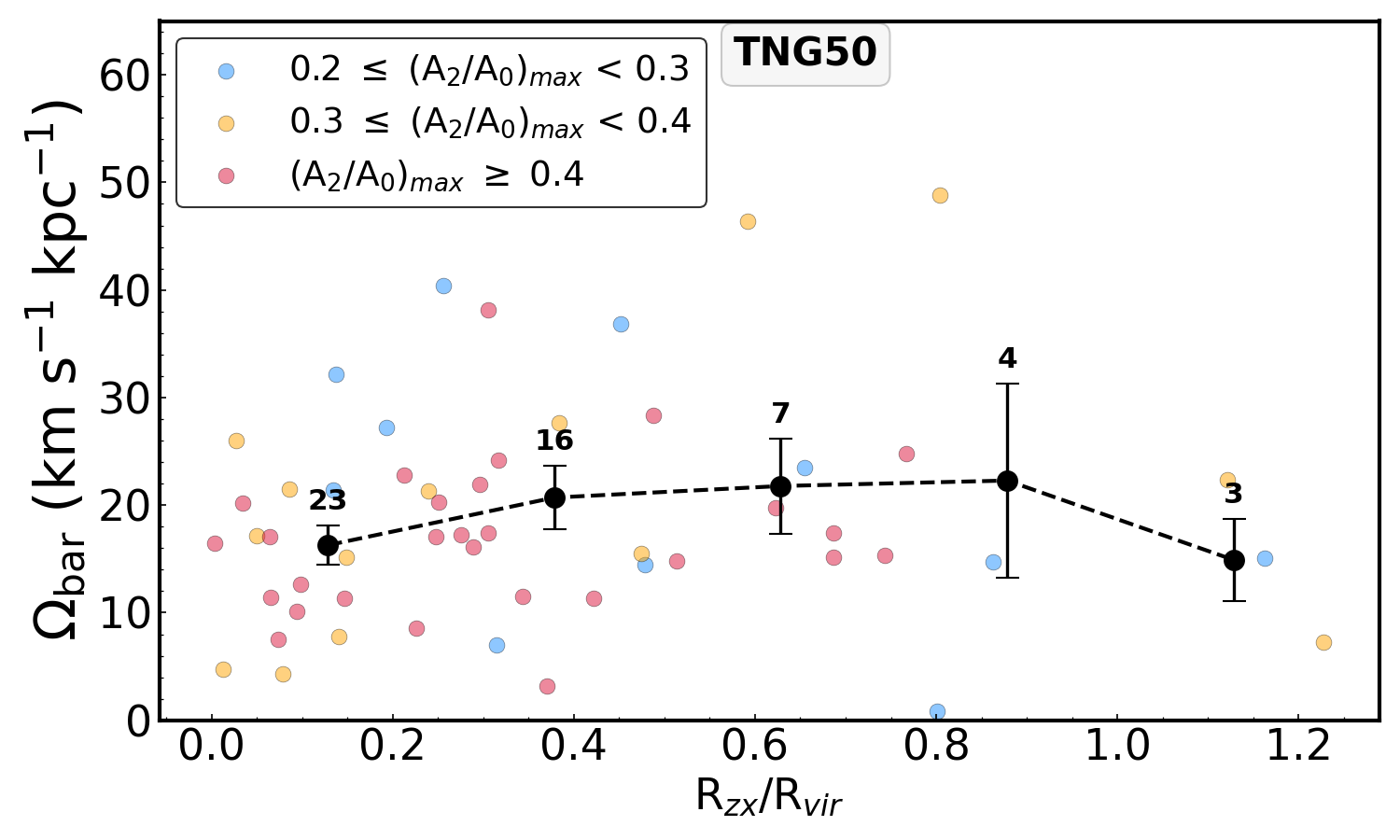}
     \end{subfigure}
     \caption{Distribution of bar pattern speed as a function of projected cluster-centric distance for different projection planes: $xy$ (left), $yz$ (middle), and $zx$ (right). The colours of the individual galaxy data points indicate different bar strength ranges: $0.2 \leq (A_2/A_0)_{\rm max} < 0.3$ (blue), $0.3 \leq (A_2/A_0)_{\rm max} < 0.4$ (orange), and $(A_2/A_0)_{\rm max} \geq 0.4$ (red). The number of galaxies in each bin is marked near the corresponding data point. The dashed line with data points shows the mean trend across the radial bins. Error bars represent the 1$\sigma$ uncertainties estimated using the bootstrap method. Bins with fewer than 3 galaxies are not included.}
    \label{fig:proj_ps}
\end{figure*}

\begin{figure*}[htb!]
     \centering
     \begin{subfigure}[b]{0.48\textwidth}
         \centering
         \includegraphics[width=\textwidth]{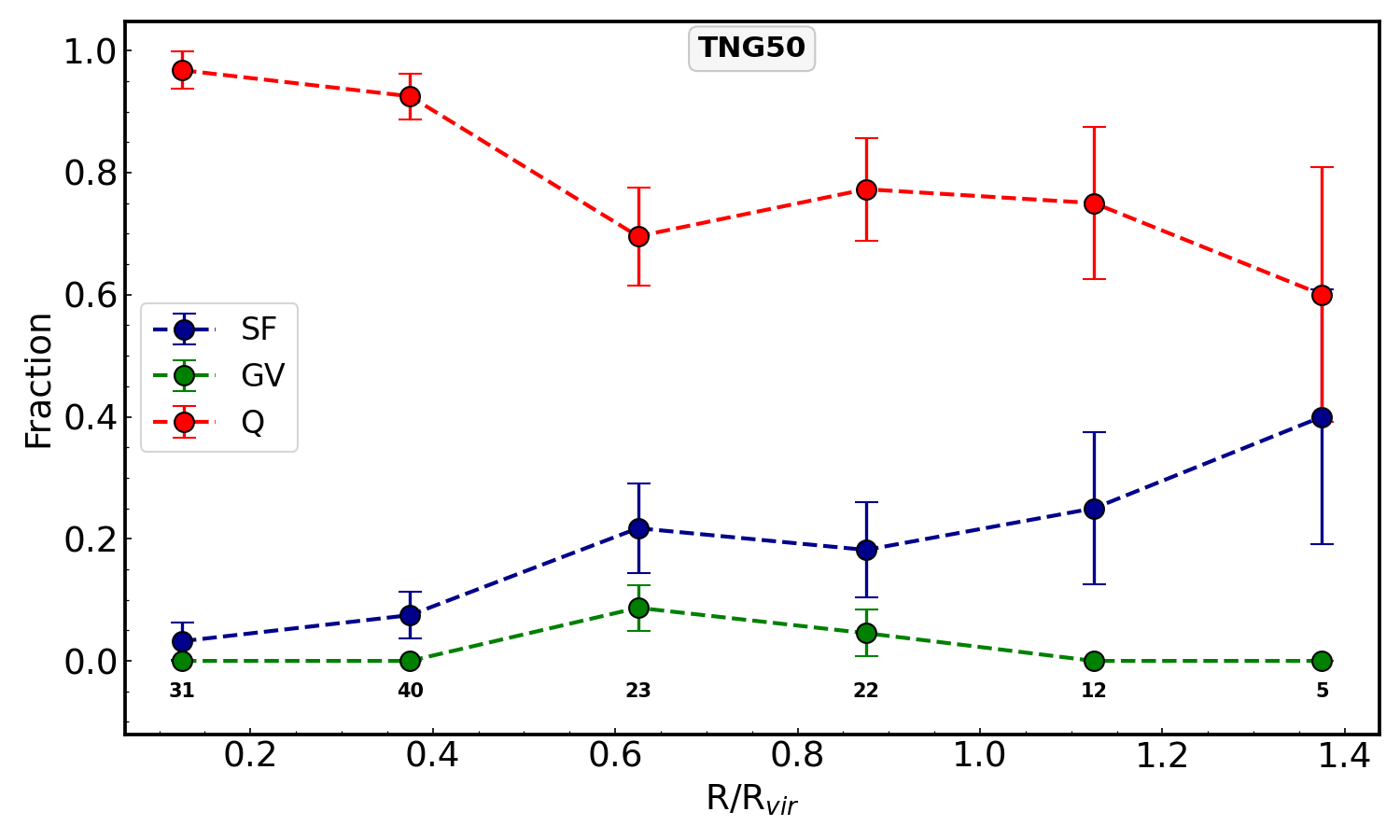}
     \end{subfigure}
     \begin{subfigure}[b]{0.48\textwidth}
         \centering
         \includegraphics[width=\textwidth]{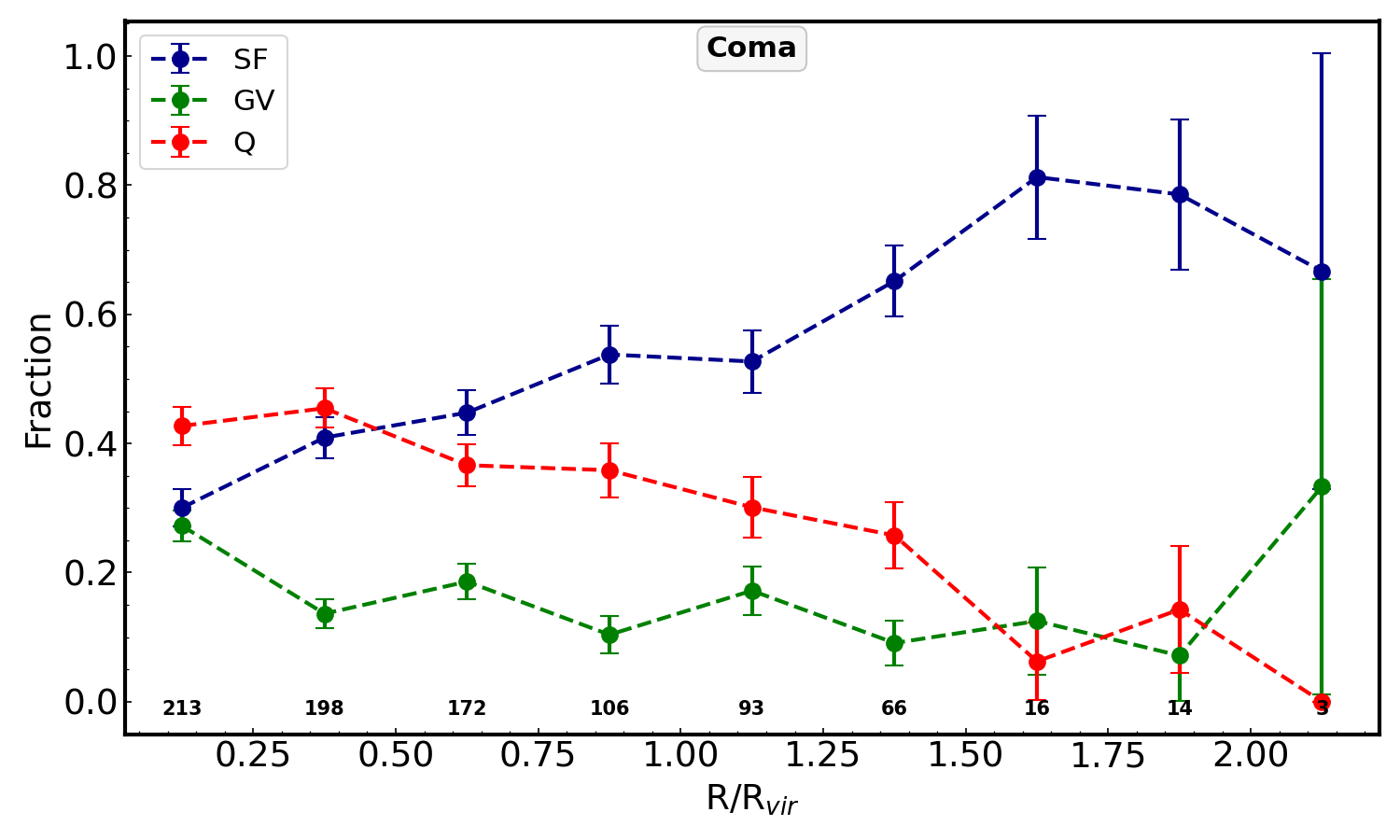}
     \end{subfigure}
     \caption{Cluster-centric trends for the TNG50 (left), and Coma cluster (right), with fraction of star-forming (SF; blue), green-valley (GV; green), and quenched (Q; red) galaxies.}
    \label{fig:sf_gv_q}
\end{figure*}

\begin{figure*}[htb!]
     \centering
     \begin{subfigure}[b]{0.33\textwidth}
         \centering
         \includegraphics[width=\textwidth]{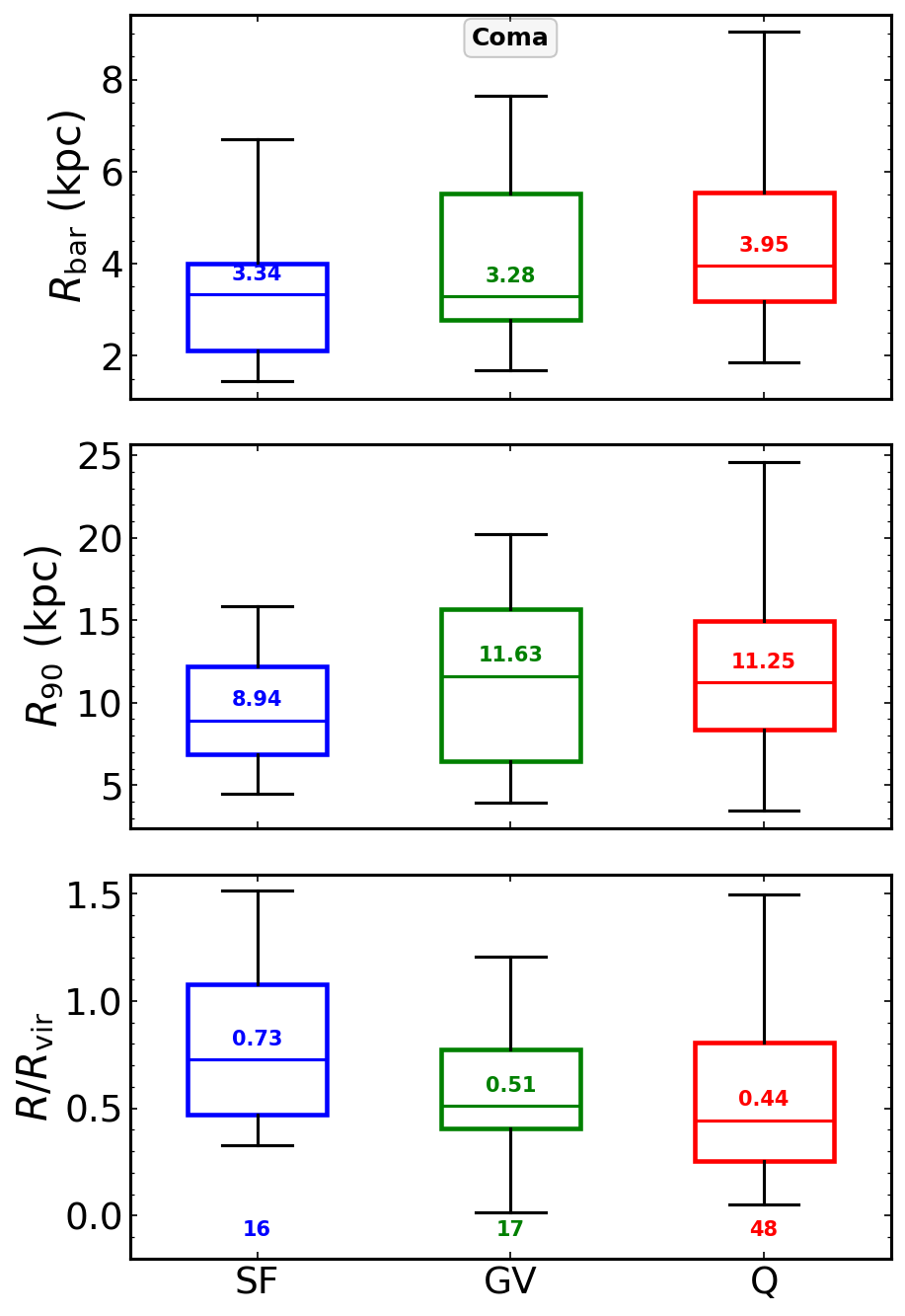}
     \end{subfigure}
     \begin{subfigure}[b]{0.33\textwidth}
         \centering
         \includegraphics[width=\textwidth]{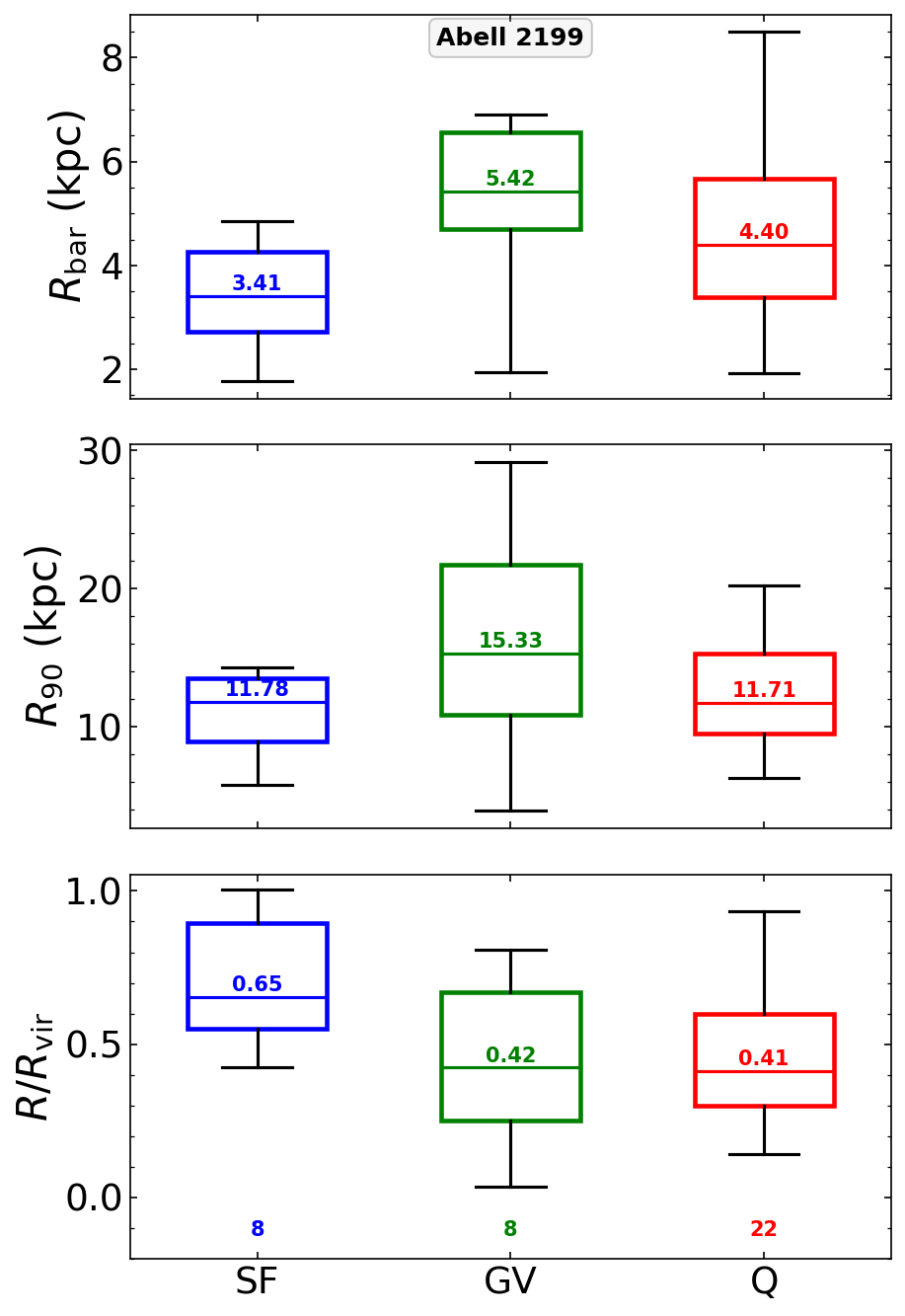}
     \end{subfigure}
     \begin{subfigure}[b]{0.33\textwidth}
         \centering
         \includegraphics[width=\textwidth]{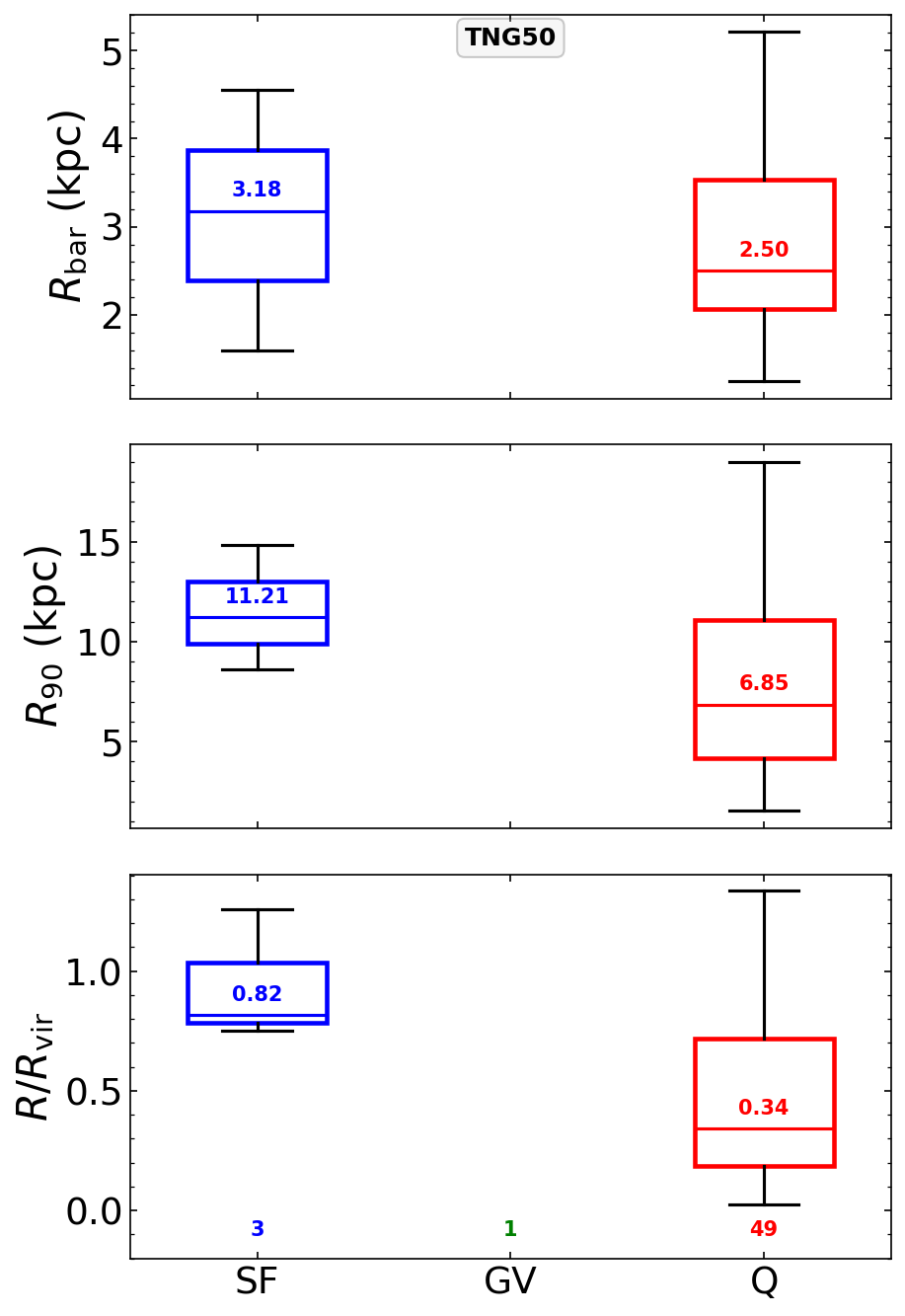}
     \end{subfigure}
     \caption{Distribution of deprojected $R_{\rm bar}$ (upper), $R_{90}$ (middle), and cluster-centric distance (lower) for barred star-forming (SF; blue), green valley (GV; green), and quenched (Q; red) galaxies in Coma (left), Abell 2199 (middle), and TNG50 (right). Boxes show the interquartile range (IQR: 25th-75th percentiles), the central line marks the median, and the whiskers extend to 1.5$\times$IQR. The numbers inside the boxes indicate the median values. The bold numbers at the bottom of the plot show the number of galaxies in each category. The green valley category is not shown for TNG50 because only one barred galaxy falls in this group.}
    \label{fig:sf_gv_q_boxplot}
\end{figure*}

\end{appendix}
\end{document}